\documentclass[10pt,aps,prd,onecolumn,showpacs,superscriptaddress,nofootinbib,longbibliography]{revtex4-2}

\usepackage{amsmath,amssymb,amsfonts,amsthm}
\usepackage{mathtools}
\usepackage{bm}
\usepackage{graphicx}
\usepackage{booktabs}
\usepackage{array}[=2016-10-06]
\usepackage{dcolumn}
\usepackage{xcolor}
\usepackage{mathrsfs}
\usepackage{float}
\usepackage{hyperref}
\hypersetup{hidelinks,
  pdftitle={Black-Hole Memory Relaxation as a Common Origin of Evaporation and Dynamical Dark Energy},
  pdfauthor={G. M. Rhythm}}
\newtheorem{theorem}{Theorem}[section]

\newtheorem{proposition}[theorem]{Proposition}

\theoremstyle{definition}

\theoremstyle{remark}

\newcommand{\dd}{\mathrm{d}}

\begin{document}
\title{Black-Hole Memory Relaxation as a Common Origin of Evaporation and Dynamical Dark Energy}

\author{G.~M.~Rhythm}
\email{rhythm.research.astro@gmail.com}
\affiliation{School of Physics, Damghan University,
P.O.\ Box~3671641167, Damghan, Iran}

\begin{abstract}
Curvature memory can become physical in more than one high-curvature region of
a black hole.  We combine three consequences of the same memory dynamics in
one conserved framework.  First, a finite central memory reservoir relaxes and
its radial response carries energy outward, reducing the Bondi mass.  Second,
a separately activated horizon-region memory shell, including its activated
inner-side portion, deforms the local geometry.  When that geometric memory
relaxes, the metric becomes time dependent and
mixes positive- and negative-frequency quantum modes.  This produces particle
pairs, a positive outgoing quantum flux, and a second contribution to black-hole
evaporation.  Third, the isotropic scalar projection of the response has
\(p=-\rho\).  On the main conservative branch it accumulates while memory is
being transferred and becomes a constant de Sitter-type density after the
source ends.  A separate generalized branch with a nonzero vacuum-interaction
rate is retained only for possible future interaction studies.  Thus
black-hole evaporation, horizon-generated particle production, and dark energy
are different observable projections of one curvature-memory relaxation
process.

For the central mode, the finite-reservoir law gives
\(\Gamma_{\rm mem}=2\lambda c^3/(GM)\).  A radiation-era primordial black hole
(PBH) forms with \(M=\gamma c^3/(2GH_f)\), so
\(\Gamma_{\rm mem}/H_f=4\lambda/\gamma\).  The exact radiation-era transfer
factor is \(W_{\rm RD}=0.734625\) for \(\lambda=0.35\) and \(\gamma=0.2\).
This gives an analytic relation between PBH formation abundance and the present
vacuum density.  For the reference scalar yield \(\eta_V=0.12\), stellar and
massive black holes give \(\Omega_{\rm vac,0}=1.48\times10^{-3}\), while a very
small PBH population supplies the remaining \(0.68343\), giving
\(\Omega_{\rm vac,0}=0.684908\).  A retarded solution further shows that a PBH
may disappear while the scalar vacuum response generated earlier remains.

The Schwinger--Keldysh/2PI construction supplies statistical averaging over
unresolved modes and the perturbative response.  The complete construction preserves
covariant energy accounting and keeps the classical core flux, quantum
particle-production flux, and cosmological scalar response distinct, so none
of them is counted twice.
\end{abstract}

\maketitle

\section{Introduction}
\label{sec:introduction}

Black-hole thermodynamics shows that geometry, energy, entropy, and quantum
information cannot be treated as independent subjects
\cite{Bekenstein1973,Hawking1975,Wald1993,IyerWald1994}.  A separate
observational fact is that the present Universe is dominated by a component
with nearly vacuum-like stress.  The purpose of this paper is to connect these
two facts through one dynamical process: an activated black-hole memory state
stores finite positive energy, that memory relaxes irreversibly, and exact
stress-energy conservation determines what the released energy becomes.

The starting point is the covariant curvature-history theory introduced in
Ref.~\cite{Rhythm2026AOP}.  Its scalar history field records past curvature and
its symmetric memory tensor becomes nonzero only after invariant curvature and
history thresholds are crossed.  A companion finite-core analysis showed that
the activated core has finite positive energy and obeys a causal relaxation
law whose scalar response approaches a de Sitter state
\cite{RhythmDeSitter2026}.  The full finite-core proof
that positive memory discharge generates a finite scalar density and that the
Bianchi identity fixes its pressure to \(p=-\rho\) is given in that
foundational derivation; only the part needed for the present common-source
construction is summarized below.

Black-hole evaporation then occurs through two distinct memory channels.  In
the first, the finite central reservoir relaxes and the conserved response
tensor transports released energy outward; the Bondi equation converts that
flux into a decrease of black-hole mass.  In the second, the same threshold law
activates a geometric-memory region at the horizon.  The activated shell can
extend from an inner boundary \(r_-\) through the near-horizon region and can
intersect the outer marginal surface.  Because the activation neighborhood is
defined by \(|\Psi|\leq\epsilon_H\), the same shell can include the inner side
of that outer marginal surface.  Its memory stress changes the local
Misner--Sharp mass and deforms the horizon geometry.  Relaxation of this
geometric memory makes the metric time dependent.  A quantum field on that
relaxing geometry then develops nonzero vacuum-to-pair amplitudes and a
nonzero Bogoliubov \(\beta\) sector; equivalently, the changing null peeling
produces a positive outgoing quantum flux.  The stationary limit recovers the
usual Hawking spectrum.  These two evaporation mechanisms and their detailed
energy accounting are derived in the companion preprint,
Ref.~\cite{RhythmEvap2026}.

The central point developed here is that the cosmological vacuum response is
not a new sink added to that evaporation theory.  After the anisotropic modes
have decayed, the response tensor produced by memory relaxation contains a
scalar part with
\begin{equation}
T_{V}^{\mu\nu}=-\rho_V g^{\mu\nu},
\qquad p_V=-\rho_V,
\label{eq:intro_scalar_response}
\end{equation}
and a radial transport part.  They are different projections of the same
conserved stress tensor.  In an isolated asymptotically flat system the radial
projection can carry the released energy to future null infinity and reduce
the Bondi mass.  In a statistically homogeneous cosmological population the
isotropic scalar projection survives large-scale averaging, does not dilute as
matter, and acts as vacuum energy.  An exact partition identity derived below
keeps these projections in a single energy account, so the evaporation and
vacuum channels cannot be counted twice.

This construction differs from the usual routes to late acceleration.  A
cosmological constant supplies a fixed vacuum stress but no dynamical source
\cite{Weinberg1989,Carroll2001,PeeblesRatra2003}.  Scalar-field dark energy
introduces a new propagating degree of freedom and a chosen potential or
effective Lagrangian \cite{Caldwell1998,Copeland2006}.  Interacting-fluid
models prescribe an exchange function and must then control the associated
momentum transfer and perturbative stability \cite{Amendola2000,Valiviita2008}.
Here the source, its stress tensor, the outward flux, and the cosmological
scalar response descend from one activated memory sector and one covariant
conservation law.

Recent work continues to sharpen the two sides of this problem independently.
Nonequilibrium black-hole thermodynamics and evaporation in de Sitter
backgrounds remain active subjects \cite{Mann2026,Easson2026}, while post-DESI
analyses emphasize that an evolving effective dark-energy density must be
distinguished from a true cosmological constant and from other dark-sector or
modified-gravity explanations \cite{Capozziello2026,Zhang2026}.  These works
motivate precise dynamical tests, but they do not identify black-hole
relaxation and vacuum production as two projections of one conserved source.

\subsection{Novelty and relation to existing literature}

The main novelty of the present work is the following physical sequence.  A sufficiently strong tidal-curvature event activates curvature memory once a critical threshold is crossed.  The activated memory stores a finite amount of energy in the black-hole core.  When this finite memory reservoir relaxes, its energy is transferred to a response sector through the conserved memory--response exchange law.  The radial part of the response carries positive energy outward and therefore decreases the Bondi mass of the black hole.  The isotropic scalar part of the same response has vacuum form and can contribute to the cosmological vacuum-energy density.  A separately activated memory layer near the horizon can also relax, make the local geometry time dependent, and produce particle pairs.  The classical radial flux, the horizon-generated quantum flux, and the scalar vacuum response are therefore different physical projections of the same underlying curvature-memory relaxation process.

This picture differs first from the standard Hawking mechanism.  In the usual semiclassical description, quantum fields propagate on a black-hole geometry and produce an outgoing Hawking flux.  A complete treatment must then include the backreaction of the renormalized quantum stress tensor on the geometry; this remains an important problem in semiclassical gravity \cite{Hawking1975,delRio2025}.  Recent analytic work on Schwarzschild--de Sitter black holes has, for example, described nonequilibrium Hawking evaporation using anomaly-induced quantum stress energy and the Polyakov effective action \cite{Easson2026}.  The present mechanism does not replace Hawking radiation.  Instead, it adds two physically distinct contributions.  The first is a classical radial-response flux whose energy comes directly from a finite memory reservoir.  Its source is therefore known and is included explicitly in the conserved stress-energy budget.  The second comes from relaxation of the activated horizon memory: the resulting time-dependent geometry mixes positive- and negative-frequency modes and produces particle pairs.  Thus the additional evaporation channels are tied to the discharge of stored curvature memory rather than being introduced as an extra thermal flux.

The distinction is also important when compared with regular or nonsingular black-hole models.  In many such models a regular metric, a de Sitter-like core, or an effective matter source is specified first, and the subsequent Hawking evaporation of that geometry is then studied \cite{Hayward2006,CarballoRubio2018,Loc2026}.  These models have provided important examples of nonsingular interiors and modified late-time evaporation.  In the present work, however, the central vacuum-like component is not inserted as a prescribed de Sitter core and is not introduced only to remove the singularity.  The core first contains an activated finite memory reservoir.  The vacuum component appears only when that reservoir relaxes and transfers energy to the scalar response.  The de Sitter behavior is therefore an outcome of the response dynamics rather than an assumed starting geometry.

The finite-core evaporation calculation of Ref.~\cite{RhythmEvap2026} gives the detailed black-hole side of this process.  It supplies the explicitly conserved classical radial-response flux and the threshold-activated horizon-memory channel whose relaxation produces particle pairs.  The present manuscript goes one step further by placing those two evaporation terms in the same stress-energy account as the scalar response that remains after large-scale cosmological averaging.  In this way, black-hole mass loss and vacuum-energy production are not treated as unrelated phenomena.

A second major difference concerns the origin of the vacuum equation of state.  In quintessence and related scalar-field models, cosmic acceleration is produced by a dynamical field whose equation-of-state parameter generally changes with the field evolution.  Running-vacuum models instead describe a vacuum density that depends on cosmological quantities such as \(H\), \(\dot H\), and higher derivatives, as motivated by quantum-field calculations in an expanding background \cite{MorenoPulidoSola2022,CheraghchiSola2023}.  Interacting-vacuum models introduce an explicit exchange of energy between vacuum energy and another cosmological component.  These are important approaches to dynamical dark energy, especially because recent DESI measurements have renewed interest in departures from a strictly constant cosmological-constant density \cite{DESIDR22025}.

The present mechanism is different from all three cases.  We do not introduce a phenomenological function \(w(a)\), and we do not assume a vacuum density of the form
\(\rho_V(H,\dot H,\ldots)\).  Instead, the vacuum density is sourced by the relaxation of a finite curvature-memory reservoir.  The local transfer equation together with the contracted Bianchi identity fixes the scalar pressure to
\[
p_V=-\rho_V .
\]
Thus the vacuum equation of state is derived rather than imposed.  On the
main conservative branch the density evolves only while memory is being
transferred into the response sector.  After the source ends, the accumulated
response is separately conserved and remains a constant positive de Sitter-type
density.  This gives a simple distinction between a \emph{dynamical production
of vacuum energy} and a phenomenological time-dependent equation of state.  A
nonzero vacuum-interaction rate is kept below only as a separate generalized
extension for a future model in which an additional receiving interaction is
specified.

The full finite-core proof of this result is given in Ref.~\cite{RhythmDeSitter2026}.  There, a positive memory discharge together with local conservation forces \(p_V=-\rho_V\), while the finite-reservoir condition gives a positive and finite endpoint density.  Section~\ref{sec:unified_relaxation} includes only the short source-transfer argument needed for the present paper and refers to that work for the complete derivation.

There is also a useful comparison with recent proposals connecting black holes directly to dark energy.  Cosmologically coupled black-hole models propose that the effective gravitating mass of black holes can change with cosmic expansion and that a population of such objects can contribute to an effective vacuum-energy density \cite{Farrah2023,Croker2024}.  These works provide an important connection between black-hole populations and cosmic acceleration, but the physical mechanism is different from the one considered here.  The present model does not require the mass of an individual black hole to grow as a power of the cosmic scale factor.  Instead, an activated black hole loses Bondi mass when its finite memory reservoir relaxes, while the transferred scalar response contributes to the vacuum sector.  The connection with cosmology therefore comes from conserved energy transfer out of the black-hole memory reservoir and from the cosmic population history of those relaxation events, rather than from cosmological growth of the black-hole mass.

This distinction also makes the population calculation physically transparent.  The black-hole formation history specifies when memory reservoirs are created, the relaxation law specifies how much of their stored energy is released, and the conserved transfer equation specifies how that released energy is divided among the radial and scalar response sectors.  The cosmological vacuum density is then obtained by summing the scalar response produced by the population.  It is therefore not introduced as an independent dark-energy fluid whose normalization is chosen separately from the black-hole dynamics.

The division of scope among the author's related works is also explicit.  Reference~\cite{Rhythm2026AOP} provides the covariant curvature-history action-level foundation used here.  Reference~\cite{RhythmCJP2026} studies a different application of curvature-history tensor memory during inflation.  It develops a component-closed spatial trace-free tensor phase, establishes its ghost-free projected dynamics, and derives the resulting scale-dependent CMB BipoSH covariance.  It does not provide the finite-core de Sitter-density derivation used in the present work.  Reference~\cite{RhythmRSD2026} instead develops a massive spin-two residual-spacetime-deformation sector whose late-time averaged pressure is matter-like; it is not the metric-proportional scalar vacuum response considered here.

The new result of the present manuscript is therefore not another prescribed regular-black-hole metric, another correction to the Hawking temperature, another phenomenological dark-energy equation of state, or another independent dark-sector field.  It is the conserved identification of three effects---black-hole mass loss through radial memory response, particle production from relaxing horizon memory, and vacuum-energy production from the scalar response---as different outcomes of one threshold-activated curvature-memory process.  The population calculation then connects the same microscopic energy-transfer law to the large-scale cosmological vacuum density.

Two descriptions of the same relaxation are needed at different scales.  For
a finite core, resolved memory coordinates \(q^A\) obey the positive-rate
causal law used in Refs.~\cite{RhythmDeSitter2026,RhythmEvap2026}.  It gives
\(-dE_{\rm mem}/d\tau=P_{\rm rel}\ge0\) and therefore supplies the physical
energy budget.  For an ensemble of microscopic memory states, the
Schwinger--Keldysh two-particle-irreducible (2PI) effective action gives the
statistical information loss.  Its absorptive self-energy defines the
nonnegative collision functional \(\mathcal Q_{\rm I}\), while the same
long-wavelength effective action defines the zero-frequency scalar response.  The two
formulations are matched by identifying the scalar projection of the finite
relaxation power with the zero-frequency 2PI conversion source.  This makes the
2PI rate a microscopic closure of the same relaxation process, not a second
phenomenological decay law.

The population consequence is especially sharp for primordial black holes
(PBHs).  The one-mode core law used in the evaporation calculation is
\(de/dx=-2\lambda e\), with \(x=uc^3/(GM)\), and hence
\begin{equation}
\Gamma_{\rm mem}(M)=\frac{2\lambda c^3}{GM}.
\label{eq:intro_Gamma_mem}
\end{equation}
A radiation-era PBH forms with \(M=\gamma M_H=\gamma c^3/(2GH_f)\); therefore
\(\Gamma_{\rm mem}/H_f=4\lambda/\gamma\).  The formation epoch and relaxation
time are consequently linked rather than chosen independently.  We integrate
this source exactly and obtain a closed transfer factor and an analytic
relation for the PBH formation abundance required to supply the observed
vacuum density.  With the reference effective scalar yield \(\eta_V=0.12\),
the known stellar and massive black-hole populations supply only
\(\Omega_{\rm vac,0}=1.48\times10^{-3}\), whereas an observationally tiny PBH
population supplies the remaining \(0.68343\).  The sum is
\(\Omega_{\rm vac,0}=0.684908\) for the reference cosmology.  This is an exact
energy-budget closure for a specified scalar yield, not a claim that the PBH
abundance or \(\eta_V\) has already been predicted from first principles.  The
microscopic calculation of the scalar partition fraction remains an explicit
theoretical target.

The same retarded solution has a further consequence.  Vacuum energy depends
on the past source, not on whether the source object still exists.  PBHs below
the survival mass can therefore evaporate before the present epoch and still
leave a persistent scalar response.  For these objects the relevant quantity
is the formation fraction \(\beta(M)\), not a present PBH dark-matter fraction.
This provides a direct physical interpretation of early evaporated PBHs as a
possible fossil source of late vacuum energy, while their radiative output
remains subject to BBN, CMB, photon, and charged-particle limits
\cite{CarrPBH2026}.

The paper retains the full perturbative consistency analysis.  The physical
radial memory mode has a positive spectral residue and a hyperbolic principal
operator; the information mode is dissipative with a nonnegative Green--Kubo
coefficient; and the vacuum response is nonpropagating.  Numerical FLRW mode
evolution tests these statements directly.  The earlier stationary-kernel
background calculation is kept as an independent consistency benchmark, while
the population closure derived here supplies the physical black-hole
normalization.

Section~\ref{sec:action} defines the covariant action and reduced statistical
state.  Section~\ref{sec:field_equations} matches the finite-core relaxation
law to the Schwinger--Keldysh/2PI description and derives the exchange stress.
Section~\ref{sec:linear_perturbations} establishes linear stability, and
Section~\ref{sec:homogeneous} gives the homogeneous equations.
Sections~\ref{sec:numerical_background} and
\ref{sec:numerical_perturbations} provide independent FLRW numerical tests.
Section~\ref{sec:unified_relaxation} derives the common evaporation--vacuum
response, the horizon geometric-memory pair-production channel, and the exact
no-double-counting identities.  Section~\ref{sec:population} computes the
stellar, massive, and primordial black-hole vacuum budget, and
Section~\ref{sec:persistence} proves the persistent-vacuum result for already
evaporated PBHs.  The remaining sections collect cosmological constraints and
observational discriminants.

\section{Covariant Action Principle and the Continuum Memory Bridge}
\label{sec:action}

\subsection{Microscopic action and activated branch}

The theory is defined on a four-dimensional globally hyperbolic Lorentzian
manifold \((\mathcal M,g_{\mu\nu})\) with signature \((-+++)\), Levi--Civita
connection \(\nabla_\mu\), and d'Alembertian
\(\Box=g^{\mu\nu}\nabla_\mu\nabla_\nu\).  For the \(C,\chi\)
curvature-history sector and the \(C\)-dependent symmetric-tensor memory
action, we adopt the covariant construction of Ref.~\cite{Rhythm2026AOP}.
The local memory-history action is
\begin{equation}
S_{\rm mh}=S_C+S_\Delta,
\label{eq:main_Smh}
\end{equation}
where
\begin{equation}
S_C
=
\int_{\mathcal M}d^4x\sqrt{-g}\,
\chi\left(\Box-m_c^2\right)C
+
\ell_*\int_{\mathcal M}d^4x\sqrt{-g}\,\chi\mathcal K.
\label{eq:main_SC}
\end{equation}
Boundary terms are fixed so that Eq.~\eqref{eq:main_SC} is equivalent to
\(-\nabla_\mu\chi\nabla^\mu C-m_c^2\chi C+\ell_*\chi\mathcal K\).
The field \(\chi\) is a covariant Lagrange multiplier.  Its functional
integration imposes the retarded history equation and introduces no independent
physical pole.

The tensor action is
\begin{equation}
S_\Delta
=
\int_{\mathcal M}d^4x\sqrt{-g}
\left[
-\frac12\Delta_{\mu\nu}F_C(\Box)\Delta^{\mu\nu}
-V_{\rm act}(\Delta,C)
+\eta G(C)\Delta_{\mu\nu}R^{\mu\nu}
\right].
\label{eq:main_SDelta}
\end{equation}
The physical tensor operator is defined on the gauge-reduced polarization
bundle.  Its retarded inverse belongs to the positive spectral class
\begin{equation}
\left[F_C^{-1}\right]_R
=
\int_0^\infty d\mu^2\,\varrho_F(\mu^2;C)
G_R^{(\mu^2)},
\qquad
\varrho_F(\mu^2;C)\geq0,
\label{eq:main_F_spectral_class}
\end{equation}
where \(G_R^{(\mu^2)}\) is the retarded Green operator of
\(-\Box+\mu^2\).  Equation~\eqref{eq:main_F_spectral_class} fixes the
unitary, ghost-free domain of the nonlocal form factor.

The activation potential is
\begin{equation}
V_{\rm act}(\Delta,C)
=
\frac{\lambda}{4}
\left[
\Delta_{\mu\nu}\Delta^{\mu\nu}
-\Delta_*^2\Theta_C(C)
\right]^2,
\qquad
\lambda>0,
\label{eq:main_Vact}
\end{equation}
with
\begin{equation}
\Theta_C(C)
=
\frac12
\left[
1+\tanh\left(\frac{C-C_{\rm crit}}{\sigma_C}\right)
\right],
\qquad
\sigma_C>0.
\label{eq:main_gate}
\end{equation}
The activated stationary branch satisfies
\begin{equation}
\overline\Delta_{\mu\nu}\overline\Delta^{\mu\nu}
=
\Delta_*^2\Theta_C(\overline C)
\equiv\Delta_0^2(\overline C).
\label{eq:main_activation_result}
\end{equation}
On \(C\geq C_{\rm crit}\),
\begin{equation}
\Delta_0^2(\overline C)
\geq
\frac{\Delta_*^2}{2}>0.
\label{eq:main_activation_lower_bound}
\end{equation}
The memory phase is therefore a nonzero invariant branch of the tensor action;
the use of a curvature-history threshold to activate a nonzero black-hole
core-memory phase follows the application developed in
Ref.~\cite{Rhythm2026AOP}, while Eqs.~\eqref{eq:main_Vact}--\eqref{eq:main_activation_lower_bound}
implement the smooth activated branch used here.

\subsection{Reduced covariant phase space}

Let \(\mathscr S_{\rm act}\) denote the space of activated solutions satisfying
the field equations and the boundary conditions on the compact core domain
\(\mathcal R_{\rm core}\).  The local memory data are
\begin{equation}
\gamma_{\rm mem}
=
\left.(C,\chi,\Delta_{\mu\nu})\right|_{\mathcal R_{\rm core}},
\label{eq:main_gamma}
\end{equation}
and the physical configuration space is
\begin{equation}
\mathfrak M_{\rm mem}
=
\mathscr S_{\rm act}/\mathrm{Diff}(\mathcal R_{\rm core}).
\label{eq:main_quotient}
\end{equation}
The covariant presymplectic current of \(S_\Delta\), restricted to linearized
solutions and quotiented by its diffeomorphism null directions, defines the
reduced phase space \(\Gamma_{\rm mem}(t)\) on every Cauchy hypersurface
\(\Sigma_t\).  A phase-space point is denoted by
\begin{equation}
Z
=
\left[
\delta\Delta_{ab},\delta\Pi_\Delta^{ab}
\right]_{\rm GI}
\in\Gamma_{\rm mem}(t).
\label{eq:main_reduced_phase_point}
\end{equation}

Let \(\mathbb P_{\star,t}\) be the activated Gaussian reference measure fixed
by the positive two-point function of the state selected by
Eq.~\eqref{eq:main_F_spectral_class}.  Let \(\mathbb P_t\) be the realized
probability measure and impose
\begin{equation}
\mathbb P_t\ll\mathbb P_{\star,t},
\qquad
r_t[Z]
=
\frac{d\mathbb P_t}{d\mathbb P_{\star,t}}[Z],
\qquad
\int r_t\,d\mathbb P_{\star,t}=1.
\label{eq:main_RN_state}
\end{equation}
Define
\begin{equation}
\Phi(r)=r\ln r-r+1,
\qquad r\geq0.
\label{eq:main_Phi}
\end{equation}
The continuous core-memory information is
\begin{equation}
\mathcal I_{\rm core}(t)
=
\int_{\Gamma_{\rm mem}(t)}
\Phi\!\left(r_t[Z]\right)
\,d\mathbb P_{\star,t}[Z]
=
D_{\rm KL}(\mathbb P_t\Vert\mathbb P_{\star,t})
\geq0.
\label{eq:main_entropy}
\end{equation}
Equality holds exactly when
\begin{equation}
\mathbb P_t=\mathbb P_{\star,t}
\quad
\mathbb P_{\star,t}\text{-almost everywhere}.
\label{eq:main_entropy_equality}
\end{equation}
The functional is finite on
\begin{equation}
\mathfrak D_{\rm I}(t)
=
\left\{
\mathbb P_t\ll\mathbb P_{\star,t}:
\int r_t|\ln r_t|\,d\mathbb P_{\star,t}<\infty
\right\}.
\label{eq:main_information_domain}
\end{equation}

\subsection{Kinetic moment and Buchert average}

Let \(f(x,\alpha)\) be the proper distribution of activated cores on the
parameter space \(\mathscr A\), and let \(\mathscr V^\mu(x,Z,\alpha)\) be the
spacetime projection of the microscopic Hamiltonian flow.  The information
current is the first kinetic moment
\begin{align}
J_{\rm mem}^{\mu}(x)
&=
\int_{\mathscr A}d\nu(\alpha)\,f(x,\alpha)
\int_{\Gamma_{\rm mem}(x,\alpha)}
\mathscr V^\mu(x,Z,\alpha)
\Phi\!\left(r_{x,\alpha}[Z]\right)
\,d\mathbb P_{\star,x,\alpha}[Z].
\label{eq:main_information_current}
\end{align}
For a future-directed causal microscopic flow, this current is future directed
and causal.  Its rest-frame scalar is
\begin{equation}
\mathcal I_{\rm core}^{\rm loc}(x)
=
-u_\mu J_{\rm mem}^{\mu}(x)
\geq0.
\label{eq:main_local_information_density}
\end{equation}

For a compact comoving domain \(\mathcal D(t)\subset\Sigma_t\), with induced
volume element \(dV_h\) and volume \(V_{\mathcal D}\), define the Buchert
average
\begin{equation}
\langle X\rangle_{\mathcal D}
=
\frac{1}{V_{\mathcal D}}
\int_{\mathcal D(t)}X\,dV_h.
\label{eq:main_Buchert_average}
\end{equation}
The cosmological information density is
\begin{equation}
\mathcal J_{\rm mem}(t;\mathcal D)
=
\left\langle
\mathcal I_{\rm core}^{\rm loc}
\right\rangle_{\mathcal D}.
\label{eq:main_Buchert_bridge}
\end{equation}
For a homogeneous comoving population,
\begin{equation}
J_{\rm mem}^{\mu}
=
\mathcal J_{\rm mem}u^\mu,
\qquad
\mathcal J_{\rm mem}
=
n_{\rm BH}
\left\langle\mathcal I_{\rm core}\right\rangle_f.
\label{eq:main_information_current_homogeneous}
\end{equation}
Appendix~\ref{app:information} proves the quotient-measure construction, the
Buchert commutation identity, and the empirical-measure continuum limit.

The physical energy relaxation of one activated finite core is fixed before
statistical averaging over unresolved modes.  Let \(q^A\) be the resolved memory coordinates,
\(E_{\rm mem}^{\rm int}[q]\) their intrinsic energy, and
\begin{equation}
X_A=\frac{1}{\sqrt h}\frac{\delta E_{\rm mem}^{\rm int}}{\delta q^A}.
\label{eq:main_memory_force}
\end{equation}
The causal positive-rate law established for the de Sitter core and used in
the companion evaporation calculation is
\begin{equation}
M_{AB}\ddot q^B+G_{AB}\dot q^B+X_A=0,
\qquad
M_{AB}\succeq0,
\qquad
G_{AB}\succ0,
\label{eq:main_core_relaxation}
\end{equation}
with overdamped reduction \(\dot q^A=-L^{AB}X_B\), \(L^{AB}\succ0\)
\cite{RhythmDeSitter2026,RhythmEvap2026}.  Its local dissipation density and
finite-core power are
\begin{equation}
\mathcal R_{\rm mem}=G_{AB}\dot q^A\dot q^B\geq0,
\qquad
P_{\rm rel}=\int_{\mathcal C_{\rm act}}dV_h\,\mathcal R_{\rm mem},
\label{eq:main_Rmem_Prel}
\end{equation}
and the extended finite-core energy obeys the exact Lyapunov identity
\begin{equation}
-\frac{dE_{\rm mem}^{\rm ext}}{d\tau}=P_{\rm rel}\geq0.
\label{eq:main_core_energy_law}
\end{equation}
This is the primary energetic relaxation law used in the population
calculation below.

The Schwinger--Keldysh collision functional derived in
Section~\ref{sec:field_equations} is the statistical closure of the same
relaxation process.  It gives
\begin{equation}
\nabla_\mu J_{\rm mem}^{\mu}
=
-\mathcal Q_{\rm I},
\qquad
\mathcal Q_{\rm I}\geq0,
\label{eq:main_intrinsic_law}
\end{equation}
and the exact local information rate is the spectral quotient
\begin{equation}
\Gamma_{\rm I}(x)
=
\begin{cases}
\mathcal Q_{\rm I}(x)/\mathcal I_{\rm core}^{\rm loc}(x),
&\mathcal I_{\rm core}^{\rm loc}(x)>0,\\[2mm]
0,&\mathcal I_{\rm core}^{\rm loc}(x)=0.
\end{cases}
\label{eq:main_current_law}
\end{equation}
Thus \(\Gamma_{\rm I}\) describes the loss of reduced-state information,
whereas Eq.~\eqref{eq:main_core_energy_law} fixes the finite energy released by
that loss.  They are not two independently prescribed decay laws.

The scalar vacuum channel is the zero-derivative metric response of the same
long-wavelength effective action.  We define its positive scalar-projected
source by the matching identity
\begin{equation}
\mathcal R_V
\equiv
\varepsilon_{\rm I}\mathcal Q_{\rm I}
=
\mathcal P_V[\mathcal R_{\rm mem}],
\qquad
0\leq\mathcal R_V\leq\mathcal R_{\rm mem},
\label{eq:main_scalar_matching}
\end{equation}
where \(\mathcal P_V\) denotes the isotropic scalar projection after the causal
response has been averaged over the unresolved short-scale modes.  The main
scalar response in this paper is the conservative de Sitter branch,
\begin{equation}
u^\mu\nabla_\mu\rho_{\rm vac}^{\rm mem}=\mathcal R_V.
\label{eq:main_conversion}
\end{equation}
When \(\mathcal R_V=0\), Eq.~\eqref{eq:main_conversion} gives
\(u^\mu\nabla_\mu\rho_{\rm vac}^{\rm mem}=0\); together with spatial
homogeneity of the scalar response, the deposited density is constant.  No
second relaxation process is required on this branch.

For a future model with an additional interaction that can receive energy from
the generated vacuum response, we also retain the generalized equation
\begin{equation}
u^\mu\nabla_\mu\rho_{\rm vac}^{\rm mem}
=
\mathcal R_V
-
\Gamma_{\rm vac}\rho_{\rm vac}^{\rm mem}
\equiv\mathcal S_{\rm mem},
\qquad \Gamma_{\rm vac}\geq0.
\label{eq:main_conversion_generalized}
\end{equation}
The term proportional to \(\Gamma_{\rm vac}\) is not part of the main
black-hole-to-de Sitter conversion used for the population closure.  It is
kept only as an optional interaction extension and in the stationary-kernel
benchmark.  At the long-wavelength effective level the zero-derivative vacuum
contribution can be written as
\begin{equation}
S_{\rm vac}^{\rm mem}
=
-\int_{\mathcal M}d^4x\sqrt{-g}\,
\rho_{\rm vac}^{\rm mem}.
\label{eq:main_Svac}
\end{equation}
This term is a component of the long-wavelength 2PI functional generated from
\(S_{\rm mh}\); it is not an additional microscopic term to be counted a
second time.  The metric functional is therefore decomposed as
\begin{equation}
\Gamma_{\rm tot}^{\rm eff}
=
S_{\rm EH}+S_m+S_r+\Gamma_{\rm res}+S_{\rm vac}^{\rm mem},
\qquad
\Gamma_{\rm res}
\equiv
\Gamma_{\ell,{\rm CTP}}-S_{\rm vac}^{\rm mem}.
\label{eq:main_Stot}
\end{equation}
The reservoir stress is consequently not introduced through an independent
fluid action; it is the complementary non-vacuum component of the same
long-wavelength 2PI stress tensor derived in
Section~\ref{sec:field_equations}.

\section{Schwinger--Keldysh Statistical Closure and Noether-Derived Exchange}
\label{sec:field_equations}

\subsection{Microscopic equations and physical fluctuation sector}

The auxiliary curvature-history equations below are the local field equations
of the \(C,\chi\) construction introduced in Ref.~\cite{Rhythm2026AOP}.
Variation of Eq.~\eqref{eq:main_SC} gives
\begin{equation}
(\Box-m_c^2)C
=
-\ell_*\mathcal K,
\label{eq:main_Ceom}
\end{equation}
and
\begin{equation}
(\Box-m_c^2)\chi
=
\Sigma_\Delta,
\qquad
\Sigma_\Delta
=
-\frac{1}{\sqrt{-g}}\frac{\delta S_\Delta}{\delta C}.
\label{eq:main_chieom}
\end{equation}
The contribution to \(\Sigma_\Delta\) from the \(C\)-dependence of the
nonlocal form factor is the ordered noncommuting operator variation derived
with Duhamel's formula in Ref.~\cite{Rhythm2026AOP}; it is not rederived here.
The memory-tensor equation is
\begin{align}
E_\Delta^{\mu\nu}
&\equiv
\frac{1}{\sqrt{-g}}
\frac{\delta S_\Delta}{\delta\Delta_{\mu\nu}}
\nonumber\\
&=
-\widehat F_C(\Box)\Delta^{\mu\nu}
-\lambda
\left(
\Delta_{\alpha\beta}\Delta^{\alpha\beta}
-\Delta_*^2\Theta_C(C)
\right)\Delta^{\mu\nu}
+\eta G(C)R^{\mu\nu}
=0,
\label{eq:main_Deltaeom}
\end{align}
where \(\widehat F_C=(F_C+F_C^\dagger)/2\).  Functional integration over
\(\chi\) in the closed-time-path integral produces
\begin{equation}
\delta\!\left[(\Box-m_c^2)C+\ell_*\mathcal K\right],
\label{eq:main_chi_constraint}
\end{equation}
so \(\chi\) carries no independent asymptotic state and no ghost pole.  The
physical fluctuation spectrum is the gauge-reduced spectrum of
\(\Delta_{\mu\nu}\).

Let
\begin{equation}
e_A
=
\frac{\overline\Delta_A}{\Delta_0},
\qquad
e_Ae^A=1,
\qquad
d_A=\Delta_A-\overline\Delta_A,
\label{eq:main_mode_basis}
\end{equation}
where \(A\) labels an orthonormal basis of physical tensor polarizations.  The
radial and orthogonal modes are
\begin{equation}
q=e^Ad_A,
\qquad
s_A=P_A{}^Bd_B,
\qquad
P_A{}^B=\delta_A{}^B-e_Ae^B.
\label{eq:main_radial_transverse_modes}
\end{equation}
For fixed retarded history background \(\overline C\), the activation potential
expands as
\begin{align}
V_{\rm act}
&=
\lambda\Delta_0^2q^2
+\lambda\Delta_0q\left(q^2+s_As^A\right)
+\frac{\lambda}{4}
\left(q^2+s_As^A\right)^2
+O(c),
\label{eq:main_activation_expansion}
\end{align}
where \(c=C-\overline C\) is fixed by the retarded perturbation of
Eq.~\eqref{eq:main_Ceom}.  The radial activation mass is
\begin{equation}
M_{q,{\rm act}}^2
=
2\lambda\Delta_0^2>0.
\label{eq:main_radial_mass}
\end{equation}
The exact cubic vertex tensor is
\begin{equation}
\mathcal V_{ABC}
=
\left.
\frac{\partial^3V_{\rm act}}
{\partial d^A\partial d^B\partial d^C}
\right|_{\rm act}
=
2\lambda\Delta_0
\left(
e_A\delta_{BC}+e_B\delta_{AC}+e_C\delta_{AB}
\right).
\label{eq:main_cubic_vertex}
\end{equation}
The threshold dependence is
\begin{equation}
\Delta_0
=
\Delta_*
\sqrt{\Theta_C(\overline C)},
\qquad
\Theta_C'(\overline C)
=
\frac{1}{2\sigma_C}
\operatorname{sech}^2
\left(
\frac{\overline C-C_{\rm crit}}{\sigma_C}
\right),
\label{eq:main_threshold_dependence}
\end{equation}
and \(\overline C\) is the retarded solution of the operator
\(\Box-m_c^2\).  Thus \((\lambda,\sigma_C,m_c)\) enter the interaction
vertices and spectral support through the activated background.

\subsection{Two-particle-irreducible self-energy and spectral rate}

The closed-time-path generating functional is
\begin{align}
Z_{\rm CTP}[J_+,J_-]
&=
\int\mathcal D\Phi_+\mathcal D\Phi_-\,
\rho_{\rm in}[\Phi_+,\Phi_-]
\exp\left\{
iS_{\rm mh}[\Phi_+]-iS_{\rm mh}[\Phi_-]
+iJ_+\cdot\Phi_+-iJ_-\cdot\Phi_-
\right\},
\label{eq:main_CTP_functional}
\end{align}
with \(\Phi=(C,\chi,\Delta)\).  After the exact \(\chi\) integration, the
renormalized 2PI action of the physical tensor modes is
\begin{align}
\Gamma_{\rm 2PI}^{\rm ren}[\overline d,G]
&=
S_\Delta^{\rm ren}[\overline d]
+\frac{i}{2}\operatorname{Tr}\ln G^{-1}
+\frac{i}{2}\operatorname{Tr}
\left(G_0^{-1}[\overline d]G-\mathbf1\right)
+\Gamma_2^{\rm ren}[\overline d,G].
\label{eq:main_2PI_action}
\end{align}
The contour self-energy is
\begin{equation}
\Pi_{AB}^{ab}(x,x')
=
2i
\frac{\delta\Gamma_2^{\rm ren}}
{\delta G_{ba}^{BA}(x',x)}.
\label{eq:main_2PI_self_energy}
\end{equation}
At second order in the cubic activation vertex,
\begin{equation}
\Pi_{AB}^{(2),ab}(x,x')
=
\frac{i}{2}
\mathcal V_{ACD}(x)
\mathcal V_{BEF}(x')
G^{ab,CE}(x,x')
G^{ab,DF}(x,x').
\label{eq:main_second_order_self_energy}
\end{equation}
The radial projection is
\begin{equation}
\Pi_{q,R}^{(2)}
=
e^Ae^B
\left[
\Pi_{AB}^{(2),++}-\Pi_{AB}^{(2),+-}
\right].
\label{eq:main_retarded_radial_self_energy}
\end{equation}
This is the retarded self-energy induced by \(V_{\rm act}\).  It contains the
radial-radial and radial-orthogonal cut channels generated by
Eq.~\eqref{eq:main_cubic_vertex}.

The renormalized radial propagator satisfies
\begin{equation}
\left[G_{q,R}^{\rm ren}\right]^{-1}
=
\left[G_{q,0,R}^{\rm ren}\right]^{-1}
-\Pi_{q,R}^{\rm ren}.
\label{eq:main_radial_Dyson}
\end{equation}
Its complex pole
\begin{equation}
\omega_{\star,\bm k}
=
\Omega_{\bm k}-\frac{i}{2}\gamma_{\bm k}
\label{eq:main_complex_pole}
\end{equation}
is defined by
\begin{equation}
\left[G_{q,R}^{\rm ren}\right]^{-1}
(\omega_{\star,\bm k},\bm k)=0.
\label{eq:main_pole_equation}
\end{equation}
The exact width is
\begin{equation}
\gamma_{\bm k}
=
-2\operatorname{Im}\omega_{\star,\bm k}.
\label{eq:main_exact_width}
\end{equation}
For an isolated pole,
\begin{equation}
\gamma_{\bm k}
=
-\frac{Z_{\bm k}}{\Omega_{\bm k}}
\operatorname{Im}
\Pi_{q,R}^{\rm ren}(\Omega_{\bm k},\bm k),
\qquad
Z_{\bm k}^{-1}
=
\left.
\frac{\partial}{\partial\omega^2}
\operatorname{Re}
\left[G_{q,R}^{\rm ren}\right]^{-1}
\right|_{\Omega_{\bm k}}.
\label{eq:main_width_formula}
\end{equation}
The cut spectral density
\begin{equation}
\rho_{\Pi,q}(\omega,\bm k)
=
-2\operatorname{Im}\Pi_{q,R}^{\rm ren}(\omega,\bm k)
\label{eq:main_self_energy_spectral_density}
\end{equation}
is nonnegative for \(\omega>0\) by unitarity of the positive spectral tensor
sector.  Hence \(\gamma_{\bm k}\geq0\).

For a KMS state of inverse temperature \(\beta\), the symmetric self-energy
kernel \(N_q\) obeys the dynamic fluctuation--dissipation theorem
\begin{equation}
N_q(\omega,\bm k)
=
\frac12
\coth\left(\frac{\beta\omega}{2}\right)
\rho_{\Pi,q}(\omega,\bm k).
\label{eq:main_dynamic_FDT}
\end{equation}
The absorptive kernel and the fluctuation kernel are therefore fixed by the
same activation vertices.

The Wigner transform of the Kadanoff--Baym equations defines the collision
operator \(\mathscr C_{\rm SK}[r]\).  Its detailed-balance form gives
\begin{equation}
\mathcal Q_{\rm I}(x)
=
-\int_{\mathscr A}d\nu(\alpha)\,f(x,\alpha)
\int_{\Gamma_{\rm mem}}
\ln r\,\mathscr C_{\rm SK}[r]
\,d\mathbb P_\star
\geq0.
\label{eq:main_SK_information_production}
\end{equation}
Appendix~\ref{app:transport} proves this inequality by symmetrizing the
transition kernel.  The macroscopic relaxation rate is consequently the exact
spectral functional
\begin{equation}
\Gamma_{\rm I}(x)
=
\frac{\mathcal Q_{\rm I}(x)}
{\mathcal I_{\rm core}^{\rm loc}(x)}
\quad
\text{on }\mathcal I_{\rm core}^{\rm loc}>0.
\label{eq:main_Gamma_spectral}
\end{equation}
All dependence on \(\lambda\), \(\sigma_C\), and \(m_c\) enters through the
vertices, the retarded threshold solution, and the spectral propagators in
Eqs.~\eqref{eq:main_second_order_self_energy}--\eqref{eq:main_width_formula}.

The zero-derivative vacuum operator is obtained by a Mori--Zwanzig projection
of the same CTP dynamics.  On the main de Sitter branch no intrinsic sink is
retained for the generated scalar response.  Its causal equation is therefore
\begin{equation}
u^\mu\nabla_\mu\rho_{\rm vac}^{\rm mem}(x)
=
\int_{J^-(x)}d^4x'\sqrt{-g(x')}\,
\mathcal M_{{\rm vac},{\rm I}}^R(x,x')\mathcal Q_{\rm I}(x').
\label{eq:main_exact_vacuum_memory_kernel}
\end{equation}
Its hydrodynamic zero-frequency limit gives
\begin{equation}
\varepsilon_{\rm I}
=\widetilde{\mathcal M}_{{\rm vac},{\rm I}}^R(0,\bm0)>0,
\label{eq:main_vacuum_source_coefficient}
\end{equation}
which reduces Eq.~\eqref{eq:main_exact_vacuum_memory_kernel} to
Eq.~\eqref{eq:main_conversion}.

If a separate interaction of the generated vacuum response is introduced in a
future extension, the causal equation can be generalized to
\begin{align}
u^\mu\nabla_\mu\rho_{\rm vac}^{\rm mem}(x)
&+
\int_{J^-(x)}d^4x'\sqrt{-g(x')}\,
\mathcal K_{\rm vac}^R(x,x')\rho_{\rm vac}^{\rm mem}(x')
\nonumber\\
&=
\int_{J^-(x)}d^4x'\sqrt{-g(x')}\,
\mathcal M_{{\rm vac},{\rm I}}^R(x,x')\mathcal Q_{\rm I}(x'),
\label{eq:main_exact_vacuum_memory_kernel_generalized}
\end{align}
with optional zero-frequency interaction moment
\begin{equation}
\Gamma_{\rm vac}
=\widetilde{\mathcal K}_{\rm vac}^R(0,\bm0)\geq0.
\label{eq:main_vacuum_kernel_coefficients}
\end{equation}
When such an interaction is present, its energy transfer is carried by the
complementary non-vacuum part of the same conserved 2PI stress tensor.  This
optional branch reduces locally to
Eq.~\eqref{eq:main_conversion_generalized}.  The main de Sitter branch is the
special case with no vacuum sink kernel and \(\Gamma_{\rm vac}=0\).

\subsection{Macroscopic 2PI stress tensor and exchange current}

Let \(\Gamma_{\ell,{\rm CTP}}\) be the covariant long-wavelength 2PI action at
spatial scale \(\ell\).  Its macroscopic stress tensor is
\begin{equation}
\overline T_{\mu\nu}^{\rm mh}
=
-\left.
\frac{2}{\sqrt{-g}}
\frac{\delta\Gamma_{\ell,{\rm CTP}}}
{\delta g_\Delta^{\mu\nu}}
\right|_{\rm phys},
\qquad
g_\Delta^{\mu\nu}=g_+^{\mu\nu}-g_-^{\mu\nu}.
\label{eq:main_macroscopic_stress}
\end{equation}
Diffeomorphism invariance gives the 2PI Ward identity
\begin{align}
\nabla^\mu\overline T_{\mu\nu}^{\rm mh}
&=
\overline{\mathcal E}_C\nabla_\nu\overline C
+\overline{\mathcal E}_\chi\nabla_\nu\overline\chi
+\overline{\mathcal E}_\Delta^{\alpha\beta}
\nabla_\nu\overline\Delta_{\alpha\beta}
\nonumber\\
&\quad
-2\nabla_\alpha
\left(
\overline{\mathcal E}_\Delta^{\alpha\beta}
\overline\Delta_{\nu\beta}
\right)
+\frac12
\operatorname{Tr}
\left(
\frac{\delta\Gamma_{\ell,{\rm CTP}}}{\delta G}
\mathcal L_\nu G
\right).
\label{eq:main_2PI_Ward_identity}
\end{align}
The mean-field equations and the 2PI stationarity equation
\(\delta\Gamma_{\ell,{\rm CTP}}/\delta G=0\) imply
\begin{equation}
\nabla^\mu\overline T_{\mu\nu}^{\rm mh}=0.
\label{eq:main_local_conservation}
\end{equation}

The zero-derivative contribution is
\begin{equation}
T_{\mu\nu}^{\rm vac,mem}
=
-\rho_{\rm vac}^{\rm mem}g_{\mu\nu}.
\label{eq:main_Tvac}
\end{equation}
The complementary reservoir tensor is derived by subtraction,
\begin{equation}
T_{\mu\nu}^{\rm res}
=
\overline T_{\mu\nu}^{\rm mh}
-T_{\mu\nu}^{\rm vac,mem}.
\label{eq:main_reservoir_stress}
\end{equation}
Metric compatibility gives
\begin{equation}
\nabla^\mu T_{\mu\nu}^{\rm vac,mem}
=
-\nabla_\nu\rho_{\rm vac}^{\rm mem},
\qquad
\nabla^\mu T_{\mu\nu}^{\rm res}
=
\nabla_\nu\rho_{\rm vac}^{\rm mem}.
\label{eq:main_exchange_pair}
\end{equation}
Thus
\begin{equation}
Q_\nu^{\rm mem\to vac}
\equiv
\nabla^\mu T_{\mu\nu}^{\rm res}
=
\nabla_\nu\rho_{\rm vac}^{\rm mem}.
\label{eq:main_Qnu}
\end{equation}
With \(h_{\mu\nu}=g_{\mu\nu}+u_\mu u_\nu\) and
\(D_\nu=h_\nu{}^\alpha\nabla_\alpha\),
\begin{equation}
Q_\nu^{\rm mem\to vac}
=
-\mathcal S_{\rm mem}u_\nu
+D_\nu\rho_{\rm vac}^{\rm mem}.
\label{eq:main_exchange_decomposition}
\end{equation}
The complete spatial isotropy group has no nonzero invariant vector, so
\begin{equation}
D_\nu\rho_{\rm vac}^{\rm mem}=0,
\label{eq:main_isotropic_transfer_zero}
\end{equation}
in an exactly isotropic state.  At first perturbative order,
\begin{equation}
\delta f_\nu^{\rm mem\to vac}(\bm k)
=
ik_{\langle\nu\rangle}\delta\rho_{\rm vac}(\bm k)
+\overline{\mathcal S}_{\rm mem}\delta u_\nu(\bm k).
\label{eq:main_first_order_force}
\end{equation}
Appendix~\ref{app:bianchi} proves both statements from the group action and the
off-shell Noether identity.

The total memory tensor
\begin{equation}
T_{\mu\nu}^{\rm mem,tot}
=
T_{\mu\nu}^{\rm res}+T_{\mu\nu}^{\rm vac,mem},
\label{eq:main_Tmemtot}
\end{equation}
satisfies
\begin{equation}
\nabla^\mu T_{\mu\nu}^{\rm mem,tot}=0.
\label{eq:main_Tmemtot_cons}
\end{equation}
For separately conserved matter and radiation,
\begin{equation}
G_{\mu\nu}
=
M_{\rm Pl}^{-2}T_{\mu\nu}^{\rm tot},
\qquad
\nabla^\mu T_{\mu\nu}^{\rm tot}=0.
\label{eq:main_Einstein}
\end{equation}
The Bianchi closure is therefore a consequence of the microscopic equations
and the 2PI diffeomorphism Ward identity.

\section{Linear Scalar Perturbations and Spectral Stability}
\label{sec:linear_perturbations}

\subsection{Newtonian-gauge system}

The perturbation conventions follow Refs.~\cite{MaBertschinger1995,WeinbergCosmo}.  The spectral analysis uses Refs.~\cite{Kallen1952,Lehmann1954}, and the diffusion coefficient follows Refs.~\cite{Green1954,Kubo1966}.

Use conformal time \(dt=a\,d\eta\), \(\mathcal H=a'/a\), and the Newtonian-gauge
metric
\begin{equation}
ds^2
=
a^2(\eta)
\left[
-(1+2\Psi)d\eta^2
+(1-2\Phi)\delta_{ij}dx^idx^j
\right].
\label{eq:pert_Newtonian_metric}
\end{equation}
The Fourier convention is \(\nabla^2\to-k^2\).  The memory-frame velocity is
\begin{equation}
u^0=a^{-1}(1-\Psi),
\qquad
u^i=a^{-1}\partial^iv_{\rm mem},
\qquad
\theta_{\rm mem}=-k^2v_{\rm mem}.
\label{eq:pert_memory_velocity}
\end{equation}
The scalar perturbations are
\begin{align}
\mathcal J_{\rm mem}
&=\overline{\mathcal J}_{\rm mem}+\delta\mathcal J_{\rm mem},
&
\rho_{\rm vac}^{\rm mem}
&=\overline\rho_{\rm vac}^{\rm mem}+\delta\rho_{\rm vac},
\nonumber\\
\rho_{\rm res}
&=\overline\rho_{\rm res}+\delta\rho_{\rm res},
&
\rho_m
&=\overline\rho_m(1+\delta_m).
\label{eq:pert_scalar_expansions}
\end{align}
The spectral rates are local functionals of the CTP state,
\begin{equation}
\Gamma_A
=
\overline\Gamma_A+\delta\Gamma_A,
\qquad
\delta\Gamma_A(x)
=
\sum_B\int d^4x'\sqrt{-g(x')}\,
\mathcal R_{AB}^R(x,x')\delta\Phi^B(x'),
\label{eq:pert_rate_response}
\end{equation}
where \(A\in\{{\rm I},{\rm vac}\}\), and the retarded kernel vanishes outside
\(J^-(x)\).

Define the total scalar perturbations by
\begin{align}
\delta\rho_{\rm tot}
&=
\overline\rho_m\delta_m+\delta\rho_r
+\delta\rho_{\rm res}+\delta\rho_{\rm vac},
\label{eq:pert_total_density}
\\
\delta p_{\rm tot}
&=
\frac13\delta\rho_r+\delta p_{\rm res}-\delta\rho_{\rm vac},
\label{eq:pert_total_pressure}
\\
\delta T^0{}_i
&=\partial_i\delta q_{\rm tot},
\qquad
k^2(\Phi-\Psi)
=\frac{a^2}{M_{\rm Pl}^2}\Pi_{\rm tot}.
\label{eq:pert_momentum_slip_def}
\end{align}
The linear Einstein equations are
\begin{equation}
k^2\Phi
+3\mathcal H(\Phi'+\mathcal H\Psi)
=
-\frac{a^2}{2M_{\rm Pl}^2}\delta\rho_{\rm tot},
\label{eq:pert_Einstein_00}
\end{equation}
\begin{equation}
\Phi'+\mathcal H\Psi
=
-\frac{a^2}{2M_{\rm Pl}^2}\delta q_{\rm tot},
\label{eq:pert_Einstein_0i}
\end{equation}
and
\begin{align}
\Phi''+\mathcal H(\Psi'+2\Phi')
+(2\mathcal H'+\mathcal H^2)\Psi
+\frac{k^2}{3}(\Phi-\Psi)
=
\frac{a^2}{2M_{\rm Pl}^2}\delta p_{\rm tot}.
\label{eq:pert_Einstein_trace}
\end{align}

\subsection{Nonpropagating vacuum density}

The mixed-index vacuum tensor is
\begin{equation}
T^\mu{}_{\nu}{}^{\rm vac,mem}
=-\rho_{\rm vac}^{\rm mem}\delta^\mu{}_{\nu},
\label{eq:pert_vacuum_tensor}
\end{equation}
so
\begin{equation}
\delta p_{\rm vac}=-\delta\rho_{\rm vac},
\qquad
\delta q_{\rm vac}=0,
\qquad
\Pi_{\rm vac}=0.
\label{eq:pert_vacuum_components}
\end{equation}
The algebraic ratio is
\begin{equation}
c_{{\rm alg},{\rm vac}}^2
\equiv
\frac{\delta p_{\rm vac}}{\delta\rho_{\rm vac}}
=-1.
\label{eq:pert_vacuum_algebraic_ratio}
\end{equation}
It is not a rest-frame sound speed because
\(\overline\rho_{\rm vac}+\overline p_{\rm vac}=0\) and the vacuum tensor has no
independent momentum variable.

Set
\begin{equation}
\overline{\mathcal Q}_{\rm I}
=\overline\Gamma_{\rm I}\overline{\mathcal J}_{\rm mem}.
\label{eq:pert_background_information_source}
\end{equation}
The source perturbation is
\begin{equation}
\delta\mathcal Q_{\rm I}
=\overline\Gamma_{\rm I}\delta\mathcal J_{\rm mem}
+\overline{\mathcal J}_{\rm mem}\delta\Gamma_{\rm I}.
\label{eq:pert_information_source}
\end{equation}
On the main de Sitter branch,
\(\Gamma_{\rm vac}=\delta\Gamma_{\rm vac}=0\) and
\(\overline{\mathcal S}_{\rm mem}=\varepsilon_{\rm I}\overline{\mathcal Q}_{\rm I}\).
Linearization of Eq.~\eqref{eq:main_conversion} gives
\begin{equation}
\delta\rho_{\rm vac}'
=
a\varepsilon_{\rm I}\delta\mathcal Q_{\rm I}
+a\varepsilon_{\rm I}\overline{\mathcal Q}_{\rm I}\Psi.
\label{eq:pert_vacuum_transport}
\end{equation}
Its principal operator and characteristic polynomial are
\begin{equation}
\mathscr P_{\rm vac}=\partial_\eta,
\qquad
P_{\rm vac}(s,\bm k)=s,
\label{eq:pert_vacuum_principal_operator}
\end{equation}
so there is no spatial principal part and
\begin{equation}
c_{{\rm char},{\rm vac}}^2=0\geq0.
\label{eq:pert_vacuum_characteristic_speed}
\end{equation}
The negative algebraic ratio in Eq.~\eqref{eq:pert_vacuum_algebraic_ratio}
therefore produces no Laplacian instability.  The main-branch retarded
solution is
\begin{align}
\delta\rho_{\rm vac}(\eta,\bm k)
&=
\delta\rho_{\rm vac}(\eta_0,\bm k)
\nonumber\\
&\quad+
\int_{\eta_0}^{\eta}d\eta'\,a(\eta')
\left[
\varepsilon_{\rm I}\delta\mathcal Q_{\rm I}
+\varepsilon_{\rm I}\overline{\mathcal Q}_{\rm I}\Psi
\right]_{\eta',\bm k}.
\label{eq:pert_vacuum_retarded_solution}
\end{align}
After the source and its perturbation vanish, the scalar perturbation is
constant rather than exponentially damped.

For the optional interacting-vacuum extension,
\begin{equation}
\overline{\mathcal S}_{\rm mem}
=\varepsilon_{\rm I}\overline{\mathcal Q}_{\rm I}
-\overline\Gamma_{\rm vac}\overline\rho_{\rm vac}^{\rm mem},
\label{eq:pert_background_sources_generalized}
\end{equation}
and linearization of Eq.~\eqref{eq:main_conversion_generalized} gives
\begin{align}
\delta\rho_{\rm vac}'
+a\overline\Gamma_{\rm vac}\delta\rho_{\rm vac}
&=
a\varepsilon_{\rm I}\delta\mathcal Q_{\rm I}
-a\overline\rho_{\rm vac}^{\rm mem}\delta\Gamma_{\rm vac}
+a\overline{\mathcal S}_{\rm mem}\Psi.
\label{eq:pert_vacuum_transport_generalized}
\end{align}
The corresponding retarded Green function is
\begin{equation}
G_{\rm vac}^{\rm int}(\eta,\eta')
=
\exp\left[
-\int_{\eta'}^{\eta}a(\bar\eta)
\overline\Gamma_{\rm vac}(\bar\eta)d\bar\eta
\right].
\label{eq:pert_vacuum_Green_function}
\end{equation}
This interaction factor is absent from the main de Sitter branch.

\subsection{Green--Kubo diffusion and ultraviolet damping}

The constitutive form used here is the standard first-order gradient expansion
for a dissipative current, with its transport coefficient fixed by a
Green--Kubo relation rather than by an independent sign choice
\cite{Green1954,Kubo1966,CalzettaHu2008}.  For completeness, decompose the
current as
\[
J_{\rm mem}^{\mu}=\mathcal J_{\rm mem}u^{\mu}+\nu_{\rm I}^{\mu},
\qquad
\nu_{\rm I}^{\mu}u_{\mu}=0,
\qquad
\nu_{\rm I}^{\mu}
=-\mathscr D_{\rm I}h^{\mu\nu}\nabla_{\nu}\mathcal J_{\rm mem}
+O(\nabla^2),
\qquad
h^{\mu\nu}=g^{\mu\nu}+u^{\mu}u^{\nu}.
\]
Thus the first-gradient expansion of the information current is
\begin{equation}
J_{\rm mem}^\mu
=
\mathcal J_{\rm mem}u^\mu
-\mathscr D_{\rm I}h^{\mu\nu}\nabla_\nu\mathcal J_{\rm mem}
+O(\nabla^2).
\label{eq:pert_diffusive_current}
\end{equation}
The Green--Kubo coefficient is
\begin{equation}
\mathscr D_{\rm I}
=
\frac{1}{3\chi_{\rm I}}
\lim_{\omega\to0^+}
\frac{\rho_{J^iJ_i}(\omega,\bm0)}{\omega},
\qquad
\chi_{\rm I}>0.
\label{eq:pert_Green_Kubo}
\end{equation}
Spectral positivity gives
\begin{equation}
\rho_{J^iJ_i}(\omega,\bm0)\geq0
\quad(\omega>0),
\qquad
\mathscr D_{\rm I}\geq0.
\label{eq:pert_diffusion_positivity}
\end{equation}
The linear information equation is
\begin{align}
\delta\mathcal J_{\rm mem}'
+\left(
3\mathcal H+a\overline\Gamma_{\rm I}
+\frac{\mathscr D_{\rm I}k^2}{a}
\right)\delta\mathcal J_{\rm mem}
&=
\overline{\mathcal J}_{\rm mem}
(3\Phi'-\theta_{\rm mem})
\nonumber\\
&\quad
-a\overline{\mathcal J}_{\rm mem}\delta\Gamma_{\rm I}
-a\overline{\mathcal Q}_{\rm I}\Psi.
\label{eq:pert_information_transport}
\end{align}
Its homogeneous Green function is
\begin{equation}
G_{\rm I}(\eta,\eta';k)
=
\exp\left[
-\int_{\eta'}^{\eta}d\bar\eta
\left(
3\mathcal H+a\overline\Gamma_{\rm I}
+\frac{\mathscr D_{\rm I}k^2}{a}
\right)
\right].
\label{eq:pert_information_Green_function}
\end{equation}
Define the exact diffusion scale
\begin{equation}
k_{\rm D}^{-2}(\eta,\eta')
=
\int_{\eta'}^{\eta}
\frac{\mathscr D_{\rm I}(\bar\eta)}{a(\bar\eta)}d\bar\eta.
\label{eq:pert_diffusion_scale}
\end{equation}
Then
\begin{equation}
|G_{\rm I}(\eta,\eta';k)|
\leq
\exp\left[-k^2k_{\rm D}^{-2}(\eta,\eta')\right].
\label{eq:pert_UV_damping}
\end{equation}
The continuous relaxation dynamics therefore supplies an ultraviolet damping
scale without a discrete state-space cutoff.

\subsection{K\"all\'en--Lehmann stability of the radial mode}

The spectral representation used below is the standard K\"all\'en--Lehmann
construction applied to the renormalized physical radial mode; it is not a new
spectral formula introduced in this manuscript \cite{Kallen1952,Lehmann1954}.
For completeness, \(G_R^{(\mu^2)}\) denotes the retarded Green function of the
covariant Klein--Gordon operator,
\[
(-\Box_x+\mu^2)G_R^{(\mu^2)}(x,x')
=\frac{\delta^{(4)}(x-x')}{\sqrt{-g(x)}},
\qquad
G_R^{(\mu^2)}(x,x')=0
\quad\hbox{for }x\notin J^+(x'),
\]
and, when an isolated physical pole is present, its nonnegative spectral
measure may be written
\[
\varrho_q(\mu^2)
=Z_q\,\delta(\mu^2-M_q^2)+\varrho_q^{\rm cont}(\mu^2),
\qquad
Z_q>0,
\qquad
\varrho_q^{\rm cont}(\mu^2)\ge0.
\]
The manuscript-specific use of this standard representation is to test the
positivity of the physical radial memory mode.  The exact retarded radial
propagator has the covariant spectral representation
\begin{equation}
G_{q,R}^{\rm ren}(x,x')
=
\int_0^\infty d\mu^2\,
\varrho_q(\mu^2)
G_R^{(\mu^2)}(x,x'),
\qquad
\varrho_q(\mu^2)\geq0.
\label{eq:pert_Kallen_Lehmann}
\end{equation}
An isolated pole at \(\mu^2=M_q^2\) has weight
\begin{equation}
Z_q
=\varrho_q(\{M_q^2\})>0.
\label{eq:pert_positive_residue}
\end{equation}
The principal quadratic action is
\begin{equation}
\Gamma_{q,{\rm pr}}^{(2)}
=
\frac{Z_q}{2}
\int d\eta\,d^3x\,a^2
\left[(q')^2-\delta^{ij}\partial_iq\partial_jq\right].
\label{eq:pert_radial_principal_action}
\end{equation}
Hence the kinetic and gradient coefficients are equal and positive,
\begin{equation}
\mathcal K_t=Z_q>0,
\qquad
\mathcal K_s=Z_q>0,
\label{eq:pert_positive_kinetic_gradient}
\end{equation}
which proves
\begin{equation}
c_{s,{\rm eff}}^2
=\frac{\mathcal K_s}{\mathcal K_t}
=1\geq0.
\label{eq:pert_effective_sound_speed}
\end{equation}
The radial mode contains no ghost and no Laplacian instability.

The mode equation is
\begin{equation}
q_k''+(2\mathcal H+a\gamma_k)q_k'
+\left(k^2+a^2M_{q,{\rm eff}}^2\right)q_k
=\mathcal S_{q,k},
\label{eq:pert_radial_equation}
\end{equation}
where
\begin{equation}
\gamma_k
=-\frac{Z_k}{\Omega_k}
\operatorname{Im}\Pi_{q,R}^{\rm ren}(\Omega_k,k)
\geq0,
\qquad
M_{q,{\rm eff}}^2\in\operatorname{supp}\varrho_q\subset[0,\infty).
\label{eq:pert_radial_positive_parameters}
\end{equation}
For frozen coefficients the characteristic roots are
\begin{equation}
s_\pm
=-\frac{\gamma_k}{2}
\pm
\sqrt{
\frac{\gamma_k^2}{4}
-\left(\frac{k^2}{a^2}+M_{q,{\rm eff}}^2\right)
},
\label{eq:pert_radial_roots}
\end{equation}
and satisfy
\begin{equation}
\operatorname{Re}s_\pm\leq0.
\label{eq:pert_radial_root_stability}
\end{equation}

\subsection{Exact matter-growth equation}

Pressureless matter is separately conserved:
\begin{equation}
\delta_m'=-\theta_m+3\Phi',
\qquad
\theta_m'+\mathcal H\theta_m-k^2\Psi=0.
\label{eq:pert_matter_equations}
\end{equation}
Eliminating \(\theta_m\) gives
\begin{equation}
\delta_m''+\mathcal H\delta_m'+k^2\Psi
=3(\Phi''+\mathcal H\Phi').
\label{eq:pert_growth_metric}
\end{equation}
Using Eqs.~\eqref{eq:pert_Einstein_00} and
\eqref{eq:pert_momentum_slip_def} yields
\begin{align}
\delta_m''+\mathcal H\delta_m'
-\frac{a^2\overline\rho_m}{2M_{\rm Pl}^2}\delta_m
&=
\frac{a^2}{2M_{\rm Pl}^2}
\left(
\delta\rho_r+\delta\rho_{\rm res}
+\delta\rho_{\rm vac}+2\Pi_{\rm tot}
\right)
\nonumber\\
&\quad
+3\mathcal H(\Phi'+\mathcal H\Psi)
+3(\Phi''+\mathcal H\Phi').
\label{eq:pert_exact_growth}
\end{align}
On subhorizon scales this becomes, in cosmic time,
\begin{align}
\ddot\delta_m+2H\dot\delta_m
-\frac{\overline\rho_m}{2M_{\rm Pl}^2}\delta_m
&=
\frac{1}{2M_{\rm Pl}^2}
\left(
\delta\rho_r+\delta\rho_{\rm res}
+\delta\rho_{\rm vac}+2\Pi_{\rm tot}
\right)
+O\!\left(\frac{a^2H^2}{k^2}\right).
\label{eq:pert_growth_cosmic}
\end{align}
Define
\begin{equation}
\mu_{\rm mem}(k,t)
=
1+
\frac{
\delta\rho_r+\delta\rho_{\rm res}
+\delta\rho_{\rm vac}+2\Pi_{\rm tot}
}{\overline\rho_m\delta_m}.
\label{eq:pert_mu_mem}
\end{equation}
The growth equation is
\begin{equation}
\ddot\delta_m+2H\dot\delta_m
-\frac{\overline\rho_m}{2M_{\rm Pl}^2}
\mu_{\rm mem}(k,t)\delta_m
=O\!\left(\frac{a^2H^2}{k^2}\right).
\label{eq:pert_modified_growth}
\end{equation}
The memory sector modifies structure formation only through the gravitational
source because \(\nabla_\mu T^\mu{}_{\nu}{}^m=0\).

\begin{theorem}[Linear scalar stability]
\label{thm:linear_scalar_stability}
For the positive spectral class
\begin{equation}
\varrho_F\geq0,
\qquad
\varrho_q\geq0,
\qquad
\operatorname{supp}\varrho_q\subset[0,\infty),
\qquad
\mathscr D_{\rm I}\geq0,
\qquad
\Gamma_{\rm I}\geq0,
\label{eq:pert_stability_domain}
\end{equation}
the scalar theory has no negative-residue pole, no negative gradient
coefficient, no ultraviolet diffusive growth, and no propagating vacuum mode.
The main de Sitter branch has \(\Gamma_{\rm vac}=0\).  The optional interaction
extension remains stable for \(\Gamma_{\rm vac}\geq0\).
\end{theorem}

\begin{proof}
Equation~\eqref{eq:pert_positive_residue} makes the radial kinetic residue
positive.  Equation~\eqref{eq:pert_radial_principal_action} gives equal positive
time and spatial principal coefficients, proving
\(c_{s,{\rm eff}}^2=1\).  Positive spectral support excludes a negative
mass-squared pole, and the cut self-energy gives \(\gamma_k\geq0\), so
Eq.~\eqref{eq:pert_radial_root_stability} excludes antidamping.  The
information mode has principal exponent
\begin{equation}
s_{\rm I}(k)
=-\overline\Gamma_{\rm I}
-\frac{\mathscr D_{\rm I}k^2}{a^2}\leq0,
\label{eq:pert_information_root}
\end{equation}
and the main de Sitter vacuum mode has
\begin{equation}
s_{\rm vac}=0.
\label{eq:pert_vacuum_root}
\end{equation}
It is a nonpropagating constant mode after the source ends.  In the optional
interaction extension the same root becomes
\(s_{\rm vac}=-\overline\Gamma_{\rm vac}\leq0\), so the extra interaction adds
damping but no instability.  The vacuum operator contains no spatial principal
term, establishing
\(c_{{\rm char},{\rm vac}}^2=0\).  The metric scalar potentials obey constraint
equations and add no independent scalar graviton.  These statements prove the
theorem.
\end{proof}

The measurable linear responses are the growth rate
\(f=d\ln\delta_m/d\ln a\), the gravitational slip \(\Phi/\Psi\), and the
lensing potential \((\Phi+\Psi)/2\).  Their scale dependence probes the
spectral width, the diffusion scale, and the first-order exchange force.

\section{Covariant Consistency Beyond Linear Order}
\label{sec:consistency}

The continuum theory is defined on the domain
\begin{equation}
\mathfrak D_{\rm cov}
=
\mathfrak D_{\rm I}
\cap
\left\{\varrho_F\geq0\right\}
\cap
\left\{\mathcal Q_{\rm I}\geq0\right\}
\cap
\left\{\rho_{\rm vac}^{\rm mem}\geq0\right\}.
\label{eq:main_covariant_domain}
\end{equation}
Gauge invariance follows because the reduced probability measures are defined
on \(\Gamma_{\rm mem}\), and the relative information is invariant under
simultaneous pushforward of \(\mathbb P\) and \(\mathbb P_\star\).  Finiteness
is the integrability property in Eq.~\eqref{eq:main_information_domain}.

The KMS collision operator is positivity preserving and normalization
preserving.  The H-theorem in Appendix~\ref{app:transport} gives
\begin{equation}
\mathcal Q_{\rm I}\geq0,
\qquad
\nabla_\mu J_{\rm mem}^\mu=-\mathcal Q_{\rm I}.
\label{eq:main_H_theorem_summary}
\end{equation}
The main de Sitter vacuum equation preserves nonnegative density for
nonnegative initial data because its source is nonnegative.  The optional
interaction extension also preserves nonnegative density for
\(\Gamma_{\rm vac}\geq0\).

The complete memory stress tensor is the metric derivative of a
diffeomorphism-invariant 2PI action.  Its conservation is the Ward identity
\begin{equation}
\nabla^\mu T_{\mu\nu}^{\rm mem,tot}=0,
\label{eq:main_consistency_conservation}
\end{equation}
not an externally imposed fluid closure.  The spatial exchange term redistributes
momentum between the reservoir and vacuum components and cancels exactly in
their sum.

The vacuum stress satisfies
\begin{equation}
T_{\mu\nu}^{\rm vac,mem}u^\mu u^\nu
=\rho_{\rm vac}^{\rm mem},
\qquad
\frac13h^{\mu\nu}T_{\mu\nu}^{\rm vac,mem}
=-\rho_{\rm vac}^{\rm mem}.
\label{eq:main_vacuum_density_pressure}
\end{equation}
On the main branch, \(\rho_{\rm vac}^{\rm mem}\) grows only while the memory
source is active and becomes constant when that source ends.  The local stress
then has the exact de Sitter form.  Effective crossings away from this endpoint
belong to the optional interacting-vacuum extension or to the sourced
production epoch; the microscopic kinetic residue remains positive by
Theorem~\ref{thm:linear_scalar_stability}.

\section{Homogeneous Cosmology}
\label{sec:homogeneous}

We now specialize to a spatially flat
Friedmann--Lema\^itre--Robertson--Walker spacetime,
\begin{equation}
\dd s^2=-\dd t^2+a^2(t)\dd\vec x^{\,2},
\qquad
H=\frac{\dot a}{a},
\qquad
u^\mu=(1,0,0,0),
\label{eq:main_FLRW}
\end{equation}
and consider the expanding branch \(H>0\).  Matter and radiation are taken to
be separately conserved.  The main scalar response is the conservative de
Sitter branch \(\Gamma_{\rm vac}=0\): memory energy is deposited into the
vacuum response while the source is active, and the deposited density is
constant after the source ends.  A separate \(\Gamma_{\rm vac}\geq0\) branch is
kept below only as an optional interacting-vacuum extension and as a
stationary-kernel benchmark for future applications.

The total density and pressure are
\begin{equation}
\rho_{\rm tot}
=
\rho_m+\rho_r+\rho_{\rm res}+\rho_{\rm vac}^{\rm mem},
\qquad
p_{\rm tot}
=
\frac13\rho_r+p_{\rm res}-\rho_{\rm vac}^{\rm mem}.
\label{eq:main_rhop_tot}
\end{equation}
The Einstein equations give
\begin{equation}
3M_{\rm Pl}^2H^2
=
\rho_m+\rho_r+\rho_{\rm res}+\rho_{\rm vac}^{\rm mem},
\label{eq:main_Friedmann}
\end{equation}
and
\begin{equation}
-2M_{\rm Pl}^2\dot H
=
\rho_m+\frac43\rho_r+\rho_{\rm res}+p_{\rm res}.
\label{eq:main_Ray}
\end{equation}
The generated vacuum density drops out of
Eq.~\eqref{eq:main_Ray} because
\(\rho_{\rm vac}^{\rm mem}+p_{\rm vac}^{\rm mem}=0\).  It nevertheless affects
the expansion through the Friedmann constraint and the acceleration equation.

The background balance equations on the main de Sitter branch are
\begin{equation}
\dot\rho_m+3H\rho_m=0,
\qquad
\dot\rho_r+4H\rho_r=0,
\label{eq:main_mr}
\end{equation}
\begin{equation}
\dot{\mathcal J}_{\rm mem}
+
3H\mathcal J_{\rm mem}
=
-\Gamma_{\rm I}\mathcal J_{\rm mem},
\label{eq:main_JFLRW}
\end{equation}
\begin{equation}
\dot\rho_{\rm vac}^{\rm mem}
=
\varepsilon_{\rm I}\Gamma_{\rm I}\mathcal J_{\rm mem},
\label{eq:main_vacFLRW}
\end{equation}
and
\begin{equation}
\dot\rho_{\rm res}
+
3H(\rho_{\rm res}+p_{\rm res})
=
-\varepsilon_{\rm I}\Gamma_{\rm I}\mathcal J_{\rm mem}.
\label{eq:main_resFLRW}
\end{equation}
Adding the last two equations gives conservation of the combined
reservoir-plus-vacuum sector.  Together with Eq.~\eqref{eq:main_mr}, this
implies
\begin{equation}
\dot\rho_{\rm tot}
+
3H(\rho_{\rm tot}+p_{\rm tot})=0.
\label{eq:main_totalFLRW}
\end{equation}
The main background system is therefore closed and Bianchi-consistent.  Once
\(\Gamma_{\rm I}\mathcal J_{\rm mem}\to0\), Eq.~\eqref{eq:main_vacFLRW}
gives \(\dot\rho_{\rm vac}^{\rm mem}=0\), so the accumulated density is a
constant de Sitter response.

If an additional interaction of the generated vacuum is specified, the
optional generalized branch is
\begin{equation}
\dot\rho_{\rm vac}^{\rm mem}
=
\varepsilon_{\rm I}\Gamma_{\rm I}\mathcal J_{\rm mem}
-
\Gamma_{\rm vac}\rho_{\rm vac}^{\rm mem},
\label{eq:main_vacFLRW_generalized}
\end{equation}
\begin{equation}
\dot\rho_{\rm res}
+
3H(\rho_{\rm res}+p_{\rm res})
=
-\varepsilon_{\rm I}\Gamma_{\rm I}\mathcal J_{\rm mem}
+
\Gamma_{\rm vac}\rho_{\rm vac}^{\rm mem}.
\label{eq:main_resFLRW_generalized}
\end{equation}
The two interaction terms are equal and opposite, so this extension also
satisfies Eq.~\eqref{eq:main_totalFLRW}.  The energy removed by the optional
\(\Gamma_{\rm vac}\) term is therefore transferred to the complementary
non-vacuum response sector rather than discarded.

The information density has the exact solution
\begin{equation}
\mathcal J_{\rm mem}(t)
=
\mathcal J_{\rm mem,0}
\left(\frac{a_0}{a(t)}\right)^3
\exp\left[
-\int_{t_0}^{t}\Gamma_{\rm I}(s)\dd s
\right].
\label{eq:main_J_solution}
\end{equation}
The two factors have distinct meanings.  The power \(a^{-3}\) is ordinary
dilution of a conserved population, whereas the exponential is intrinsic loss
of information per activated core.  This separation allows the black-hole
number history and the memory-relaxation history to be modeled independently.

Substitution into the main de Sitter equation
Eq.~\eqref{eq:main_vacFLRW} gives
\begin{equation}
\rho_{\rm vac}^{\rm mem}(t)
=
\rho_{\rm vac}^{\rm mem}(t_0)
+
\int_{t_0}^{t}\dd t'\,
\varepsilon_{\rm I}\Gamma_{\rm I}(t')
\mathcal J_{\rm mem}(t').
\label{eq:main_vac_solution}
\end{equation}
The vacuum density is therefore a retarded accumulated record of the past
activated-core population.  After the source vanishes, the integral stops
growing and the physical density remains constant.

For the optional interacting-vacuum extension, the exact solution is
\begin{align}
\rho_{\rm vac}^{\rm mem}(t)
&=
\rho_{\rm vac}^{\rm mem}(t_0)
e^{-\int_{t_0}^{t}\Gamma_{\rm vac}(s)\dd s}
\nonumber\\
&\quad+
\int_{t_0}^{t}\dd t'\,
\varepsilon_{\rm I}\Gamma_{\rm I}(t')
\mathcal J_{\rm mem}(t')
e^{-\int_{t'}^{t}\Gamma_{\rm vac}(s)\dd s}.
\label{eq:main_vac_solution_generalized}
\end{align}
This damping factor is not used in the main black-hole population closure.

The acceleration equation can be written as
\begin{equation}
\frac{\ddot a}{a}
=
-\frac{1}{6M_{\rm Pl}^2}
\left(
\rho_m+2\rho_r+\rho_{\rm res}+3p_{\rm res}
-2\rho_{\rm vac}^{\rm mem}
\right).
\label{eq:main_acceleration}
\end{equation}
Accelerated expansion occurs when
\begin{equation}
2\rho_{\rm vac}^{\rm mem}
>
\rho_m+2\rho_r+\rho_{\rm res}+3p_{\rm res}.
\label{eq:main_acc_condition}
\end{equation}
This condition concerns the total cosmic stress tensor.  It is logically
independent of whether the inferred vacuum parameter is above or below
\(-1\); a growing vacuum density need not dominate the total energy budget,
and the constant de Sitter endpoint may drive acceleration if its magnitude
is sufficiently large.  A decreasing vacuum density occurs only in the
optional interacting-vacuum branch.

For comparison with cosmological data it is useful to express the background
system in the e-fold variable and in dimensionless density parameters.  The
following derivation also separates the condition for accelerated expansion
from the sign of the effective vacuum-density evolution.

Introduce the e-fold variable
\begin{equation}
    N=\ln\frac{a}{a_0}.
    \label{eq:efold_def_sec7}
\end{equation}
For every differentiable scalar \(X(t)\),
\begin{equation}
    \frac{dX}{dN}
    =
    \frac{1}{H}\frac{dX}{dt}.
    \label{eq:dNdT_sec7}
\end{equation}
Equations~\eqref{eq:main_JFLRW}, \eqref{eq:main_vacFLRW}, and
\eqref{eq:main_resFLRW} become
\begin{equation}
    \frac{d\mathcal{J}_{\rm mem}}{dN}
    =
    -3\mathcal{J}_{\rm mem}
    -
    \frac{\Gamma_{\rm I}}{H}\mathcal{J}_{\rm mem},
    \label{eq:Jmem_N_sec7}
\end{equation}
\begin{equation}
    \frac{d\rho_{\rm vac}^{\rm mem}}{dN}
    =
    \frac{\varepsilon_{\rm I}\Gamma_{\rm I}}{H}\mathcal{J}_{\rm mem},
    \label{eq:rho_vac_N_sec7}
\end{equation}
and
\begin{equation}
    \frac{d\rho_{\rm res}}{dN}
    =
    -3
    \left(
        \rho_{\rm res}+p_{\rm res}
    \right)
    -
    \frac{\varepsilon_{\rm I}\Gamma_{\rm I}}{H}\mathcal{J}_{\rm mem}.
    \label{eq:rho_res_N_sec7}
\end{equation}
For the optional interacting-vacuum branch, the last two equations acquire the
opposite terms
\begin{equation}
    \left.\frac{d\rho_{\rm vac}^{\rm mem}}{dN}\right|_{\rm int}
    =
    \frac{\varepsilon_{\rm I}\Gamma_{\rm I}}{H}\mathcal{J}_{\rm mem}
    -
    \frac{\Gamma_{\rm vac}}{H}\rho_{\rm vac}^{\rm mem},
    \label{eq:rho_vac_N_generalized_sec7}
\end{equation}
\begin{equation}
    \left.\frac{d\rho_{\rm res}}{dN}\right|_{\rm int}
    =
    -3(\rho_{\rm res}+p_{\rm res})
    -
    \frac{\varepsilon_{\rm I}\Gamma_{\rm I}}{H}\mathcal{J}_{\rm mem}
    +
    \frac{\Gamma_{\rm vac}}{H}\rho_{\rm vac}^{\rm mem}.
    \label{eq:rho_res_N_generalized_sec7}
\end{equation}

Define the dimensionless density parameters
\begin{equation}
    \Omega_i
    =
    \frac{\rho_i}{3M_{\rm Pl}^2H^2},
    \qquad
    i\in
    \left\{
        m,r,{\rm res},{\rm vac}
    \right\},
    \label{eq:Omega_def_sec7}
\end{equation}
where
\begin{equation}
    \rho_{\rm vac}
    =
    \rho_{\rm vac}^{\rm mem}.
    \label{eq:rho_vac_short_sec7}
\end{equation}
Equation~\eqref{eq:main_Friedmann} gives the algebraic constraint
\begin{equation}
    \Omega_m+\Omega_r+\Omega_{\rm res}+\Omega_{\rm vac}=1 .
    \label{eq:Omega_constraint_sec7}
\end{equation}

The effective total equation-of-state parameter is
\begin{equation}
    w_{\rm tot}
    =
    \frac{p_{\rm tot}}{\rho_{\rm tot}}.
    \label{eq:w_tot_def_sec7}
\end{equation}
Using Eqs.~\eqref{eq:main_rhop_tot} and \eqref{eq:main_rhop_tot},
\begin{equation}
    w_{\rm tot}
    =
    \frac{
        \rho_r/3
        +
        p_{\rm res}
        -
        \rho_{\rm vac}^{\rm mem}
    }{
        \rho_m+\rho_r+\rho_{\rm res}+\rho_{\rm vac}^{\rm mem}
    } .
    \label{eq:w_tot_explicit_sec7}
\end{equation}
With Eq.~\eqref{eq:main_Friedmann}, this becomes
\begin{equation}
    w_{\rm tot}
    =
    \frac{1}{3}\Omega_r
    +
    w_{\rm res}\Omega_{\rm res}
    -
    \Omega_{\rm vac},
    \qquad
    w_{\rm res}
    =
    \frac{p_{\rm res}}{\rho_{\rm res}} .
    \label{eq:w_tot_omega_sec7}
\end{equation}

The deceleration parameter is
\begin{equation}
    q
    =
    -\frac{\ddot a}{aH^2}.
    \label{eq:q_def_sec7}
\end{equation}
Using
\begin{equation}
    \frac{\ddot a}{a}
    =
    \dot H+H^2,
    \label{eq:addot_relation_sec7}
\end{equation}
and the standard consequence of Eqs.~\eqref{eq:main_Friedmann} and
\eqref{eq:main_Ray},
\begin{equation}
    \frac{\ddot a}{a}
    =
    -\frac{1}{6M_{\rm Pl}^2}
    \left(
        \rho_{\rm tot}
        +
        3p_{\rm tot}
    \right),
    \label{eq:acceleration_general_sec7}
\end{equation}
one obtains
\begin{equation}
    q
    =
    \frac{1}{2}
    \left(
        1+3w_{\rm tot}
    \right).
    \label{eq:q_wtot_sec7}
\end{equation}
Substitution of Eq.~\eqref{eq:w_tot_omega_sec7} gives
\begin{equation}
    q
    =
    \frac{1}{2}
    \left[
        1
        +
        \Omega_r
        +
        3w_{\rm res}\Omega_{\rm res}
        -
        3\Omega_{\rm vac}
    \right].
    \label{eq:q_omega_sec7}
\end{equation}

The acceleration condition is
\begin{equation}
    \ddot a>0
    \quad
    \Longleftrightarrow
    \quad
    \rho_{\rm tot}+3p_{\rm tot}<0 .
    \label{eq:acc_condition_general_sec7}
\end{equation}
Using Eq.~\eqref{eq:main_rhop_tot}, this is precisely the density condition
Eq.~\eqref{eq:main_acc_condition}.  In density-parameter form,
\begin{equation}
    2\Omega_{\rm vac}
    >
    \Omega_m
    +
    2\Omega_r
    +
    \Omega_{\rm res}
    +
    3w_{\rm res}\Omega_{\rm res}.
    \label{eq:acc_condition_omega_sec7}
\end{equation}

The dimensionless variables above will be used in
Sec.~\ref{sec:regimes} to separate the main de Sitter response from the optional interaction regimes.

\section{Stationary-Kernel FLRW Consistency Benchmark}
\label{sec:numerical_background}

The main cosmological response of this paper is the conservative de Sitter
branch in Section~\ref{sec:homogeneous}.  The present section is kept only as
an independent benchmark of the optional interacting-vacuum extension.  It is
not used for the population normalization or for the persistent-vacuum result.
We take \(\Gamma_{\rm I}\) and the optional interaction rate
\(\Gamma_{\rm vac}\) to be constant over the integration interval and set
\(p_{\rm res}=0\).  This benchmark asks whether a future model with such an
extra interaction can remain dynamically consistent; it does not replace the
main \(\Gamma_{\rm vac}=0\) response.

Let
\begin{equation}
\rho_{c0}=3M_{\rm Pl}^2H_0^2,
\qquad
E=\frac{H}{H_0},
\qquad
x_i=\frac{\rho_i}{\rho_{c0}},
\qquad
j=\frac{\varepsilon_{\rm I}\mathcal J_{\rm mem}}{\rho_{c0}},
\label{eq:num_bg_variables}
\end{equation}
and define the dimensionless spectral moments
\begin{equation}
g_{\rm I}=\frac{\Gamma_{\rm I}}{H_0},
\qquad
g_{\rm vac}=\frac{\Gamma_{\rm vac}}{H_0}.
\label{eq:num_bg_rates}
\end{equation}
For \(N=\ln a\), Eqs.~\eqref{eq:main_JFLRW},
\eqref{eq:main_vacFLRW_generalized}, and
\eqref{eq:main_resFLRW_generalized} become
\begin{align}
\frac{dj}{dN}
&=
-\left(3+\frac{g_{\rm I}}{E}\right)j,
\label{eq:num_bg_j}
\\
\frac{dx_{\rm vac}}{dN}
&=
\frac{g_{\rm I}j-g_{\rm vac}x_{\rm vac}}{E},
\label{eq:num_bg_vac}
\\
\frac{dx_{\rm res}}{dN}
&=
-3x_{\rm res}
-\frac{g_{\rm I}j-g_{\rm vac}x_{\rm vac}}{E},
\label{eq:num_bg_res}
\end{align}
with the algebraic Friedmann equation
\begin{equation}
E^2
=
\Omega_{m0}e^{-3N}
+
\Omega_{r0}e^{-4N}
+
x_{\rm res}
+
x_{\rm vac}.
\label{eq:num_bg_friedmann}
\end{equation}
The transfer term in Eqs.~\eqref{eq:num_bg_vac} and
\eqref{eq:num_bg_res} is identical and opposite, so the numerical system
preserves the same Bianchi closure as the covariant equations.

We initialize the integration at \(z_i=20\) with
\(x_{\rm vac}(z_i)=0\) and \(x_{\rm res}(z_i)=j(z_i)=x_i\).  The equality of
the two initial amplitudes is an initial matching condition: at the starting
surface the non-vacuum memory energy is taken to be entirely in the
convertible information-carrying reservoir.  The optional vacuum-interaction term subsequently transfers energy back to
\(x_{\rm res}\), so \(x_{\rm res}\) and \(j\) do not remain equal.  The benchmark parameters are
\begin{table}[H]
\centering
\caption{Numerical background benchmark.  The value of \(x_i\) is fixed by
the flatness condition \(E(0)=1\); it is not an additional late-time density
parameter.}
\label{tab:num_bg_benchmark}
\begin{tabular}{ccccc}
\toprule
\(\Omega_{m0}\) & \(\Omega_{r0}\) & \(z_i\) &
\(g_{\rm I}\) & \(g_{\rm vac}\) \\
\midrule
0.315 & \(9.2\times10^{-5}\) & 20 & 10 & 0.05 \\
\bottomrule
\end{tabular}
\end{table}
The shooting condition gives
\begin{equation}
x_i=7.45307067765,
\qquad
\frac{x_i}{E^2(z_i)}
=
2.53285\times10^{-3}.
\label{eq:num_bg_initial_fraction}
\end{equation}
Thus the memory reservoir contributes only about \(0.25\%\) of the total
density at the starting redshift even though its density is several times the
present critical density.

Equations~\eqref{eq:num_bg_j}--\eqref{eq:num_bg_friedmann} were integrated
with an eighth-order Dormand--Prince method, relative tolerance
\(10^{-11}\), absolute tolerance \(10^{-13}\), and maximum step
\(\Delta N=0.02\).  The final algebraic flatness residual is
\(6.7\times10^{-16}\).  Repeating the integration with tolerances between
\(10^{-8}\) and \(10^{-12}\) changes the final densities by less than
\(2.4\times10^{-12}\) in relative terms.

\begin{figure}[H]
\centering
\includegraphics[width=0.72\linewidth]{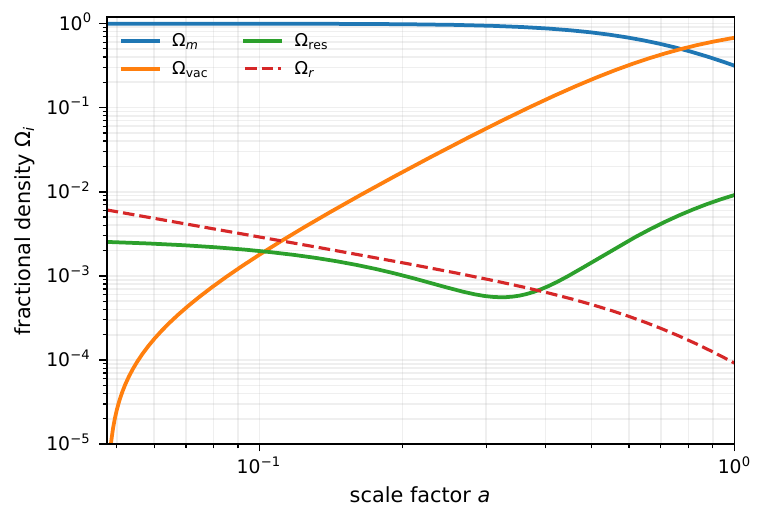}
\caption{Numerical FLRW evolution of the density fractions for the benchmark
in Table~\ref{tab:num_bg_benchmark}.  A sub-percent memory reservoir at
\(z=20\) is depleted into a non-diluting vacuum component, which becomes
dominant only after the ordinary matter density has fallen.}
\label{fig:num_bg_fractions}
\end{figure}

Figure~\ref{fig:num_bg_fractions} shows the conversion history.  The initial
reservoir first behaves as a dilute matterlike component, while irreversible
depletion feeds a vacuum density that does not acquire the \(a^{-3}\)
dilution factor.  At \(z=0\) the integration gives
\begin{equation}
\Omega_{{\rm vac},0}=0.6757719,
\qquad
\Omega_{{\rm res},0}=9.13608\times10^{-3}.
\label{eq:num_bg_final}
\end{equation}
The generated vacuum is therefore a retarded record of depleted memory rather
than a constant inserted into the action.

\begin{figure}[H]
\centering
\includegraphics[width=0.72\linewidth]{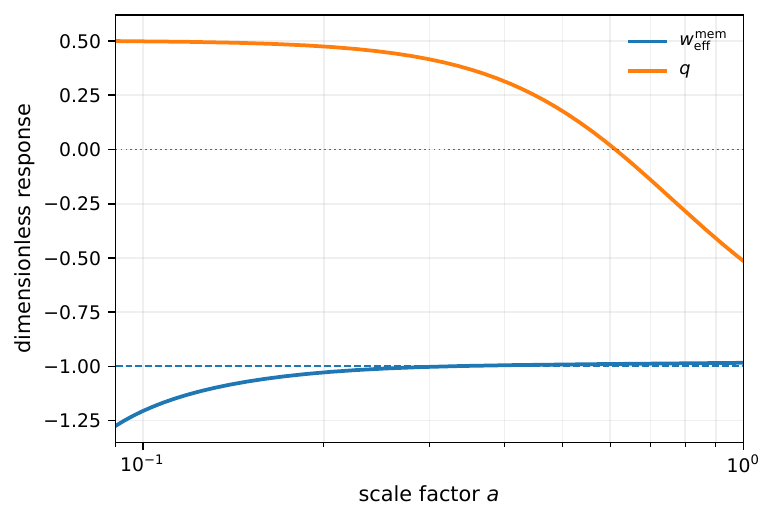}
\caption{Effective vacuum equation of state and total deceleration parameter.
The vacuum crosses \(w_{\rm eff}^{\rm mem}=-1\) when the microscopic source
and optional vacuum-interaction terms balance, whereas cosmic acceleration begins later
when \(q=0\).  The local vacuum stress always satisfies
\(p_{\rm vac}=-\rho_{\rm vac}\); the crossing is entirely an exchange effect.}
\label{fig:num_bg_dynamics}
\end{figure}

The effective vacuum equation of state is obtained from the computed source,
\begin{equation}
w_{\rm eff}^{\rm mem}
=
-1-
\frac{1}{3x_{\rm vac}}
\frac{dx_{\rm vac}}{dN}
=
-1-
\frac{g_{\rm I}j-g_{\rm vac}x_{\rm vac}}
{3E x_{\rm vac}}.
\label{eq:num_bg_weff}
\end{equation}
The crossing \(w_{\rm eff}^{\rm mem}=-1\) therefore occurs at the exact
balance point
\begin{equation}
g_{\rm I}j=g_{\rm vac}x_{\rm vac}.
\label{eq:num_bg_balance}
\end{equation}
The numerical solution reaches this surface at
\(z=2.15046\).  The deceleration parameter changes sign at
\(z=0.63355\).  These two events are distinct: the first is controlled by
memory conversion versus the optional vacuum-interaction transfer, while the second is controlled by
the total stress tensor.  Figure~\ref{fig:num_bg_dynamics} displays both
quantities.  Over \(0\le z\le20\), the largest fractional difference in
\(H(z)\) relative to a flat \(\Lambda\)CDM background with the same
\(\Omega_{m0}\) and \(\Omega_{r0}\) is \(2.70\times10^{-3}\).  This comparison
is a dynamical benchmark rather than a cosmological parameter fit.

\section{Numerical FLRW Mode Evolution and Spectral Stability}
\label{sec:numerical_perturbations}

The linear equations in Section~\ref{sec:linear_perturbations} contain two
different kinds of information.  Their homogeneous operators determine
whether the physical modes grow without forcing, whereas the terms containing
metric perturbations, velocity divergence, and the retarded variations
\(\delta\Gamma_A\) determine how those stable modes are driven.  A stability
calculation must therefore propagate the homogeneous operators before any
model-dependent forcing kernel is supplied.  This avoids introducing an
independent perturbative equation of state for the reservoir, whose stress
response is already defined by metric variation of the 2PI action.

For the radial mode, Eq.~\eqref{eq:pert_radial_equation} becomes in cosmic
time
\begin{equation}
\ddot q_k
+
(3H+\gamma_k)\dot q_k
+
\left(
\frac{k^2}{a^2}+M_{q,{\rm eff}}^2
\right)q_k
=0
\label{eq:num_q_cosmic}
\end{equation}
for the homogeneous stability problem.  With
\(K=k/H_0\),
\(\widehat M=M_{q,{\rm eff}}/H_0\),
\(\widehat\gamma=\gamma_k/H_0\), and
\(\epsilon_H=-d\ln H/dN\), this is
\begin{equation}
\frac{d^2q_k}{dN^2}
+
\left(
3-\epsilon_H+\frac{\widehat\gamma}{E}
\right)
\frac{dq_k}{dN}
+
\left[
\frac{K^2}{a^2E^2}
+
\frac{\widehat M^2}{E^2}
\right]q_k
=0.
\label{eq:num_q_N}
\end{equation}
For a frozen FLRW background the physical-time roots are
\begin{equation}
\frac{s_\pm^{\rm FLRW}}{H_0}
=
-\frac{3E+\widehat\gamma}{2}
\pm
\sqrt{
\frac{(3E+\widehat\gamma)^2}{4}
-
\left[
\left(\frac{K}{a}\right)^2+\widehat M^2
\right]
}.
\label{eq:num_q_roots}
\end{equation}
Their real parts are nonpositive for
\(E>0\), \(\widehat\gamma\ge0\), and \(\widehat M^2\ge0\).
Hubble expansion therefore strengthens, rather than weakens, the local damping
condition in Eq.~\eqref{eq:pert_radial_root_stability}.

\begin{figure}[H]
\centering
\includegraphics[width=0.72\linewidth]{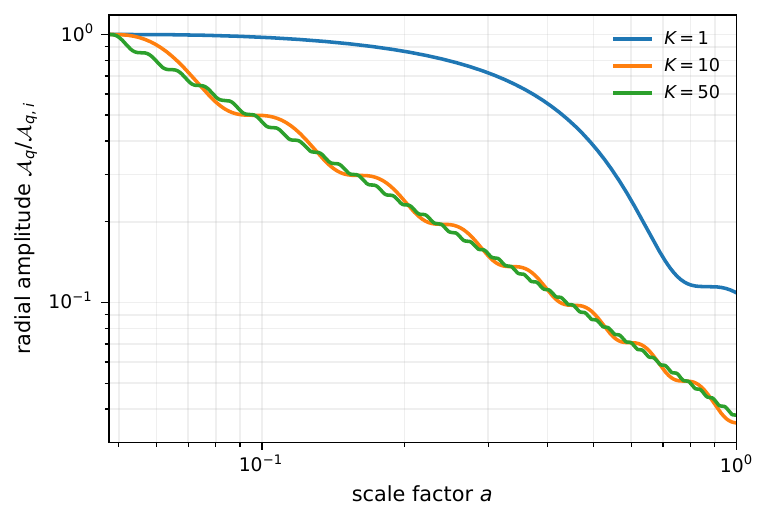}
\caption{Energy-normalized radial-mode amplitude on the numerical FLRW
background.  The positive residue, positive mass support, Hubble friction, and
nonnegative spectral width produce decay for all displayed wavelengths.}
\label{fig:num_radial_stability}
\end{figure}

For the numerical propagation we take the positive spectral benchmark
\begin{equation}
\widehat M=5,
\qquad
\widehat\gamma=0.5,
\qquad
\widehat{\mathscr D}=H_0\mathscr D_{\rm I}=10^{-6}.
\label{eq:num_pert_benchmark}
\end{equation}
The stability statement does not rely on these particular positive values;
they set the oscillation and diffusion scales of the displayed realization.
For \(q_k(N_i)=1\) and \(dq_k/dN|_{N_i}=0\), define the
energy-normalized amplitude
\begin{equation}
\mathcal A_q
=
\left[
q_k^2+
\frac{1}{\omega_N^2}
\left(\frac{dq_k}{dN}\right)^2
\right]^{1/2},
\qquad
\omega_N^2
=
\frac{K^2}{a^2E^2}
+\frac{\widehat M^2}{E^2}.
\label{eq:num_q_amplitude}
\end{equation}
Figure~\ref{fig:num_radial_stability} shows monotonic damping for
\(K=1,10,50\).  At \(z=0\),
\(\mathcal A_q/\mathcal A_{q,i}\) equals
\(0.1086\), \(0.0355\), and \(0.0380\), respectively.
A direct scan over \(0\le K\le1000\) and \(0\le z\le20\) gives
\begin{equation}
\max \operatorname{Re}
\left(s_+^{\rm FLRW}\right)
=
-0.1533\,H_0<0,
\label{eq:num_q_stability_margin}
\end{equation}
with the least negative value occurring at the largest background Hubble rate
and \(K=0\).  No radial mode grows.

The homogeneous information operator is common to both branches.  The vacuum
operator written below uses the optional constant-interaction benchmark of
Section~\ref{sec:numerical_background}; the main de Sitter branch is obtained
exactly by setting \(g_{\rm vac}=0\).  Writing
\(\delta j=\varepsilon_{\rm I}\delta\mathcal J_{\rm mem}/\rho_{c0}\) and
\(\delta v=\delta\rho_{\rm vac}/\rho_{c0}\), the constant-kernel benchmark
gives
\begin{align}
\frac{d\,\delta j}{dN}
&=
-\left[
3+\frac{g_{\rm I}}{E}
+
\frac{\widehat{\mathscr D}K^2}{a^2E}
\right]\delta j,
\label{eq:num_dj}
\\
\frac{d\,\delta v}{dN}
&=
-\frac{g_{\rm vac}}{E}\delta v
+
\frac{g_{\rm I}}{E}\delta j.
\label{eq:num_dv}
\end{align}
Equation~\eqref{eq:num_dj} has the exact solution
\begin{equation}
\delta j(N,K)
=
\delta j_i
e^{-3(N-N_i)}
\exp\left[
-g_{\rm I}\int_{N_i}^{N}\frac{d\bar N}{E}
\right]
T_{\rm I}(K,N),
\label{eq:num_dj_solution}
\end{equation}
where the scale-dependent transfer function is
\begin{equation}
T_{\rm I}(K,N)
=
\exp\left[
-\widehat{\mathscr D}K^2
\int_{N_i}^{N}
\frac{d\bar N}{a^2E}
\right].
\label{eq:num_transfer}
\end{equation}
This is the numerical form of the exact Green--Kubo damping factor in
Eq.~\eqref{eq:pert_UV_damping}; no fitted cutoff is introduced.

\begin{figure}[H]
\centering
\includegraphics[width=0.72\linewidth]{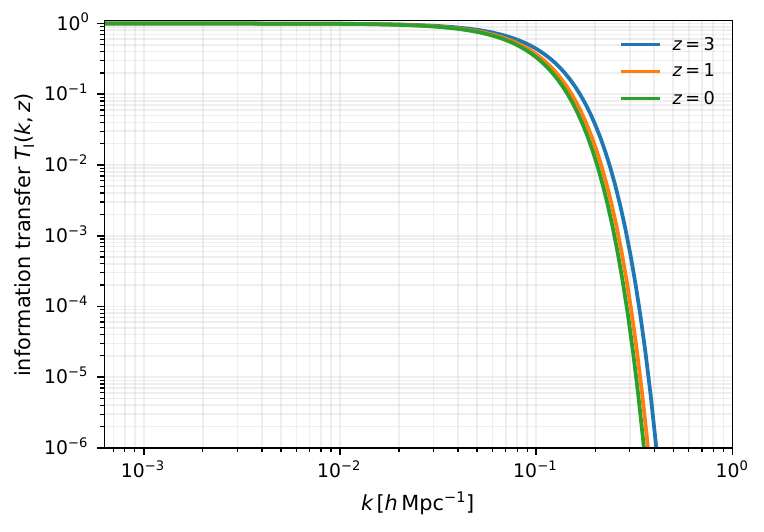}
\caption{Exact information transfer function from
Eq.~\eqref{eq:num_transfer}.  Positive Green--Kubo diffusion produces a
Gaussian ultraviolet suppression with a redshift-dependent damping scale,
rather than a hard state-space or momentum cutoff.}
\label{fig:num_diffusion}
\end{figure}

Define
\begin{equation}
K_{\rm D}^{-2}(N)
=
\widehat{\mathscr D}
\int_{N_i}^{N}\frac{d\bar N}{a^2E}.
\label{eq:num_KD}
\end{equation}
For the benchmark,
\begin{equation}
K_{\rm D}(0)=285.763,
\qquad
k_{\rm D}(0)=0.09532\,h\,{\rm Mpc}^{-1},
\label{eq:num_kD_result}
\end{equation}
where \(k/H_0=K\) and
\(H_0/c=3.3356\times10^{-4}\,h\,{\rm Mpc}^{-1}\).
Figure~\ref{fig:num_diffusion} shows the resulting Gaussian suppression.
Modes below the damping scale retain the information perturbation, whereas
shorter modes are removed continuously by the positive spectral diffusion
coefficient.

\begin{figure}[H]
\centering
\includegraphics[width=0.72\linewidth]{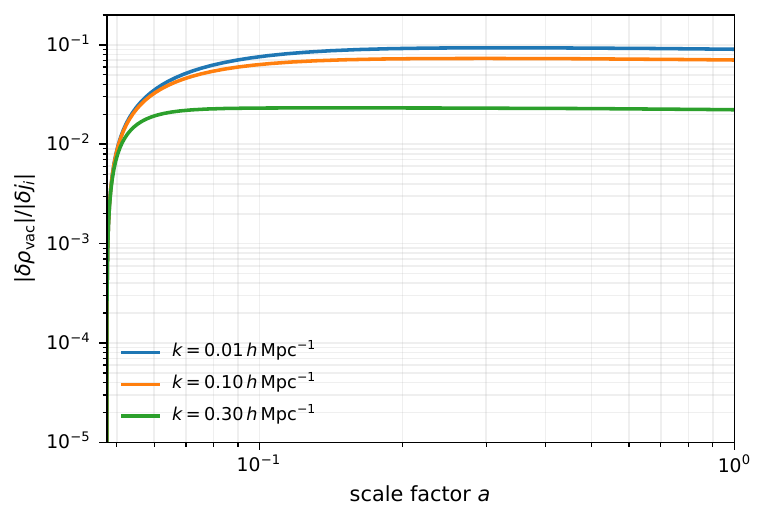}
\caption{Retarded vacuum-density response to a unit initial information
perturbation.  Increasing \(k\) suppresses the source through
Eq.~\eqref{eq:num_transfer}; the vacuum response remains first order and
nonpropagating.}
\label{fig:num_vac_response}
\end{figure}

For the optional interaction benchmark, the vacuum perturbation is the retarded
response to this damped source:
\begin{align}
\delta v(N)
&=
e^{-g_{\rm vac}\int_{N_i}^{N}d\bar N/E}
\bigg[
\delta v_i
+
\int_{N_i}^{N}
\frac{g_{\rm I}}{E(N')}
\delta j(N')
\nonumber\\
&\hspace{26mm}\times
e^{g_{\rm vac}\int_{N_i}^{N'}d\bar N/E}
\,dN'
\bigg].
\label{eq:num_vac_retarded}
\end{align}
Figure~\ref{fig:num_vac_response} shows this response for
\(k=0.01,0.10,\) and \(0.30\,h\,{\rm Mpc}^{-1}\).  The vacuum itself has no
propagating spatial principal term; its scale dependence is inherited from
the diffusive information source.  Direct integration of
Eqs.~\eqref{eq:num_dj}--\eqref{eq:num_dv} agrees at \(z=0\) with the exact
Green-function expression for \(\delta j\) to a maximum relative error of
\(2.3\times10^{-14}\) over these modes.  Tightening the radial-mode
integration by two orders of magnitude changes its final phase-space vector by
less than \(2.4\times10^{-13}\) in relative terms.

The calculation therefore verifies the stability mechanisms separately: the
physical radial pole is a damped hyperbolic mode, while the information sector
is a damped diffusive mode that drives a causal first-order vacuum response.
For the main de Sitter branch, \(g_{\rm vac}=0\), so the generated vacuum is not
subject to a second decay.  A numerical prediction for
\(\mu_{\rm mem}(k,z)\), gravitational slip, or \(f\sigma_8\) additionally
requires the full linear metric response of
\(T_{\mu\nu}^{\rm res}=\overline T_{\mu\nu}^{\rm mh}
-T_{\mu\nu}^{\rm vac,mem}\).  That response is fixed in principle by the same
2PI metric variation, but it cannot be replaced consistently by an
independent pressureless-fluid closure without specifying the corresponding
spectral stress kernel.

\section{De Sitter Vacuum Response and Generalized Interaction Regimes}
\label{sec:regimes}

The instantaneous scalar stress always obeys
\(p_{\rm vac}^{\rm mem}=-\rho_{\rm vac}^{\rm mem}\).  The main branch of the
model is Eq.~\eqref{eq:main_vacFLRW},
\begin{equation}
\dot\rho_{\rm vac}^{\rm mem}
=
\varepsilon_{\rm I}\Gamma_{\rm I}\mathcal J_{\rm mem}
\geq0.
\label{eq:main_desitter_density_law}
\end{equation}
Thus the scalar density is produced while the memory source is active and is
constant after that source ends.  For comparison with observational fits, define
\begin{equation}
w_{\rm eff}^{\rm mem}
=
-1-\frac{1}{3H}
\frac{\dd\ln\rho_{\rm vac}^{\rm mem}}{\dd t}.
\label{eq:main_weff_def}
\end{equation}
On the main branch,
\begin{equation}
w_{\rm eff}^{\rm mem}
=
-1-
\frac{\varepsilon_{\rm I}\Gamma_{\rm I}\mathcal J_{\rm mem}}
{3H\rho_{\rm vac}^{\rm mem}}.
\label{eq:main_weff}
\end{equation}
While the source is nonzero, the density grows and this inferred parameter is
at or below \(-1\).  When the source ends,
\begin{equation}
\Gamma_{\rm I}\mathcal J_{\rm mem}=0
\quad\Longrightarrow\quad
\dot\rho_{\rm vac}^{\rm mem}=0,
\qquad
w_{\rm eff}^{\rm mem}=-1.
\label{eq:main_desitter_endpoint}
\end{equation}
This is the de Sitter endpoint used in the black-hole population calculation.
It requires no second relaxation of the deposited scalar energy.

Define the main source strength
\begin{equation}
\mathcal A
=
\frac{\varepsilon_{\rm I}\Gamma_{\rm I}\mathcal J_{\rm mem}}
{3H\rho_{\rm vac}^{\rm mem}}\geq0.
\label{eq:main_A}
\end{equation}
Then
\begin{equation}
w_{\rm eff}^{\rm mem}=-1-\mathcal A,
\qquad
\mathcal G_{\rm vac}
\equiv
\frac{\dd\ln\rho_{\rm vac}^{\rm mem}}{\dd N}
=3\mathcal A,
\qquad N=\ln(a/a_0).
\label{eq:main_desitter_growth}
\end{equation}
The source therefore controls only the production history.  After production
ends, \(\mathcal A=0\), the physical density is constant, and the local stress
is exactly vacuum-like.

For future studies of an additional interaction of the generated vacuum, the
generalized branch Eq.~\eqref{eq:main_vacFLRW_generalized} is retained.  Define
\begin{equation}
\mathcal B
=
\frac{\Gamma_{\rm vac}}{3H}\geq0.
\label{eq:main_B}
\end{equation}
Then the generalized interaction branch has
\begin{equation}
w_{\rm eff}^{\rm mem}=-1-\mathcal A+\mathcal B,
\qquad
\mathcal G_{\rm vac}=3(\mathcal A-\mathcal B).
\label{eq:main_weff_AB}
\end{equation}
Its positive-density state space separates into
\begin{equation}
\begin{array}{c|c|c|c}
\text{Regime}
&
\text{Condition}
&
\dot\rho_{\rm vac}^{\rm mem}
&
w_{\rm eff}^{\rm mem}
\\[1mm]\hline
\mathscr D_+
&
\varepsilon_{\rm I}\Gamma_{\rm I}\mathcal J_{\rm mem}
>
\Gamma_{\rm vac}\rho_{\rm vac}^{\rm mem}
&
>0
&
<-1
\\[1mm]
\mathscr D_0
&
\varepsilon_{\rm I}\Gamma_{\rm I}\mathcal J_{\rm mem}
=
\Gamma_{\rm vac}\rho_{\rm vac}^{\rm mem}
&
=0
&
=-1
\\[1mm]
\mathscr D_-
&
\varepsilon_{\rm I}\Gamma_{\rm I}\mathcal J_{\rm mem}
<
\Gamma_{\rm vac}\rho_{\rm vac}^{\rm mem}
&
<0
&
>-1
\end{array}.
\label{eq:main_regime_table}
\end{equation}
These three regimes belong to the optional interaction extension.  The main
model has \(\mathcal B=0\); after the memory source ends it lies at the exact
constant-density endpoint \(\mathscr D_0\).

It is useful to distinguish constant physical density from constant density
fraction.  With
\begin{equation}
\Omega_{\rm vac}
=
\frac{\rho_{\rm vac}^{\rm mem}}{3M_{\rm Pl}^2H^2},
\label{eq:main_Omega}
\end{equation}
one finds for the generalized branch
\begin{equation}
\frac{\dd\ln\Omega_{\rm vac}}{\dd N}
=
3(\mathcal A-\mathcal B)+3(1+w_{\rm tot}).
\label{eq:main_Omega_evolution}
\end{equation}
On the main branch \(\mathcal B=0\).  After the source ends
\(\mathcal A=0\), so \(\rho_{\rm vac}^{\rm mem}\) is constant even though
\(\Omega_{\rm vac}\) continues to change while \(H\) changes.

The information density still obeys
\begin{equation}
\frac{\dd\ln\mathcal J_{\rm mem}}{\dd N}
=
-3-\frac{\Gamma_{\rm I}}{H}\leq-3.
\label{eq:main_J_monotone}
\end{equation}
Thus the activated-core information density decreases monotonically.  The
vacuum density does not need to follow that decay: on the main branch it is the
accumulated scalar response produced by the loss of memory information, and it
remains constant once the transfer is complete.

For completeness, the generalized density-fraction equation is
\begin{equation}
    \frac{d\Omega_{\rm vac}}{dN}
    =
    3\Omega_{\rm vac}
    \left[
        \mathcal A-\mathcal B
        +1
        +\frac{1}{3}\Omega_r
        +w_{\rm res}\Omega_{\rm res}
        -\Omega_{\rm vac}
    \right].
    \label{eq:Omegavac_evolution_explicit_sec8}
\end{equation}
A constant density fraction therefore requires
\begin{equation}
\mathcal A-\mathcal B
+1
+\frac{1}{3}\Omega_r
+w_{\rm res}\Omega_{\rm res}
-\Omega_{\rm vac}=0,
\label{eq:F0_condition_sec8}
\end{equation}
whereas the physical de Sitter endpoint of the main branch is simply
\(\mathcal A=\mathcal B=0\) with constant \(\rho_{\rm vac}^{\rm mem}\).

\section{Unified Memory Relaxation: Evaporation and Vacuum Production}
\label{sec:unified_relaxation}

The finite-core and cosmological descriptions can now be joined without
introducing a second energy source.  The companion evaporation calculation
starts from Eq.~\eqref{eq:main_core_energy_law} and opens the resolved memory
sector through a compensating response tensor \cite{RhythmEvap2026},
\begin{equation}
\nabla_\mu T_{\rm mem}^{\mu\nu}
=-Q_{\rm rel}^{\nu},
\qquad
\nabla_\mu T_{\rm resp}^{\mu\nu}
=Q_{\rm rel}^{\nu},
\qquad
Q_{\rm rel}^{\nu}=\mathcal R_{\rm mem}U^\nu.
\label{eq:unified_exchange}
\end{equation}
Hence
\begin{equation}
\nabla_\mu\left(T_{\rm mem}^{\mu\nu}
+T_{\rm resp}^{\mu\nu}\right)=0.
\label{eq:unified_total_conservation}
\end{equation}
Energy removed from the core is therefore transferred inside one closed
gravity--response system; it is never discarded.

\subsection{Foundational derivation of the scalar vacuum density}
\label{sec:unified_density_derivation}

The full finite-core derivation is given in
Ref.~\cite{RhythmDeSitter2026}.  We reproduce only the
short source-transfer step needed to identify the scalar response in the
present paper.  After finite-core isotropization has removed heat flux and
trace-free stress, write the most general isotropic receiving tensor as
\[
T_V^{\mu\nu}
=(\rho_V+p_V)U^\mu U^\nu+p_V g^{\mu\nu}.
\]
The positive memory-relaxation scalar obeys
\(\mathcal R_{\rm mem}\ge0\), and the local finite-core transfer law proved in
Ref.~\cite{RhythmDeSitter2026} is
\[
\dot\rho_V\equiv U^\mu\nabla_\mu\rho_V
=\mathcal R_{\rm mem}.
\]
The receiving-sector conservation law
\(\nabla_\mu T_V^{\mu\nu}=\mathcal R_{\rm mem}U^\nu\) gives, after projection
along \(U^\mu\),
\[
\dot\rho_V+\theta(\rho_V+p_V)=\mathcal R_{\rm mem},
\qquad
\theta\equiv\nabla_\mu U^\mu.
\]
Subtracting the local density-transfer law yields
\[
\theta(\rho_V+p_V)=0.
\]
On every open interval of genuine core contraction or expansion,
\(\theta\ne0\), so covariant conservation fixes
\[
p_V=-\rho_V.
\]
If \(\theta\) vanishes at an isolated turning point, the same relation extends
through that point by continuity.  The spatial projection then gives
\(D_\mu\rho_V=0\), so the generated scalar density is homogeneous on each
connected comoving core slice.  Thus the vacuum-like equation of state is a
consequence of source transfer and the Bianchi identity, not an assumption.

The density itself follows directly from relaxation.  If the scalar response
is absent at the activation time \(\tau_a\), then
\[
\rho_V(\tau)
=\int_{\tau_a}^{\tau}d\tau'\,\mathcal R_{\rm mem}(\tau')\ge0.
\]
For nontrivial relaxation it is positive.  The finite-reservoir and
nonfocusing results of Ref.~\cite{RhythmDeSitter2026}
make the endpoint integral finite on the physical branch.  When relaxation
ends, \(\mathcal R_{\rm mem}\to0\), so
\(\dot\rho_V\to0\); together with \(D_\mu\rho_V=0\), this gives
\(\nabla_\mu\rho_{V,\infty}=0\).  The endpoint scalar source is therefore
\[
T_{V,\infty}^{\mu\nu}=-\rho_{V,\infty}g^{\mu\nu},
\qquad
\Lambda_{\rm eff}=8\pi G\rho_{V,\infty}>0,
\]
which is the regular de Sitter endpoint derived in the foundational works.
The present manuscript uses this established scalar branch as one projection
of the same response tensor that also carries radial evaporation energy.

\subsection{Scalar and radial projections of one response tensor}

After the vector and trace-free stresses have relaxed, the spherical response
can be written
\begin{equation}
T_{\rm resp}^{\mu\nu}
=-\rho_V g^{\mu\nu}
-2J_{\rm rel}U^{(\mu}s^{\nu)},
\label{eq:unified_response_tensor}
\end{equation}
where \(s^\mu\) is the outward radial unit vector.  The invariant projections
are
\begin{equation}
T_{\rm resp}^{\mu\nu}U_\mu U_\nu=\rho_V,
\qquad
T_{\rm resp}^{\mu\nu}U_\mu s_\nu=J_{\rm rel},
\qquad
\frac13h_{\mu\nu}T_{\rm resp}^{\mu\nu}=-\rho_V.
\label{eq:unified_response_projections}
\end{equation}
Thus the first term has \(p_V=-\rho_V\), while the second transports energy
radially.  These are projections of one tensor, not two independent fluids.
Projecting Eq.~\eqref{eq:unified_exchange} along \(U^\mu\) gives the exact
local partition law
\begin{equation}
\dot\rho_V
-\nabla_\mu(J_{\rm rel}s^\mu)
-J_{\rm rel}a_s
=\mathcal R_{\rm mem},
\qquad
a_s=s_\nu U^\mu\nabla_\mu U^\nu.
\label{eq:unified_local_partition}
\end{equation}
A positive memory discharge can therefore increase scalar response energy,
drive outward transport, or do both, depending on the geometry and boundary
conditions.

For a finite spherical region extending from the activated core to an exterior
sphere, integration of Eq.~\eqref{eq:unified_local_partition} gives the
spacetime-slab balance
\begin{equation}
F_R(u)
=\alpha(u)
\left[
P_{\rm rel}(\tau)
-\frac{dE_V^R}{d\tau}
-W_R(\tau)
\right]_{\tau=\tau(u)},
\label{eq:unified_slab_balance}
\end{equation}
where \(E_V^R\) is response energy stored inside the slab, \(W_R\) contains
boundary work and additional coupled-sector work, and
\(d\tau=\alpha du\).  Equation~\eqref{eq:unified_slab_balance} is the required
no-double-counting identity.  The released core energy cannot simultaneously
be assigned in full to an outgoing luminosity and to a cosmological vacuum
component.

In an isolated asymptotically flat calculation for which the initial and final
exterior storage vanishes, the same identity reduces to
\begin{equation}
\int du\,F_{\rm mem}(u)
=E_{\rm mem}^{\rm ext}(\tau_i)-E_{\rm mem}^{\rm ext}(\tau_f),
\label{eq:unified_isolated_balance}
\end{equation}
and the asymptotic Einstein equation gives
\begin{equation}
\left(\frac{dM_B}{du}\right)_{\rm mem}=-F_{\rm mem}(u)\leq0.
\label{eq:unified_Bondi_memory}
\end{equation}
\subsection{Horizon geometric-memory relaxation and quantum pair production}

The second evaporation mechanism is not a second use of the finite central
reservoir.  It begins when the same scalar activation conditions are satisfied
in a horizon-region component.\footnote{In the earlier sections, we considered that memory is present in the black-hole core, or that the black-hole core is replaced by physical memory, which is generated only once the critical threshold has been crossed. However, this core interpretation was only a physical case. The threshold can also be crossed during collapse or a tidal event outside or near the black-hole horizon. Therefore, the physical deformation of spacetime, or memory, can also be generated outside or near the horizon. These deformations not only relax through their own dynamics but can also produce particle pairs through the relaxation mechanism.}  In spherical symmetry define
\begin{equation}
\Psi\equiv\nabla_\mu r\,\nabla^\mu r
=1-\frac{2Gm}{r},
\qquad
\mathcal R_H
=\{\,|\Psi|\leq\epsilon_H\,\}\cap
\{\,K\geq K_{\rm crit}\,\}\cap
\{\,C\geq C_{\rm crit}\,\}.
\label{eq:horizon_activation_region}
\end{equation}
The activated shell has an inner boundary \(r_-\) and may intersect the outer
marginal surface \(\Psi=0\).  Since Eq.~\eqref{eq:horizon_activation_region}
uses \(|\Psi|\leq\epsilon_H\), the activated geometric-memory shell can occupy
both the outer and inner sides of that marginal surface.  Here \(r_-\) denotes
the inner boundary of the activated shell; it is not an independently
postulated Cauchy horizon.  The
memory stress in this shell changes the local Misner--Sharp mass according to
\begin{equation}
\delta m_H(u,r)
=4\pi\int_{r_-}^{r}ds\,s^2\,\delta\rho_H(u,s),
\qquad
\delta F_H(u,r)=-\frac{2G}{r}\,\delta m_H(u,r).
\label{eq:horizon_memory_deformation}
\end{equation}
Thus the horizon deformation is sourced by physical memory stress rather than
inserted by hand \cite{RhythmEvap2026}.

Let \(q_a(u)\) be a physical relaxation eigenmode of this activated component.
For a decaying mode,
\begin{equation}
q_a(u)=q_{a0}e^{-\gamma_a(u-u_\star)}\Theta(u-u_\star),
\qquad \gamma_a>0,
\label{eq:horizon_memory_mode}
\end{equation}
and the metric perturbation inherits the same decay rate.  The corresponding
quantum-field interaction is the universal metric coupling
\begin{equation}
S_{\rm int}
=\frac12\int d^4x\sqrt{-g_{\rm eq}}\,
 h^H_{\mu\nu}\,\hat T_{(0)}^{\mu\nu}.
\label{eq:horizon_quantum_interaction}
\end{equation}
For an in-vacuum and a two-particle out-state, the leading production amplitude
is therefore
\begin{equation}
\mathcal A_{\lambda\lambda'}
=\frac{i}{2}\int d^4x\sqrt{-g_{\rm eq}}\,
 h^H_{\mu\nu}(x)
\langle\lambda,\lambda'|\hat T_{(0)}^{\mu\nu}(x)|0_{\rm in}\rangle.
\label{eq:horizon_pair_amplitude}
\end{equation}
For the mode in Eq.~\eqref{eq:horizon_memory_mode}, its frequency dependence
contains
\begin{equation}
\left|\mathcal A_{\lambda\lambda'}^{(a)}\right|^2
\propto
\frac{1}{\gamma_a^2+(\omega_\lambda+\omega_{\lambda'})^2},
\label{eq:horizon_pair_spectrum}
\end{equation}
so every channel with a nonzero stress-tensor matrix element has a positive
pair-production probability.  The same physics appears nonperturbatively as a
nonzero Bogoliubov coefficient,
\begin{equation}
N_{\lambda}^{\rm out}
=\sum_{\lambda'}|\beta_{\lambda\lambda'}|^2.
\label{eq:horizon_bogoliubov_number}
\end{equation}
The particles are therefore produced by relaxation of the threshold-generated
geometry itself, not by an independent emission source.

The null-map description gives the equivalent flux statement.  If
\(U=p(u)\) and \(\kappa_p=-\ddot p/\dot p\), one conformal radial channel has
\begin{equation}
\langle T_{uu}\rangle_{\rm ren}
=\frac{1}{48\pi}\left(\kappa_p^2+2\dot\kappa_p\right).
\label{eq:horizon_schwarzian_flux}
\end{equation}
The first term becomes the stationary Hawking contribution, while
\(2\dot\kappa_p\) records the geometric-memory relaxation transient.  Summing
transmitted modes gives \(F_{\rm vac}^{H}\geq0\).  The associated outgoing
positive energy is accompanied by the standard negative Killing-energy
partner across the future horizon, so the Bondi contribution is
\begin{equation}
\left(\frac{dM_B}{du}\right)_{\rm vac}
=-F_{\rm vac}^{H}(u)\leq0.
\label{eq:horizon_Bondi_quantum}
\end{equation}
Together with the direct core-memory channel,
\begin{equation}
\boxed{
\frac{dM_B}{du}
=-F_{\rm mem}(u)-F_{\rm vac}^{H}(u)\leq0
},
\label{eq:unified_Bondi_total}
\end{equation}
which is the two-channel evaporation law.  The first term transports energy
already stored in the central memory reservoir.  The second is quantum energy
created by relaxation of the separately activated horizon geometry.  Because
they arise from different stress-energy contributions, their sum does not
double count either channel.  The horizon quantum flux is therefore kept as a
radiative contribution and is not included in the scalar yield \(\eta_V\)
unless a separate scalar projection of that activated horizon component is
derived.

For a statistically homogeneous cosmological population, the ensemble average
of a radial vector vanishes by isotropy,
\(\langle J_{\rm rel}s^i\rangle=0\).  The scalar projection remains and gives
\begin{equation}
\dot\rho_{\rm vac}=\mathcal R_V,
\qquad
p_{\rm vac}=-\rho_{\rm vac},
\label{eq:unified_cosmological_projection}
\end{equation}
on the conservative branch.  The Schwinger--Keldysh matching
Eq.~\eqref{eq:main_scalar_matching} identifies
\(\mathcal R_V=\varepsilon_{\rm I}\mathcal Q_{\rm I}\).  Therefore the
finite-core evaporation calculation and the cosmological 2PI calculation are
two effective descriptions of the same relaxation source at different scales.

\begin{proposition}[Common-source and no-double-counting statement]
Suppose the activated memory sector satisfies
Eq.~\eqref{eq:main_core_energy_law}, its response satisfies
Eq.~\eqref{eq:unified_exchange}, and the scalar and radial projections are
those of Eq.~\eqref{eq:unified_response_tensor}.  Then black-hole mass loss and
cosmological vacuum production are generated by one nonnegative memory
relaxation density.  Their integrated energies are constrained by
Eq.~\eqref{eq:unified_slab_balance}; no released memory energy can be counted
in both projections more than once.
\end{proposition}

This statement is the physical unification used below.  It is stronger than
saying that black holes and dark energy share a common parameter: they share a
single conserved source tensor.

\section{Cosmic Black-Hole Population Closure of the Vacuum-Energy Budget}
\label{sec:population}

The population calculation must include all black-hole formation channels
without counting one object repeatedly as it grows from a stellar remnant to an
intermediate or supermassive black hole.  Let
\(\mathcal F(M,\alpha,t)\) be the comoving distribution in mass and invariant
core state.  A convenient kinetic equation is
\begin{equation}
\frac{\partial\mathcal F}{\partial t}
+\frac{\partial}{\partial M}(\dot M\mathcal F)
+\nabla_\alpha\!\cdot(\dot\alpha\mathcal F)
=\mathcal S_{\rm form}+\mathcal C_{\rm merge}-\mathcal S_{\rm loss},
\label{eq:population_kinetic_unified}
\end{equation}
where accretion is contained in \(\dot M\), mergers in
\(\mathcal C_{\rm merge}\), and complete evaporation in
\(\mathcal S_{\rm loss}\).  This single equation replaces a sum of independent
stellar-, intermediate-, and supermassive-black-hole number densities.

The reduced-state information current remains
\begin{equation}
\mathcal J_{\rm mem}
=n_{\rm BH}\langle\mathcal I_{\rm core}\rangle_f,
\qquad
\dot{\mathcal J}_{\rm mem}+3H\mathcal J_{\rm mem}
=-\mathcal Q_{\rm I}
=-\Gamma_{\rm I}\mathcal J_{\rm mem},
\label{eq:main_population_balance}
\end{equation}
for a cohort after its formation source has been separated.  The energetic
population source is instead obtained from the finite-core relaxation law,
\begin{equation}
\mathcal Q_V(t)
=\frac{1}{a^3(t)}
\int dM\,d\alpha\,
\mathcal F(M,\alpha,t)\,
L_V(M,\alpha,t),
\label{eq:population_QV}
\end{equation}
where \(L_V\) is the scalar projection of the released memory power.  Define
the integrated scalar yield of a newly activated black hole by
\begin{equation}
\eta_V(M,\alpha)
\equiv
\frac{E_V(M,\alpha)}{Mc^2}
=e_{\rm mem}(M,\alpha)\,\zeta_V(M,\alpha),
\qquad 0\leq\zeta_V\leq1,
\label{eq:etaV_definition}
\end{equation}
where \(e_{\rm mem}=E_{\rm mem}/(Mc^2)\) is the activated central memory-energy
fraction and \(\zeta_V\) is the fraction of that finite reservoir assigned to
the scalar response by the exact partition in
Eq.~\eqref{eq:unified_slab_balance}.  Thus \(\eta_V\) is the scalar-channel
convertible memory fraction at activation; the transfer kernel below accounts
separately for dilution while this energy is released.  This definition makes
explicit the microscopic quantity that must ultimately be calculated.  The
separate horizon geometric-memory particle-production channel contributes to
the radiative mass-loss history in \(\dot M\); it is not silently folded into
\(\eta_V\).

For the numerical population reference we take
\begin{equation}
\eta_V^{\rm ref}=0.12.
\label{eq:etaV_reference}
\end{equation}
This value equals the initial activated-memory fraction \(e_0=0.12\) used in
the companion finite-reservoir evaporation benchmark in the maximal
scalar-retention normalization \(\zeta_V=1\) .  It is a
transparent reference, not a derived universal constant.  Every required PBH
abundance reported below scales exactly as
\((\eta_V^{\rm ref}/\eta_V)\).

\subsection{Motivation of the reference numerical inputs}

The numerical values used below have two different roles, and we keep them
separate.  The background values \(H_0=67.4\,{\rm km\,s^{-1}\,Mpc^{-1}}\) and
\(\Omega_{m0}=0.315\) are the Planck 2018 baseline values
\cite{Planck2018}.  We use \(\Omega_{r0}=9.2\times10^{-5}\) for the standard
present photon-plus-relativistic-neutrino content at the same Hubble scale.
For the reference flat background the target vacuum fraction is then not an
independent fitted number: it is the flatness remainder
\[
\Omega_{\rm DE}^{\rm target}
=1-\Omega_{m0}-\Omega_{r0}=0.684908.
\]
The six displayed digits are therefore bookkeeping precision for the closure
test, not observational precision.

The remaining benchmark numbers belong to the memory/PBH model.  The scalar
yield \(\eta_V=0.12\) and the single-mode relaxation value
\(\lambda=0.35\) are inherited from the foundational finite-reservoir
evaporation benchmark \cite{RhythmEvap2026}; all abundance results retain their
explicit \(\eta_V\) scaling.  The choice \(\gamma=0.2\) is the standard
order-unity PBH horizon-collapse efficiency used here as a reference value,
consistent with the PBH formation conventions summarized in
Ref.~\cite{CarrPBH2026}.  The stellar-remnant and supermassive-black-hole mass
densities are empirical census inputs and are cited at the equations where
they enter \cite{Sicilia2022,GrahamDriver2007}.  Placing the full massive-black-hole
assembly at \(z=3\) is deliberately conservative and is a modeling choice,
not an observational measurement.  These distinctions make clear which
numbers are data anchors, which are standard PBH conventions, and which remain
theory benchmarks to be computed from the microscopic response.

\subsection{Astrophysical black holes}

The local stellar-remnant mass density is approximately
\begin{equation}
\rho_{\rm BH,*}(0)\simeq5\times10^7\,M_\odot\,{\rm Mpc}^{-3}
\label{eq:stellar_BH_density}
\end{equation}
from the redshift-dependent stellar-remnant calculation of
Ref.~\cite{Sicilia2022}.  We use the Madau--Dickinson star-formation history
\cite{MadauDickinson2014} only to distribute this measured relic normalization
in formation time.  With
\begin{equation}
P_*(z)\propto
\frac{(1+z)^{2.7}}
{\left[1+((1+z)/2.9)^{5.6}\right](1+z)E(z)},
\qquad
\int dz\,P_*(z)=1,
\label{eq:stellar_formation_weight}
\end{equation}
the numerical formation moment is
\begin{equation}
\left\langle(1+z)^3\right\rangle_*=30.3812047.
\label{eq:stellar_cubic_moment}
\end{equation}
The core relaxation time derived below is negligible compared with a Hubble
time for stellar and massive black holes, so the scalar deposit is effectively
prompt on cosmological scales.  The stellar contribution is therefore
\begin{equation}
\Omega_{V,*}
=\eta_V
\frac{\rho_{\rm BH,*}(0)}{\rho_{c0}}
\left\langle(1+z)^3\right\rangle_*.
\label{eq:stellar_vacuum_budget}
\end{equation}
For \(H_0=67.4\,{\rm km\,s^{-1}\,Mpc^{-1}}\),
\(\rho_{c0}=1.2607442\times10^{11}M_\odot\,{\rm Mpc}^{-3}\), and the
reference \(\eta_V=0.12\),
\begin{equation}
\Omega_{V,*}=1.44587\times10^{-3}.
\label{eq:stellar_vacuum_number}
\end{equation}

The observed local supermassive-black-hole mass density is only
\((4.4\!-\!5.9)\times10^5M_\odot\,{\rm Mpc}^{-3}\)
\cite{GrahamDriver2007}.  Taking \(5.2\times10^5M_\odot\,{\rm Mpc}^{-3}\)
and, deliberately, placing the whole massive-black-hole assembly as early as
\(z=3\) gives the conservative reference
\begin{equation}
\Omega_{V,{\rm massive}}=3.16765\times10^{-5}
\qquad(\eta_V=0.12).
\label{eq:massive_vacuum_number}
\end{equation}
Intermediate-mass objects are not added as a separate local mass reservoir,
because many are evolutionary stages or seeds of the massive population; doing
so would double count Eq.~\eqref{eq:population_kinetic_unified}.  The known
astrophysical population therefore gives
\begin{equation}
\Omega_{V,{\rm astro}}
=1.47755\times10^{-3}
\label{eq:astro_vacuum_total}
\end{equation}
in the same reference normalization.  Astrophysical black holes alone are
subdominant.

\subsection{Primordial black holes: exact radiation-era transfer}

The conclusion changes for PBHs because their formation time is linked to
their mass.  The single-mode core relaxation used in the evaporation
calculation is \cite{RhythmEvap2026}
\begin{equation}
\frac{de}{dx}=-2\lambda e,
\qquad
x=\frac{uc^3}{GM},
\qquad \lambda>0,
\label{eq:pbh_single_mode}
\end{equation}
so
\begin{equation}
\Gamma_{\rm mem}(M)=\frac{2\lambda c^3}{GM}.
\label{eq:pbh_Gamma_mem}
\end{equation}
During radiation domination a PBH of mass \(M\) formed from a fraction
\(\gamma\) of the horizon mass obeys
\begin{equation}
M=\gamma M_H
=\frac{\gamma c^3}{2GH_f},
\label{eq:pbh_horizon_mass}
\end{equation}
which is the horizon-mass relation underlying standard PBH formation
calculations \cite{CarrPBH2026}.  Equations~\eqref{eq:pbh_Gamma_mem} and
\eqref{eq:pbh_horizon_mass} imply the mass-independent ratio
\begin{equation}
\frac{\Gamma_{\rm mem}}{H_f}=\frac{4\lambda}{\gamma}.
\label{eq:pbh_rate_H}
\end{equation}
For \(\lambda=0.35\) and \(\gamma=0.2\), this ratio is exactly \(7\): the
activated memory relaxes on a sub-Hubble formation timescale.

Let \(t_f=(2H_f)^{-1}\) and
\(r\equiv\Gamma_{\rm mem}t_f=2\lambda/\gamma\).  A scalar-yield cohort has
physical source density proportional to
\begin{equation}
\rho_{\rm mem}(t)
=\rho_{\rm mem,f}
\left(\frac{a_f}{a}\right)^3
\exp[-\Gamma_{\rm mem}(t-t_f)].
\label{eq:pbh_memory_cohort}
\end{equation}
Since \(a/a_f=(t/t_f)^{1/2}\) in radiation domination, the fraction of its
formation density deposited into a nonredshifting scalar response is
\begin{align}
W_{\rm RD}(r)
&=\int_0^\infty dy\,
r e^{-ry}(1+y)^{-3/2}
\nonumber\\
&=2r-2\sqrt\pi\,r^{3/2}e^r\operatorname{erfc}(\sqrt r).
\label{eq:pbh_WRD}
\end{align}
For the companion evaporation benchmark,
\begin{equation}
r=3.5,
\qquad
W_{\rm RD}=0.734625072564678.
\label{eq:pbh_WRD_number}
\end{equation}
Adaptive quadrature agrees with the analytic expression to
\(3.0\times10^{-15}\) in absolute error.

\begin{proposition}[PBH vacuum-closure relation]
For a monochromatic radiation-era PBH population with formation fraction
\(\beta(M)=\rho_{\rm PBH}(t_f)/\rho_{\rm tot}(t_f)\), scalar yield
\(\eta_V\), and conservative scalar response, the present vacuum parameter is
\begin{equation}
\Omega_{V,0}^{\rm PBH}(M)
=\eta_V\beta(M)W_{\rm RD}
\left(\frac{H_f}{H_0}\right)^2.
\label{eq:pbh_Omega_closure}
\end{equation}
Consequently the product required to close a target
\(\Omega_{V,0}^{\rm target}\) is
\begin{equation}
\boxed{
\eta_V\beta_{\rm cl}(M)
=\frac{\Omega_{V,0}^{\rm target}-\Omega_{V,{\rm astro}}}
{W_{\rm RD}}
\left(\frac{2GMH_0}{\gamma c^3}\right)^2 .}
\label{eq:pbh_beta_closure}
\end{equation}
\end{proposition}

Equation~\eqref{eq:pbh_beta_closure} is the principal population result.  The
late-time vacuum density is not obtained by choosing an initial vacuum density
or by shooting \(\rho_{\rm vac,0}\); the PBH formation abundance required for
closure follows algebraically once the scalar yield is specified.  It also
shows the exact scaling \(\beta_{\rm cl}\propto M^2/\eta_V\).

For the reference flat background
\begin{equation}
\Omega_{m0}=0.315,
\qquad
\Omega_{r0}=9.2\times10^{-5},
\qquad
\Omega_{\rm DE}^{\rm target}=0.684908,
\label{eq:pbh_target_cosmology}
\end{equation}
and \(\eta_V=0.12\),
\begin{equation}
\Omega_{V,0}^{\rm PBH}=0.6834304534,
\qquad
\Omega_{V,0}^{\rm total}=0.6849080000.
\label{eq:pbh_exact_budget}
\end{equation}
The numerical closure residual is below double-precision reporting accuracy.
The corresponding mass-equivalent densities are
\begin{equation}
\rho_{V,0}^{\rm target}=8.63494\times10^{10}
M_\odot\,{\rm Mpc}^{-3},
\qquad
\rho_{V,0}^{\rm PBH}=8.61631\times10^{10}
M_\odot\,{\rm Mpc}^{-3}.
\label{eq:pbh_density_physical}
\end{equation}

\begin{table}[H]
\centering
\caption{Monochromatic PBH closure abundance from
Eq.~\eqref{eq:pbh_beta_closure} for the reference \(\eta_V=0.12\).  The last
column is meaningful as a present dark-matter fraction only for surviving
PBHs; for evaporated PBHs the formation fraction \(\beta\) is the fundamental
quantity.  All entries scale as \(\eta_V^{-1}\).}
\label{tab:pbh_closure}
\begin{tabular}{lccc}
\toprule
PBH mass & status today & \(\beta_{\rm cl}\) & \(f_{\rm PBH}\) if surviving\\
\midrule
\(10^9\,{\rm g}\) & evaporated & \(2.27\times10^{-92}\) & --\\
\(10^{12}\,{\rm g}\) & evaporated & \(2.27\times10^{-86}\) & --\\
\(5\times10^{14}\,{\rm g}\) & survival boundary & \(5.67\times10^{-81}\) & \(1.01\times10^{-62}\)\\
\(10^{-15}M_\odot\) & surviving & \(8.97\times10^{-74}\) & \(2.53\times10^{-57}\)\\
\(10^{-10}M_\odot\) & surviving & \(8.97\times10^{-64}\) & \(7.99\times10^{-50}\)\\
\(1M_\odot\) & surviving & \(8.97\times10^{-44}\) & \(7.99\times10^{-35}\)\\
\(30M_\odot\) & surviving & \(8.08\times10^{-41}\) & \(1.31\times10^{-32}\)\\
\bottomrule
\end{tabular}
\end{table}

\begin{figure}[H]
\centering
\includegraphics[width=0.82\linewidth]{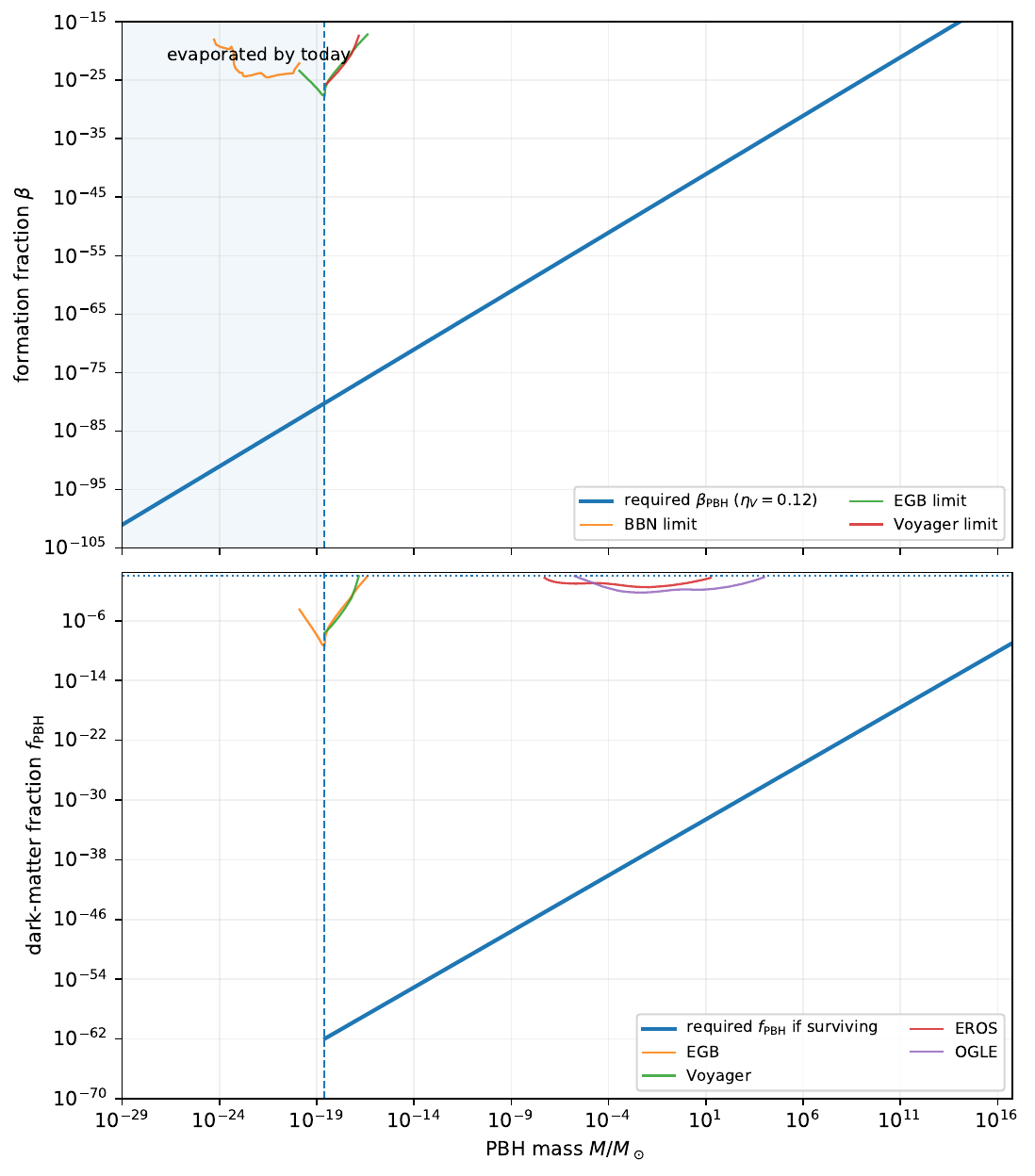}
\caption{PBH abundance required by the exact vacuum-closure relation.
Top: formation fraction \(\beta_{\rm cl}\) for \(\eta_V=0.12\); the shaded
region lies below the approximate mass that completes Hawking evaporation by
the present epoch.  Representative BBN, extragalactic-background (EGB), and
Voyager limits are taken from the digitized constraint compilation accompanying
Ref.~\cite{CarrPBH2026}.  Bottom: the corresponding present
\(f_{\rm PBH}\) for surviving PBHs, with representative EGB, Voyager, EROS,
and OGLE limits.  The closure abundance lies many orders of magnitude below
the displayed observational bounds.}
\label{fig:pbh_closure}
\end{figure}

For surviving PBHs with approximately conserved post-formation mass, the
standard radiation-era relation \cite{CarrPBH2026} gives
\begin{equation}
f_{\rm PBH}(M)
=\frac{\beta(M)}{\Omega_{\rm DM}}
\left(\frac{M_{\rm eq}}{M/\gamma}\right)^{1/2},
\qquad
M_{\rm eq}\simeq2.8\times10^{17}M_\odot.
\label{eq:pbh_beta_to_f}
\end{equation}
For evaporating populations this relation must be replaced by a mass-evolution
calculation, which is why Fig.~\ref{fig:pbh_closure} reports \(\beta\) directly
on the evaporated side.

\begin{figure}[H]
\centering
\includegraphics[width=0.76\linewidth]{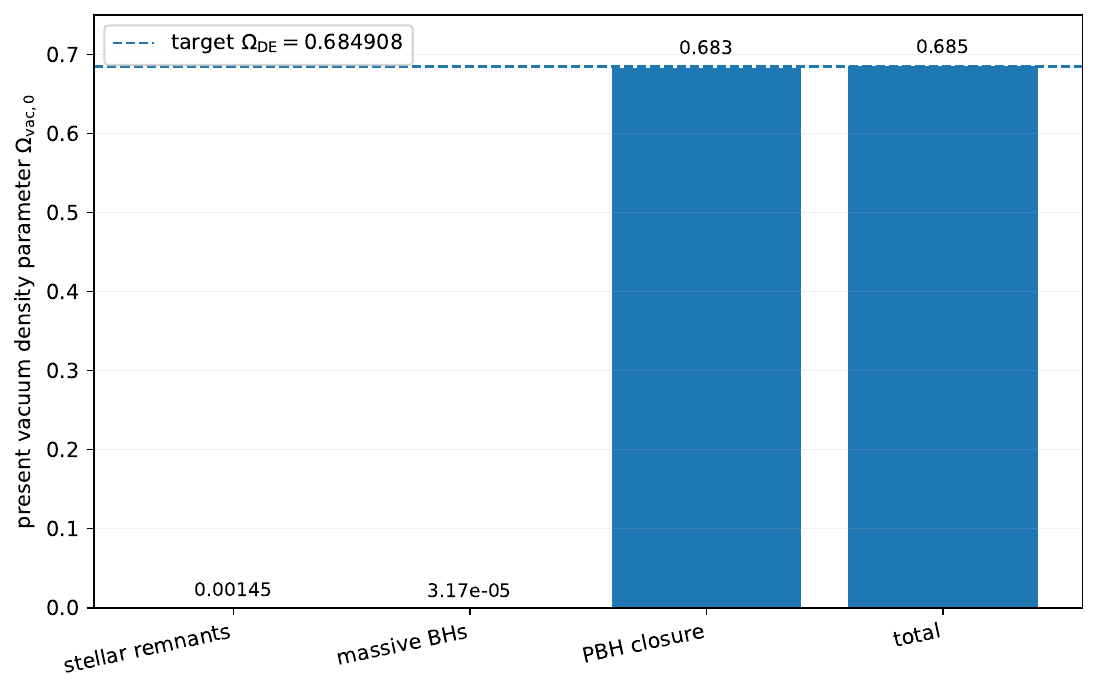}
\caption{Reference all-population vacuum-energy budget.  Stellar remnants and
massive black holes give a small late-forming contribution for
\(\eta_V=0.12\).  The PBH formation abundance is then fixed by
Eq.~\eqref{eq:pbh_beta_closure} and supplies the remaining vacuum density.
The final column is the sum, which equals the target
\(\Omega_{\rm DE}=0.684908\).  Intermediate-mass black holes are not added as
an independent present-day reservoir because doing so would double count
objects already contained in the evolutionary kinetic equation.}
\label{fig:all_bh_budget}
\end{figure}

The required PBH fractions are extraordinarily small.  Current constraints
span roughly \(10^{-24}M_\odot\) to \(10^{20}M_\odot\), with evaporation,
BBN, CMB, lensing, dynamics, accretion, and structure probes dominating in
different intervals \cite{CarrPBH2026}.  The reference closure curve lies far
below the relevant limits shown in Fig.~\ref{fig:pbh_closure}.  This establishes
population sufficiency: an observationally allowed PBH abundance can supply
the full missing vacuum density.  It does not by itself predict \(\eta_V\) or
the primordial formation amplitude; Eq.~\eqref{eq:pbh_beta_closure} states the
precise combination the microscopic theory must produce.

\section{Persistent Vacuum from Already-Evaporated Primordial Black Holes}
\label{sec:persistence}

The main scalar response is the conservative de Sitter branch.  Let
\(Q_V(t)\ge0\) be the scalar source generated by one PBH cohort.  Its response
obeys
\begin{equation}
\dot\rho_V=Q_V(t).
\label{eq:fossil_desitter_response}
\end{equation}
The exact solution is
\begin{equation}
\rho_V(t_0)
=
\rho_V(t_i)+\int_{t_i}^{t_0}dt\,Q_V(t).
\label{eq:fossil_desitter_solution}
\end{equation}
Suppose the PBH disappears at \(t_{\rm ev}<t_0\), so
\(Q_V(t>t_{\rm ev})=0\).  For a cohort with no initial scalar response,
\begin{equation}
\rho_V(t_0)
=
\int_{t_f}^{t_{\rm ev}}dt\,Q_V(t)>0
\label{eq:fossil_after_evaporation}
\end{equation}
whenever the cohort generated a nonzero scalar response.  For every
\(t>t_{\rm ev}\), Eq.~\eqref{eq:fossil_desitter_response} then gives
\begin{equation}
\dot\rho_V=0,
\qquad
\rho_V(t)=\rho_V(t_{\rm ev}).
\label{eq:fossil_constant_after_evaporation}
\end{equation}
Thus disappearance of the PBH turns off the source; it does not erase the
scalar energy that was already deposited.

\begin{proposition}[Evaporated-PBH fossil]
For a nonnegative scalar source on the conservative de Sitter branch with
\(\int_{t_f}^{t_{\rm ev}}Q_V(t)\,dt>0\),
\begin{equation}
n_{\rm PBH}(t_0)=0
\quad\not\Rightarrow\quad
\rho_V^{\rm PBH}(t_0)=0.
\label{eq:fossil_theorem}
\end{equation}
A PBH population may therefore vanish completely while retaining the constant
positive vacuum response generated earlier.
\end{proposition}

For future interaction studies only, one may instead use the generalized
response
\begin{equation}
\dot\rho_V+\Gamma_V(t)\rho_V=Q_V(t),
\qquad \Gamma_V\ge0,
\label{eq:fossil_general_response}
\end{equation}
with exact solution
\begin{equation}
\rho_V(t_0)
=\rho_V(t_i)e^{-\int_{t_i}^{t_0}\Gamma_V ds}
+\int_{t_i}^{t_0}dt\,Q_V(t)
\exp\!\left[-\int_t^{t_0}\Gamma_V(s)ds\right].
\label{eq:fossil_retarded_solution}
\end{equation}
This optional branch describes a separate interaction that removes energy from
the generated vacuum response and transfers it to the complementary response
sector.  It is not used in the main PBH fossil or population-closure results.

This distinction is essential for sub-asteroid PBHs.  Standard Hawking
evaporation gives a lifetime scaling \(\tau\propto M^3\); a nonspinning PBH
with initial mass near \(5\times10^{14}\,\mathrm g\) completes evaporation at
approximately the present epoch, while lighter PBHs disappear earlier
\cite{CarrPBH2026}.  Their present abundance \(f_{\rm PBH}\) is therefore not
the right variable.  The closure condition must be imposed on their formation
fraction \(\beta(M)\), exactly as in the upper panel of
Fig.~\ref{fig:pbh_closure}.

The mass distribution of an evaporating population obeys
\begin{equation}
\frac{\partial n}{\partial t}+3Hn
+\frac{\partial}{\partial M}\!\left(\dot M\,n\right)
=\mathcal S_{\rm form}+\mathcal C_{\rm merge},
\label{eq:fossil_mass_kinetic}
\end{equation}
with
\begin{equation}
\dot M c^2
=-L_{\rm mem}-L_H+L_{\rm acc}+L_{\rm merge}.
\label{eq:fossil_mass_loss}
\end{equation}
Here \(L_{\rm mem}\) is the radial part of the memory response and \(L_H\) is
the near-horizon quantum flux.  The scalar part is not added again to
Eq.~\eqref{eq:fossil_mass_loss}; it is tracked by
Eq.~\eqref{eq:fossil_desitter_response}.  This is the population form of the
no-double-counting identity.  The optional interaction equation
Eq.~\eqref{eq:fossil_general_response} does not change this partition.

Evaporated PBHs are constrained by their radiative branch.  PBHs lighter than
about \(10^9\,\mathrm g\) disappear before BBN, masses around
\(10^9\!-\!10^{13}\,\mathrm g\) are strongly tested by light-element
abundances, and heavier evaporating populations are constrained by CMB and
photon/charged-particle observations \cite{CarrPBH2026}.  In the unified
model those limits apply to the outward/particle-producing part of the
response.  The scalar yield and radiative yield must therefore be inferred
together from Eq.~\eqref{eq:unified_slab_balance}; moving energy into the
vacuum projection cannot erase the observational accounting of the remaining
radiative projection.

\section{Cosmological and Physical Constraints}
\label{sec:constraints}

The physically admissible domain now contains both the microscopic stability
conditions and the unified energy partition,
\begin{equation}
\varepsilon_{\rm I}>0,
\quad
\varrho_F\ge0,
\quad
\varrho_q\ge0,
\quad
\mathscr D_{\rm I}\ge0,
\quad
0\le\zeta_V\le1,
\quad
\mathcal R_{\rm mem}\ge0.
\label{eq:main_parameter_domain}
\end{equation}
The main scalar branch is the conservative de Sitter response
\(\Gamma_{\rm vac}=0\).  It is the branch used for the vacuum budget and PBH
closure.  A generalized future interaction may have
\(\Gamma_{\rm vac}\ge0\), provided its receiving sector is included in the same
conserved response tensor.  In either case the total response obeys
Eq.~\eqref{eq:unified_total_conservation}.

The early-time vacuum fraction is
\begin{equation}
\Omega_V(z)=\frac{\rho_V(z)}{3M_{\rm Pl}^2H^2(z)}.
\label{eq:main_Omega_vac_constraint}
\end{equation}
Every population solution must satisfy BBN, recombination, equality, and sound
horizon constraints.  For an early PBH deposit this check is particularly
transparent: \(\rho_V\) is nearly constant after relaxation while radiation
falls as \(a^{-4}\), so the fractional vacuum contribution becomes smaller
rather than larger toward the deposition epoch for a fixed present density.
The radiative branch is independently limited by the PBH evaporation bounds
summarized in Ref.~\cite{CarrPBH2026}.

For an extended surviving PBH mass function
\begin{equation}
\psi(M)=\frac{1}{\Omega_{\rm DM}}
\frac{d\Omega_{\rm PBH}}{d\ln M},
\qquad
f_{\rm PBH}=\int d\ln M\,\psi(M),
\label{eq:extended_pbh_definition}
\end{equation}
the vacuum closure generalizes to
\begin{equation}
\Omega_{V,0}^{\rm PBH}
=\int d\ln M\,
\eta_V(M)W(M)\,
\frac{d\Omega_{\rm PBH,f}^{\rm eff}}{d\ln M}
\left(\frac{H_f(M)}{H_0}\right)^2,
\label{eq:extended_pbh_closure}
\end{equation}
where the effective formation density is used rather than a present density
for evaporated bins.  Monochromatic observational limits cannot be applied
pointwise to a broad mass function; the usual integrated constraint must be
used \cite{CarrPBH2026}.

Background distances still obey
\begin{equation}
H^2(z)=\frac{1}{3M_{\rm Pl}^2}
\left[\rho_m+\rho_r+\rho_{\rm res}+\rho_V\right],
\label{eq:main_Hz}
\end{equation}
while structure measurements constrain the perturbative response functions
\begin{equation}
\mu_{\rm mem}(k,z),
\qquad
\frac{\Phi(k,z)}{\Psi(k,z)},
\qquad
k_D(z).
\label{eq:main_perturbation_observables}
\end{equation}
The population closure fixes the background source; it does not replace the
full metric variation of the 2PI stress kernel required for precision growth
and CMB predictions.

\section{Theoretical Origin and Observational Discriminants}
\label{sec:discriminants}

The unified causal chain is
\begin{equation}
(\mathcal K,C,\Delta_{\mu\nu})
\longrightarrow
E_{\rm mem}[q],\ \mathcal R_{\rm mem}
\longrightarrow
T_{\rm resp}^{\mu\nu}
\longrightarrow
\begin{cases}
F_{\rm out},\ F_H & \text{black-hole mass loss},\\
\rho_V,\ p_V=-\rho_V & \text{cosmological vacuum}.
\end{cases}
\label{eq:main_chain}
\end{equation}
The reduced-state probability measures and the 2PI collision kernel determine
statistical averaging over unresolved modes in the same middle step.  The observable
question is therefore not whether an arbitrary interaction function can be
chosen, but how the finite relaxation power is partitioned by the response
tensor.

The population result adds a direct discriminator.  During radiation
domination the one-mode theory predicts
\begin{equation}
\eta_V\beta_{\rm cl}(M)\propto M^2,
\label{eq:discriminant_beta_scaling}
\end{equation}
with the normalization fixed by
Eq.~\eqref{eq:pbh_beta_closure}.  A future determination or bound on a PBH
formation spectrum therefore constrains the scalar memory yield
\(\eta_V(M)\).  Conversely, a microscopic computation of \(\eta_V\) turns the
vacuum-density measurement into a prediction for the allowed PBH formation
abundance.

The second discriminator is temporal.  The fossil solution
Eq.~\eqref{eq:fossil_after_evaporation} correlates the present vacuum density
with an integrated early black-hole source even when the corresponding PBHs no
longer exist.  BBN, CMB, photon, neutrino, and charged-particle limits probe the
radiative projection of the same historical population.  Joint consistency of
the vacuum and radiative projections therefore tests the no-double-counting
relation rather than two unrelated models.

At linear order the observables remain
\begin{equation}
f\sigma_8(z),
\qquad
\mu_{\rm mem}(k,z),
\qquad
\frac{\Phi(k,z)}{\Psi(k,z)},
\qquad
\Phi(k,z)+\Psi(k,z),
\qquad
k_D(z).
\label{eq:main_linear_observables}
\end{equation}
The diffusion scale suppresses short-wavelength memory inhomogeneities, while
the retarded stress kernel controls growth and slip.  Thus the background
population closure and perturbative response are tied to the same microscopic
memory spectrum rather than to independent dark-energy functions.

\section{Discussion and Conclusions}
\label{sec:discussion}

The main result is a common-source description of black-hole evaporation and
cosmological vacuum energy.  An activated curvature-memory core carries finite
positive energy.  Its resolved degrees of freedom obey a causal positive-rate
relaxation law,
\(-dE_{\rm mem}^{\rm ext}/d\tau=P_{\rm rel}\ge0\).  Opening that sector does
not destroy energy: diffeomorphism invariance transfers the discharge to one
response tensor.  The radial projection of this tensor carries energy outward
and, through the Bondi equation, lowers the black-hole mass.  Its isotropic
scalar projection obeys \(p=-\rho\) and survives large-scale cosmological averaging
as vacuum energy.  Equation~\eqref{eq:unified_slab_balance} is the exact
partition identity that prevents the same released core energy from being
counted in both projections.

Black-hole evaporation also contains a second, geometrical memory channel.
When the invariant activation domain reaches the horizon region, a memory shell
with inner boundary \(r_-\), including the activated inner side of the outer
marginal surface, deforms the local Misner--Sharp mass and horizon geometry.  Its relaxation makes the metric time dependent.  The universal
coupling \(h^H_{\mu\nu}\hat T^{\mu\nu}/2\) then produces nonzero
vacuum-to-pair amplitudes and Bogoliubov \(\beta\) coefficients.  In the
null-map description the same dynamics gives the Schwarzian flux
\(\langle T_{uu}\rangle_{\rm ren}=(\kappa_p^2+2\dot\kappa_p)/(48\pi)\).
The stationary term recovers Hawking emission and the derivative term records
the relaxation transient.  This quantum flux supplies the second Bondi-loss
term, so the complete evaporation law is
\(dM_B/du=-F_{\rm mem}-F_{\rm vac}^{H}\le0\).  The direct core flux and the
horizon geometric-memory pair-production flux are physically distinct and are
therefore kept separate throughout the energy accounting.

This energetic law and the Schwinger--Keldysh/2PI construction have distinct
but compatible roles.  The finite-core law fixes the physical energy budget
and its relaxation time.  The reduced phase-space probability measure and 2PI
collision operator describe how microscopic memory information is lost and
how its scalar zero-frequency response is obtained after averaging over unresolved short-scale modes.  Their matching is
\(\mathcal R_V=\varepsilon_{\rm I}\mathcal Q_{\rm I}\).  The result therefore
does not require a phenomenological interaction current or a second relaxation
mechanism.

The population calculation makes the unification quantitative.  The companion
evaporation mode \(de/dx=-2\lambda e\), with \(x=uc^3/(GM)\), gives
\(\Gamma_{\rm mem}=2\lambda c^3/(GM)\).  For a radiation-era PBH formed with
\(M=\gamma c^3/(2GH_f)\), this implies
\(\Gamma_{\rm mem}/H_f=4\lambda/\gamma\).  With
\((\lambda,\gamma)=(0.35,0.2)\) the ratio is \(7\), and the exact transfer
factor is
\begin{equation}
W_{\rm RD}=0.734625072564678.
\end{equation}
The resulting closure relation,
Eq.~\eqref{eq:pbh_beta_closure}, fixes the product
\(\eta_V\beta_{\rm cl}(M)\) directly from the observed vacuum density and
predicts the scaling \(\beta_{\rm cl}\propto M^2/\eta_V\).

For the reference scalar yield \(\eta_V=0.12\), the empirical stellar-remnant
and massive-black-hole census contributes
\(\Omega_{V,{\rm astro}}=1.47755\times10^{-3}\).  The PBH closure term is
\(0.6834304534\), giving
\begin{equation}
\boxed{\Omega_{V,0}^{\rm total}=0.6849080000}
\end{equation}
for the reference flat background.  Representative required formation
fractions range from \(2.27\times10^{-92}\) for a \(10^9\,\mathrm g\) PBH to
\(8.08\times10^{-41}\) for a \(30M_\odot\) PBH; surviving equivalents lie
many orders of magnitude below current mass-dependent PBH limits.  The
important statement is population sufficiency, not a parameter-free prediction
of the abundance.  A first-principles calculation of the scalar partition
fraction \(\zeta_V\), and therefore \(\eta_V\), remains the central microscopic
normalization problem.

The retarded scalar response gives a second result that is absent from a
present-day black-hole census.  If a PBH evaporates completely at
\(t_{\rm ev}<t_0\), its source vanishes after \(t_{\rm ev}\) but the previously
generated vacuum need not vanish.  Equation~\eqref{eq:fossil_after_evaporation}
proves
\begin{equation}
n_{\rm PBH}(t_0)=0\not\Rightarrow\rho_V^{\rm PBH}(t_0)=0.
\end{equation}
On the conservative de Sitter-response branch the deposited scalar density is
constant after the source ends.  Already-evaporated PBHs can therefore leave a
vacuum-energy fossil.  Their formation fraction \(\beta(M)\), rather than a
present dark-matter fraction, is the correct variable.  Their radiative output
must still satisfy BBN, CMB, photon, charged-particle, and other evaporation
bounds; the unified partition identity makes those tests complementary to the
vacuum budget.

The main cosmological result uses the conservative de Sitter branch: the
scalar density accumulates during memory transfer and is constant after the
source ends.  The stationary-kernel FLRW solution is retained only as an
independent consistency check for a possible future interaction of the
generated vacuum.  It shows that an optional finite
\(\Gamma_{\rm vac}\) extension can evolve stably and can cross an effective
\(w=-1\) without a phantom kinetic term.  The linear theory independently
separates the nonpropagating de Sitter vacuum response, a dissipative
information mode with nonnegative Green--Kubo coefficient, and a propagating
radial memory mode with positive spectral residue and stable principal
operator.  The numerical mode calculation finds no runaway growth.

The strongest remaining calculation is now sharply defined.  The microscopic
curvature-memory theory must determine
\begin{equation}
\eta_V(M,\alpha)
=e_{\rm mem}(M,\alpha)\zeta_V(M,\alpha)
\end{equation}
from the same response tensor that fixes the radial evaporation flux.  Once
that quantity is known, Eq.~\eqref{eq:pbh_beta_closure} ceases to be a closure
condition and becomes a prediction for the required primordial abundance.  In
its present form, the theory already supplies a covariantly conserved and
numerically viable route by which one irreversible gravitational-memory process
can appear locally as black-hole mass loss and cosmologically as persistent
vacuum energy.

The next tests are concrete.  First, the scalar partition
\(\zeta_V(M,\alpha)\) should be calculated directly from the microscopic
response tensor, replacing the reference normalization by a prediction.
Second, the horizon relaxation kernel should be evolved with backreaction so
that the transient particle spectrum and the scalar/radial partition are fixed
by the same activated geometry.  Third, extended PBH mass functions should be
propagated together with BBN, CMB, photon, and charged-particle evaporation
bounds instead of using monochromatic reference cohorts.  Fourth, the 2PI
stress kernel and its diffusion scale should be implemented in a cosmological
Boltzmann analysis using BAO, supernova, CMB, lensing, and growth data.  The
framework is falsifiable at this level: a single microscopic response kernel
must satisfy both the black-hole energy budget and cosmological background and
perturbation constraints.  Failure of one common kernel and one scalar yield
to meet these requirements would rule out the reference common-source closure.

The complete stability and positivity domain is
\begin{equation}
\mathfrak D_{\rm FP}
=
\left\{
\mathbb P\ll\mathbb P_\star,
\ \mathcal I_{\rm core}<\infty,
\ \varrho_F\geq0,
\ \varrho_q\geq0,
\ \operatorname{supp}\varrho_q\subset[0,\infty),
\ \mathscr D_{\rm I}\geq0,
\ \mathcal R_{\rm mem}\geq0,
\ 0\leq\zeta_V\leq1
\right\}.
\label{eq:main_first_principles_domain}
\end{equation}
On this domain the reduced statistical state is finite, the collision entropy
production is nonnegative, the finite memory reservoir discharges
monotonically, the response partition is energy conserving, the physical
spectrum is ghost free, and the FLRW perturbative operators are stable.

\appendix
\section{Gauge-Invariant Memory Information on Reduced Phase Space}
\label{app:information}

\subsection{Quotient measure and reduced symplectic geometry}

Let
\begin{equation}
q:\mathscr S_{\rm act}\rightarrow
\mathfrak M_{\rm mem}
=\mathscr S_{\rm act}/\mathrm{Diff}(\mathcal R_{\rm core})
\label{eq:appB_quotient_map}
\end{equation}
be the canonical projection.  The quotient sigma algebra is
\begin{equation}
\mathscr B(\mathfrak M_{\rm mem})
=
\left\{
A\subset\mathfrak M_{\rm mem}:
q^{-1}(A)\in\mathscr B(\mathscr S_{\rm act})
\right\}.
\label{eq:appB_quotient_sigma}
\end{equation}
Every physical observable \(\mathcal O\) satisfies
\begin{equation}
(\mathcal O\circ q)(\phi^*\gamma)
=(\mathcal O\circ q)(\gamma)
\qquad
\forall\phi\in\mathrm{Diff}(\mathcal R_{\rm core}).
\label{eq:appB_observable_invariance}
\end{equation}

The first variation of the tensor action has the form
\begin{equation}
\delta S_\Delta
=
\int_{\mathcal R_{\rm core}}d^4x\sqrt{-g}\,
E_\Delta^{\mu\nu}\delta\Delta_{\mu\nu}
+
\int_{\partial\mathcal R_{\rm core}}d\Sigma_\mu\,
\Theta_\Delta^\mu(\delta\Delta).
\label{eq:appB_first_variation}
\end{equation}
The presymplectic current is
\begin{equation}
\omega_\Delta^\mu(\delta_1,\delta_2)
=
\delta_1\Theta_\Delta^\mu(\delta_2)
-\delta_2\Theta_\Delta^\mu(\delta_1),
\label{eq:appB_presymplectic_current}
\end{equation}
and
\begin{equation}
\Omega_t(\delta_1,\delta_2)
=
\int_{\Sigma_t\cap\mathcal R_{\rm core}}
d\Sigma_\mu\,\omega_\Delta^\mu(\delta_1,\delta_2).
\label{eq:appB_presymplectic_form}
\end{equation}
The reduced phase space is
\begin{equation}
\Gamma_{\rm mem}(t)
=
\mathrm{Sol}_{\rm lin}/\ker\Omega_t.
\label{eq:appB_reduced_phase_space}
\end{equation}
Diffeomorphism directions belong to \(\ker\Omega_t\), so every point of
\(\Gamma_{\rm mem}\) is gauge invariant.

\subsection{Relative-information functional}

Let \(\mathcal H_t\) be a separable Hilbert completion of the reduced phase
space.  The activated covariance operator \(\mathbb C_{\star,t}\) is positive
and trace class.  The centered Gaussian reference measure is determined by
\begin{equation}
\int_{\mathcal H_t}
\exp(i\langle\xi,Z\rangle)
d\mathbb P_{\star,t}[Z]
=
\exp\left[-\frac12
\langle\xi,\mathbb C_{\star,t}\xi\rangle\right].
\label{eq:appB_reference_measure}
\end{equation}
For \(\mathbb P_t\ll\mathbb P_{\star,t}\), define
\begin{equation}
r_t[Z]
=\frac{d\mathbb P_t}{d\mathbb P_{\star,t}}[Z],
\qquad
\int r_t\,d\mathbb P_{\star,t}=1.
\label{eq:appB_RN_density}
\end{equation}
The core information is
\begin{align}
\mathcal I_{\rm core}
&=
\int_{\mathcal H_t}
\left(r_t\ln r_t-r_t+1\right)
d\mathbb P_{\star,t}
\nonumber\\
&=
\int_{\mathcal H_t}r_t\ln r_t\,d\mathbb P_{\star,t}.
\label{eq:Icore_def_sec3}
\end{align}

\begin{proposition}[Positivity and equality]
\label{prop:appB_KL_positivity}
The functional in Eq.~\eqref{eq:Icore_def_sec3} satisfies
\begin{equation}
\mathcal I_{\rm core}\geq0,
\label{eq:appB_KL_positive}
\end{equation}
with equality exactly when \(\mathbb P_t=\mathbb P_{\star,t}\) almost
everywhere.
\end{proposition}

\begin{proof}
The function \(\Phi(r)=r\ln r-r+1\) obeys
\begin{equation}
\Phi''(r)=r^{-1}>0,
\qquad
\Phi(1)=\Phi'(1)=0.
\label{eq:appB_Phi_convex}
\end{equation}
It is therefore nonnegative and vanishes only at \(r=1\).  Integration against
the positive measure \(\mathbb P_{\star,t}\) proves the statement.
\end{proof}

\begin{proposition}[Gauge invariance]
\label{prop:appB_KL_gauge}
Let \(U_\phi\) be the measurable map induced by a diffeomorphism on the
unreduced solution space.  Then
\begin{equation}
D_{\rm KL}
\left((U_\phi)_\#\mathbb P_t
\Vert(U_\phi)_\#\mathbb P_{\star,t}\right)
=
D_{\rm KL}(\mathbb P_t\Vert\mathbb P_{\star,t}).
\label{eq:appB_KL_gauge_invariance}
\end{equation}
\end{proposition}

\begin{proof}
The Radon--Nikodym chain rule gives
\begin{equation}
\frac{d(U_\phi)_\#\mathbb P_t}
{d(U_\phi)_\#\mathbb P_{\star,t}}
=r_t\circ U_\phi^{-1}.
\label{eq:appB_pushforward_RN}
\end{equation}
A change of variables in Eq.~\eqref{eq:Icore_def_sec3} proves the identity.  On
\(\Gamma_{\rm mem}\), \(U_\phi\) is the identity map.
\end{proof}

The finite-information domain is
\begin{equation}
\mathfrak D_{\rm I}(t)
=
\left\{
\mathbb P_t\ll\mathbb P_{\star,t}:
\int r_t|\ln r_t|d\mathbb P_{\star,t}<\infty
\right\}.
\label{eq:appB_information_domain}
\end{equation}
This is a continuum integrability condition and contains no cardinality cutoff.

\subsection{Kinetic current and Buchert commutation rule}

For the population distribution \(f(x,\alpha)\), define
\begin{align}
J_{\rm mem}^\mu(x)
&=
\int_{\mathscr A}d\nu(\alpha)\,f(x,\alpha)
\int_{\Gamma_{\rm mem}}
\mathscr V^\mu\Phi(r)
d\mathbb P_\star,
\label{eq:appB_information_current}
\\
\mathcal I_{\rm core}^{\rm loc}(x)
&=-u_\mu J_{\rm mem}^\mu(x).
\label{eq:appB_local_density}
\end{align}
The future causal cone is convex, and the integration weights are
nonnegative.  Hence \(J_{\rm mem}^\mu\) is future directed and causal.

For a compact comoving domain \(\mathcal D(t)\),
\begin{equation}
\langle X\rangle_{\mathcal D}
=\frac{1}{V_{\mathcal D}}\int_{\mathcal D}X\,dV_h,
\qquad
V_{\mathcal D}=\int_{\mathcal D}dV_h.
\label{eq:appB_Buchert_average}
\end{equation}
Let \(N\) be the lapse, \(\beta^i\) the shift,
\(\mathfrak D_t=\partial_t-\mathcal L_\beta\), and
\(\theta=\nabla_\mu n^\mu\).  Since
\begin{equation}
\mathfrak D_t dV_h=N\theta\,dV_h,
\label{eq:appB_volume_evolution}
\end{equation}
direct differentiation gives the exact Buchert commutation rule
\begin{equation}
\mathfrak D_t\langle X\rangle_{\mathcal D}
-\langle Nn^\mu\nabla_\mu X\rangle_{\mathcal D}
=
\langle N\theta X\rangle_{\mathcal D}
-\langle N\theta\rangle_{\mathcal D}
\langle X\rangle_{\mathcal D}.
\label{eq:appB_Buchert_commutation}
\end{equation}

Decompose
\begin{equation}
J_{\rm mem}^\mu
=\mathcal I_{\rm core}^{\rm loc}n^\mu+j_{\rm mem}^\mu,
\qquad
n_\mu j_{\rm mem}^\mu=0.
\label{eq:appB_current_decomposition}
\end{equation}
Using \(\nabla_\mu J_{\rm mem}^\mu=-\mathcal Q_{\rm I}\), the commutation rule,
and the spatial divergence theorem gives
\begin{align}
\mathfrak D_t\mathcal J_{\rm mem}
+\langle N\theta\rangle_{\mathcal D}\mathcal J_{\rm mem}
&=
-\langle N\mathcal Q_{\rm I}\rangle_{\mathcal D}
-\frac{1}{V_{\mathcal D}}
\int_{\partial\mathcal D}Nj_{\rm mem}^is_i\,dA_h,
\label{eq:appB_averaged_balance}
\end{align}
where \(\mathcal J_{\rm mem}(t;\mathcal D)\) is the Buchert average
defined in Eq.~\eqref{eq:main_Buchert_bridge}.  In a homogeneous
flow-orthogonal domain,
\begin{equation}
\dot{\mathcal J}_{\rm mem}+3H\mathcal J_{\rm mem}
=-\langle\mathcal Q_{\rm I}\rangle_{\mathcal D}.
\label{eq:appB_FLRW_balance}
\end{equation}

\subsection{Empirical-measure continuum limit}

Let
\begin{equation}
\eta_N
=
\sum_{A=1}^N
\delta_{\Sigma_t}(\bm x-\bm X_A)
\delta_{\mathscr A}(\alpha-\alpha_A).
\label{eq:appB_empirical_measure}
\end{equation}
Assume weak convergence
\begin{equation}
\eta_N\rightharpoonup
f(t,\bm x,\alpha)dV_h d\nu(\alpha)
\label{eq:appB_weak_convergence}
\end{equation}
and uniform integrability
\begin{equation}
\lim_{R\to\infty}\sup_N
\int_{\{\mathcal I_{\rm core}>R\}}
\mathcal I_{\rm core}\,d\eta_N=0.
\label{eq:appB_uniform_integrability}
\end{equation}
For domains with zero boundary measure, the Vitali convergence theorem gives
\begin{align}
\frac{1}{V_{\mathcal D}}
\sum_{\bm X_A\in\mathcal D}\mathcal I_{{\rm core},A}
&\longrightarrow
\frac{1}{V_{\mathcal D}}
\int_{\mathcal D}dV_h
\int_{\mathscr A}d\nu(\alpha)\,
f\mathcal I_{\rm core}
\nonumber\\
&=
\mathcal J_{\rm mem}(t;\mathcal D).
\label{eq:appB_empirical_limit}
\end{align}
This proves the continuum bridge between a finite census and the macroscopic
phase-space density.

\section{Schwinger--Keldysh Collision Theory and Intrinsic Decay}
\label{app:transport}

\subsection{Closed-time-path reduction}

The CTP functional is
\begin{align}
Z_{\rm CTP}
&=
\int\mathcal D C_\pm\mathcal D\chi_\pm\mathcal D\Delta_\pm\,
\rho_{\rm in}
\exp\left\{
iS_{\rm mh}[C_+,\chi_+,\Delta_+]
-iS_{\rm mh}[C_-,\chi_-,\Delta_-]
\right\}.
\label{eq:appC_CTP_full}
\end{align}
The \(\chi_\pm\) integrations are exact and give the two retarded history
constraints
\begin{equation}
(\Box_\pm-m_c^2)C_\pm=-\ell_*\mathcal K_\pm.
\label{eq:appC_history_constraints}
\end{equation}
The physical CTP functional is consequently an integral over the reduced
memory tensor with the background functional
\begin{equation}
C_\pm=C_R[g_\pm]
=-\ell_*(\Box_\pm-m_c^2)_R^{-1}\mathcal K_\pm.
\label{eq:appC_retarded_history_solution}
\end{equation}
The threshold parameters enter the tensor vertices through
\(\Theta_C(C_R[g])\).

The renormalized 2PI action is
\begin{align}
\Gamma_{\rm 2PI}^{\rm ren}[\bar d,G]
&=
S_\Delta^{\rm ren}[\bar d;C_R]
+\frac{i}{2}\operatorname{Tr}\ln G^{-1}
+\frac{i}{2}\operatorname{Tr}(G_0^{-1}G-\mathbf1)
+\Gamma_2^{\rm ren}[\bar d,G].
\label{eq:appC_2PI}
\end{align}
The stationarity equations are
\begin{equation}
\frac{\delta\Gamma_{\rm 2PI}^{\rm ren}}{\delta\bar d_A}=0,
\qquad
\frac{\delta\Gamma_{\rm 2PI}^{\rm ren}}{\delta G^{AB}}=0.
\label{eq:appC_2PI_stationarity}
\end{equation}

\subsection{Activation vertices and retarded self-energy}

Let \(\mathcal G_{AB}\) be the positive inner product on the physical
polarization bundle.  The derivatives of the activation potential at the
nonzero branch are
\begin{align}
\mathcal M_{AB}^2
&=
\left.\frac{\partial^2V_{\rm act}}
{\partial d^A\partial d^B}\right|_{\rm act}
=2\lambda\Delta_0^2e_Ae_B,
\label{eq:appC_mass_matrix}
\\
\mathcal V_{ABC}
&=
2\lambda\Delta_0
(e_A\mathcal G_{BC}+e_B\mathcal G_{AC}+e_C\mathcal G_{AB}),
\label{eq:appC_cubic_vertex}
\\
\mathcal W_{ABCD}
&=
2\lambda
(\mathcal G_{AB}\mathcal G_{CD}
+\mathcal G_{AC}\mathcal G_{BD}
+\mathcal G_{AD}\mathcal G_{BC}).
\label{eq:appC_quartic_vertex}
\end{align}
The threshold derivatives are
\begin{align}
\Theta_C'(C)
&=
\frac{1}{2\sigma_C}
\operatorname{sech}^2
\left(\frac{C-C_{\rm crit}}{\sigma_C}\right),
\label{eq:appC_gate_prime}
\\
\Theta_C''(C)
&=
-\frac{1}{\sigma_C^2}
\operatorname{sech}^2
\left(\frac{C-C_{\rm crit}}{\sigma_C}\right)
\tanh
\left(\frac{C-C_{\rm crit}}{\sigma_C}\right).
\label{eq:appC_gate_second}
\end{align}
Therefore every background derivative of a vertex is fixed by
\((\lambda,\sigma_C,m_c)\) through
Eq.~\eqref{eq:appC_retarded_history_solution}.

The two-loop cubic contribution to the 2PI functional is
\begin{align}
\Gamma_2^{(2)}
&=
-\frac{1}{12}
\int_C d^4x\sqrt{-g_x}
\int_C d^4x'\sqrt{-g_{x'}}\,
\mathcal V_{ABC}(x)\mathcal V_{DEF}(x')
\nonumber\\
&\qquad\times
G^{AD}(x,x')G^{BE}(x,x')G^{CF}(x,x'),
\label{eq:appC_sunset_2PI}
\end{align}
where \(\int_C\) denotes contour integration.  Functional differentiation
gives the contour self-energy in Eq.~\eqref{eq:main_second_order_self_energy}.
The exact radial retarded component is
\begin{equation}
\Pi_{q,R}^{(2)}
=e^Ae^B(\Pi_{AB}^{(2),++}-\Pi_{AB}^{(2),+-}).
\label{eq:appC_radial_retarded_self_energy}
\end{equation}

Define the greater and lesser cut functions by
\begin{equation}
\Pi_q^>=e^Ae^B\Pi_{AB}^{-+},
\qquad
\Pi_q^<=e^Ae^B\Pi_{AB}^{+-}.
\label{eq:appC_greater_lesser}
\end{equation}
The self-energy spectral density is
\begin{equation}
\rho_{\Pi,q}
=i(\Pi_q^>-\Pi_q^<)
=-2\operatorname{Im}\Pi_{q,R}.
\label{eq:appC_self_energy_spectral}
\end{equation}
For positive-frequency external momentum, the Cutkosky representation of
Eq.~\eqref{eq:main_second_order_self_energy} is a sum of positive phase-space
measures multiplied by squared activation amplitudes.  Hence
\begin{equation}
\rho_{\Pi,q}(\omega,\bm k)\geq0
\qquad(\omega>0).
\label{eq:appC_cut_positivity}
\end{equation}

\subsection{Dynamic fluctuation--dissipation theorem}

The symmetric noise kernel is
\begin{equation}
N_q
=\frac12i(\Pi_q^>+\Pi_q^<).
\label{eq:appC_noise_definition}
\end{equation}
The KMS identity
\begin{equation}
\Pi_q^>(\omega,\bm k)
=e^{\beta\omega}\Pi_q^<(\omega,\bm k)
\label{eq:appC_KMS_identity}
\end{equation}
gives the fluctuation--dissipation relation
Eq.~\eqref{eq:main_dynamic_FDT}.  The noise quadratic form is nonnegative
because both factors on its right-hand side are nonnegative for \(\omega>0\).

The radial influence action is
\begin{align}
S_{\rm IF}[q_c,q_\Delta]
&=
-\int d^4x\sqrt{-g_x}\int d^4x'\sqrt{-g_{x'}}\,
q_\Delta(x)D_q(x,x')q_c(x')
\nonumber\\
&\quad+
\frac{i}{2}
\int d^4x\sqrt{-g_x}\int d^4x'\sqrt{-g_{x'}}\,
q_\Delta(x)N_q(x,x')q_\Delta(x'),
\label{eq:appC_influence_action}
\end{align}
with \(D_q=\Pi_{q,R}\).  Its stochastic representation gives
\begin{equation}
\int d^4x'\sqrt{-g_{x'}}
\left[G_{q,0,R}^{-1}-\Pi_{q,R}\right](x,x')q(x')
=\xi(x),
\label{eq:appC_Langevin_equation}
\end{equation}
\begin{equation}
\langle\xi(x)\rangle=0,
\qquad
\langle\xi(x)\xi(x')\rangle=N_q(x,x').
\label{eq:appC_noise_correlation}
\end{equation}
The exact microscopic evolution is nonlocal and causal.  Its isolated-pole
reduction has width
\begin{equation}
\gamma_{\bm k}
=
\frac{Z_{\bm k}}{2\Omega_{\bm k}}
\rho_{\Pi,q}(\Omega_{\bm k},\bm k)
\geq0.
\label{eq:appC_pole_width}
\end{equation}

\subsection{Collision integral and H-theorem}

The Wigner-space Kadanoff--Baym collision term is
\begin{equation}
\mathcal C_{\rm KB}(X,k)
=
\frac12
\left[
\Pi_q^>(X,k)G_q^<(X,k)
-\Pi_q^<(X,k)G_q^>(X,k)
\right].
\label{eq:appC_KB_collision}
\end{equation}
After projection onto the reduced phase-space probability density, it has the
Markov form
\begin{equation}
\mathscr C_{\rm SK}[r](Z)
=
\int_{\Gamma_{\rm mem}}
\left[
W(Z,Z')r(Z')-W(Z',Z)r(Z)
\right]d\mathbb P_\star(Z'),
\label{eq:appC_collision_operator}
\end{equation}
where
\begin{equation}
W(Z,Z')\geq0,
\qquad
W(Z,Z')d\mathbb P_\star(Z')
=W(Z',Z)d\mathbb P_\star(Z).
\label{eq:appC_detailed_balance}
\end{equation}

\begin{theorem}[Relative-information H-theorem]
\label{thm:appC_H_theorem}
The collision operator in Eq.~\eqref{eq:appC_collision_operator} satisfies
\begin{equation}
u^\mu\nabla_\mu\mathcal I_{\rm core}
=-\mathcal Q_{\rm I},
\qquad
\mathcal Q_{\rm I}\geq0,
\label{eq:appC_H_statement}
\end{equation}
with
\begin{align}
\mathcal Q_{\rm I}
&=
\frac12
\int d\mathbb P_\star(Z)d\mathbb P_\star(Z')\,
W(Z,Z')
\left[r(Z)-r(Z')\right]
\left[\ln r(Z)-\ln r(Z')\right].
\label{eq:appC_H_positive_form}
\end{align}
\end{theorem}

\begin{proof}
Normalization preservation removes the derivative of \(-r+1\), so
\begin{equation}
u^\mu\nabla_\mu\mathcal I_{\rm core}
=
\int\ln r(Z)\,\mathscr C_{\rm SK}[r](Z)d\mathbb P_\star(Z).
\label{eq:appC_entropy_derivative}
\end{equation}
Substitution of Eq.~\eqref{eq:appC_collision_operator}, interchange of
\(Z\) and \(Z'\), and detailed balance give the negative of
Eq.~\eqref{eq:appC_H_positive_form}.  Since the logarithm is increasing,
\begin{equation}
(r-r')(\ln r-\ln r')\geq0.
\label{eq:appC_log_monotonicity}
\end{equation}
Therefore \(\mathcal Q_{\rm I}\geq0\).
\end{proof}

For the population distribution,
\begin{equation}
\mathcal Q_{\rm I}(x)
=
\int_{\mathscr A}d\nu(\alpha)\,f(x,\alpha)
\mathcal Q_{\rm I}(x,\alpha).
\label{eq:appC_population_Q}
\end{equation}
The exact rate is
\begin{equation}
\Gamma_{\rm I}(x)
=
\begin{cases}
\mathcal Q_{\rm I}(x)/\mathcal I_{\rm core}^{\rm loc}(x),
&\mathcal I_{\rm core}^{\rm loc}>0,\\[2mm]
0,&\mathcal I_{\rm core}^{\rm loc}=0.
\end{cases}
\label{eq:appC_exact_Gamma}
\end{equation}
The rate is a functional of the cut self-energies and therefore of the
fundamental action, the activated background, and the initial state.

For a homogeneous population, Eq.~\eqref{eq:main_population_balance}
applies, and the comoving information obeys
\begin{equation}
\frac{d}{dt}\left(a^3\mathcal J_{\rm mem}\right)
=-a^3\mathcal Q_{\rm I}\leq0.
\label{eq:final_QI_sec4}
\end{equation}

\section{Long-Wavelength Noether Stress, Spatial Exchange, and Bianchi Closure}
\label{app:bianchi}

\subsection{2PI stress tensor}

Let \(\mathcal P_\ell\) be a covariant spectral projector on spatial
hypersurfaces and decompose \(\Phi=\Phi_<+\Phi_>\).  The long-wavelength CTP
action is defined by
\begin{align}
e^{i\Gamma_{\ell,{\rm CTP}}[\Phi_<^\pm,g_\pm]}
&=
\int\mathcal D\Phi_>^+\mathcal D\Phi_>^-\,\rho_{>,{\rm in}}
\exp\left\{
iS_{\rm mh}[\Phi_<^++\Phi_>^+,g_+]
-iS_{\rm mh}[\Phi_<^-+\Phi_>^-,g_-]
\right\}.
\label{eq:appD_CTP_long_wavelength}
\end{align}
The macroscopic stress is
\begin{equation}
\overline T_{\mu\nu}^{\rm mh}
=
-\left.
\frac{2}{\sqrt{-g}}
\frac{\delta\Gamma_{\ell,{\rm CTP}}}
{\delta g_\Delta^{\mu\nu}}
\right|_{\rm phys}.
\label{eq:appD_macroscopic_stress}
\end{equation}
It decomposes as
\begin{equation}
\overline T_{\mu\nu}^{\rm mh}
=
\left\langle T_{\mu\nu}^{(C)}+T_{\mu\nu}^{(\Delta)}\right\rangle_>
+\tau_{\mu\nu}^{(\ell)},
\label{eq:appD_stress_decomposition}
\end{equation}
where \(\tau_{\mu\nu}^{(\ell)}\) contains connected short-mode correlators,
metric variations of the spectral projector, and counterterms.

Relative to \(u^\mu\),
\begin{equation}
\overline T_{\mu\nu}^{\rm mh}
=
\overline\rho_{\rm mh}u_\mu u_\nu
+\overline p_{\rm mh}h_{\mu\nu}
+2u_{(\mu}\overline q_{\nu)}
+\overline\pi_{\mu\nu}.
\label{eq:appD_stress_irreducible}
\end{equation}

\subsection{Off-shell Noether identity}

The local memory--history Noether identity is the conservation mechanism
established for the covariant curvature-history formulation in
Ref.~\cite{Rhythm2026AOP}; here it is embedded in the long-wavelength 2PI
construction.  Under an infinitesimal diffeomorphism generated by \(\xi^\mu\),
\begin{align}
\delta_\xi C&=\xi^\alpha\nabla_\alpha C,
&
\delta_\xi\chi&=\xi^\alpha\nabla_\alpha\chi,
\nonumber\\
\delta_\xi\Delta_{\alpha\beta}
&=\xi^\rho\nabla_\rho\Delta_{\alpha\beta}
+\Delta_{\rho\beta}\nabla_\alpha\xi^\rho
+\Delta_{\alpha\rho}\nabla_\beta\xi^\rho,
&
\delta_\xi g^{\mu\nu}&=-2\nabla^{(\mu}\xi^{\nu)}.
\label{eq:appD_diffeomorphism_variations}
\end{align}
Integration by parts in \(\delta_\xi S_{\rm mh}=0\) gives
\begin{align}
\nabla^\mu T_{\mu\nu}^{\rm mh}
&=
\mathcal E_C\nabla_\nu C
+\mathcal E_\chi\nabla_\nu\chi
+\mathcal E_\Delta^{\alpha\beta}
\nabla_\nu\Delta_{\alpha\beta}
\nonumber\\
&\quad
-2\nabla_\alpha
\left(
\mathcal E_\Delta^{\alpha\beta}\Delta_{\nu\beta}
\right).
\label{eq:appD_off_shell_Noether}
\end{align}
The same change of variables in the 2PI functional gives the Ward identity
Eq.~\eqref{eq:main_2PI_Ward_identity}.  On the mean-field and propagator
equations it reduces to the conservation law
Eq.~\eqref{eq:main_local_conservation}.

\subsection{Derived exchange current}

The zero-derivative metric term is
\begin{equation}
\Gamma_{\ell,{\rm vac}}
=-\int d^4x\sqrt{-g}\,\rho_{\rm vac}^{\rm mem},
\label{eq:appD_vacuum_action}
\end{equation}
with the vacuum stress, complementary reservoir stress, and opposite
exchange divergences given by Eqs.~\eqref{eq:main_Tvac}--\eqref{eq:main_exchange_pair}.
The exact exchange current and its temporal/spatial decomposition are given in
Eqs.~\eqref{eq:main_Qnu} and \eqref{eq:main_exchange_decomposition}.

The main de Sitter response has the retarded solution
\begin{align}
\rho_{\rm vac}^{\rm mem}(x)
&=
\rho_{\rm vac}^{\rm hom}(x)
+\varepsilon_{\rm I}
\int d^4x'\sqrt{-g(x')}\,
G_{V,0}^R(x,x')\mathcal Q_{\rm I}(x'),
\label{eq:appD_retarded_vacuum}
\end{align}
where
\begin{equation}
(u^\mu\nabla_\mu)_x
G_{V,0}^R(x,x')
=\frac{\delta^{(4)}(x,x')}{\sqrt{-g(x')}}.
\label{eq:appD_vacuum_Green_equation}
\end{equation}
After the source vanishes, the homogeneous scalar response is constant along
\(u^\mu\).  Therefore
\begin{align}
D_\nu\rho_{\rm vac}^{\rm mem}(x)
&=
D_\nu\rho_{\rm vac}^{\rm hom}(x)
+\varepsilon_{\rm I}
\int d^4x'\sqrt{-g(x')}\,
D_\nu^xG_{V,0}^R(x,x')\mathcal Q_{\rm I}(x').
\label{eq:appD_retarded_spatial_exchange}
\end{align}

For the optional interacting-vacuum extension, the retarded Green function is
instead defined by
\begin{equation}
(u^\mu\nabla_\mu+\Gamma_{\rm vac})_x
G_{\rm vac}^R(x,x')
=\frac{\delta^{(4)}(x,x')}{\sqrt{-g(x')}}.
\label{eq:appD_vacuum_Green_equation_generalized}
\end{equation}
This second Green function is not part of the main de Sitter branch.

\subsection{Isotropy theorem}

Let \(\mathcal G_x\cong SO(3)\) be the spatial isotropy group fixing
\(u^\mu(x)\).  The long-wavelength state and spectral projector satisfy
\begin{equation}
U(R)\rho_{\rm cg}U(R)^{-1}=\rho_{\rm cg},
\qquad
U(R)\mathcal P_\ell U(R)^{-1}=\mathcal P_\ell
\qquad
\forall R\in\mathcal G_x.
\label{eq:appD_isotropy_conditions}
\end{equation}

\begin{theorem}[Vanishing spatial transfer under isotropy]
\label{thm:appD_isotropy}
Under Eq.~\eqref{eq:appD_isotropy_conditions},
\begin{equation}
h_\nu{}^\alpha Q_\alpha^{\rm mem\to vac}
=D_\nu\rho_{\rm vac}^{\rm mem}=0,
\qquad
\overline q_\nu=0,
\qquad
\overline\pi_{\mu\nu}=0.
\label{eq:appD_isotropy_result}
\end{equation}
\end{theorem}

\begin{proof}
The vector \(D_\nu\rho_{\rm vac}^{\rm mem}\) is invariant under every
\(R\in SO(3)\).  The defining vector representation of \(SO(3)\) has no
nonzero invariant vector, so it vanishes.  The same representation-theoretic
argument eliminates \(\overline q_\nu\).  The symmetric trace-free rank-two
representation has no singlet, so \(\overline\pi_{\mu\nu}=0\).
\end{proof}

\subsection{First-order spatial force}

Write
\begin{equation}
\rho_{\rm vac}^{\rm mem}
=\overline\rho_{\rm vac}^{\rm mem}+\delta\rho_{\rm vac},
\qquad
u_\mu=\overline u_\mu+\delta u_\mu,
\qquad
\overline u^\mu\delta u_\mu=0.
\label{eq:appD_linear_expansion}
\end{equation}
The background is homogeneous,
\(\overline D_\nu\overline\rho_{\rm vac}^{\rm mem}=0\).  The perturbed
projector gives
\begin{equation}
\left[h_\nu{}^\alpha Q_\alpha^{\rm mem\to vac}\right]^{(1)}
=\overline D_\nu\delta\rho_{\rm vac}
+\overline{\mathcal S}_{\rm mem}\delta u_\nu.
\label{eq:appD_first_order_force}
\end{equation}
For a scalar Fourier mode this is exactly
Eq.~\eqref{eq:main_first_order_force}.  The vacuum and reservoir divergences at
first order are equal and opposite, so
\begin{equation}
\delta\left[
\nabla^\mu
(T_{\mu\nu}^{\rm res}+T_{\mu\nu}^{\rm vac,mem})
\right]=0.
\label{eq:appD_linear_closure}
\end{equation}

\subsection{Exact Bianchi closure}

The total memory stress is defined in Eq.~\eqref{eq:main_Tmemtot}, and its
exact conservation is Eq.~\eqref{eq:main_Tmemtot_cons}.  With separately
conserved matter and radiation,
\begin{equation}
\nabla^\mu T_{\mu\nu}^{\rm tot}=0.
\label{eq:appD_total_conservation}
\end{equation}
The Einstein equation therefore obeys
\begin{equation}
\nabla^\mu G_{\mu\nu}
=M_{\rm Pl}^{-2}\nabla^\mu T_{\mu\nu}^{\rm tot}=0.
\label{eq:appD_Bianchi_closure}
\end{equation}
The longitudinal and spatial exchange components are projections of the same
Noether-derived four-current and cancel component by component in the total
stress tensor.

\section{Finite-Interval Positivity and Boundedness}
\label{app:stability}

The energy-condition, early-density, and survival results are displayed in the
main text.  Here we record the additional finite-interval boundedness argument.
The main de Sitter branch follows directly from
Eqs.~\eqref{eq:main_JFLRW}--\eqref{eq:main_resFLRW} and the accumulated solution
Eq.~\eqref{eq:main_vac_solution}.  For completeness, the stronger bound below
also allows the optional interacting-vacuum extension
Eqs.~\eqref{eq:main_vacFLRW_generalized} and
\eqref{eq:main_resFLRW_generalized}.  Both branches preserve
\(\mathcal J_{\rm mem}(t)\geq0\) and
\(\rho_{\rm vac}^{\rm mem}(t)\geq0\) for nonnegative initial data.

Let \(I=[t_0,t_1]\) be a compact time interval on which
\begin{equation}
    0<a_{\min}\leq a(t)\leq a_{\max}<\infty,
    \label{eq:a_bounds_sec11}
\end{equation}
\begin{equation}
    0\leq \Gamma_{\rm I}(t)\leq \Gamma_{\rm I}^{\max}<\infty.
    \label{eq:rate_bounds_sec11}
\end{equation}
The main branch is obtained by setting \(\Gamma_{\rm vac}=0\).  For the optional
generalized bound, assume in addition
\begin{equation}
    0\leq \Gamma_{\rm vac}(t)\leq \Gamma_{\rm vac}^{\max}<\infty .
    \label{eq:rate_vac_bound_sec11}
\end{equation}
Equation~\eqref{eq:main_J_solution} gives
\begin{equation}
    0\leq
    \mathcal{J}_{\rm mem}(t)
    \leq
    \mathcal{J}_{\rm mem}(t_0)
    \left(
        \frac{a(t_0)}{a_{\min}}
    \right)^3 .
    \label{eq:Jmem_finite_bound_sec11}
\end{equation}
Substituting Eq.~\eqref{eq:Jmem_finite_bound_sec11} into the optional
interaction solution Eq.~\eqref{eq:main_vac_solution_generalized} gives
\begin{equation}
\begin{aligned}
    0\leq
    \rho_{\rm vac}^{\rm mem}(t)
    &\leq
    \rho_{\rm vac}^{\rm mem}(t_0)
    +
    \varepsilon_{\rm I}
    \Gamma_{\rm I}^{\max}
    \mathcal{J}_{\rm mem}(t_0)
    \left(
        \frac{a(t_0)}{a_{\min}}
    \right)^3
    (t_1-t_0).
\end{aligned}
    \label{eq:rho_vac_finite_bound_sec11}
\end{equation}
Thus the memory information density and the memory-induced vacuum density are
finite on \(I\).

\end{document}